\documentclass[aps,prx,twocolumn,superscriptaddress,final]{revtex4-2}
\usepackage{amsmath}
\usepackage{amsfonts}
\usepackage{amssymb}
\usepackage{graphicx}
\usepackage{xcolor}
\usepackage[colorlinks=True,citecolor=myblue,linkcolor=myorange,urlcolor=mygreen]{hyperref}
\usepackage{hypcap}
\usepackage{braket}
\usepackage{bm}
\usepackage[
export]{adjustbox}
\usepackage{verbatim}

\definecolor{myblue}{RGB}{0,0,130}
\definecolor{myorange}{RGB}{130,50,0}
\definecolor{mygreen}{RGB}{0,130,0}
\begin{document}

\author{Kriti Baweja}
\thanks{These authors contributed equally to this work.}
\affiliation{Institute of Physics, University of Bonn,
Meckenheimer Allee 166a, Bonn}

\author{Ali Zahra}
\thanks{These authors contributed equally to this work.}
\affiliation{Laboratoire de Physique et Chimie Th\'eoriques,
Universit\'e de Lorraine, Nancy, France}
\author{Samuel J. Garratt}
\affiliation{Department of Physics, Princeton University, Princeton, New Jersey 08544, USA}
\author{David J. Luitz}
\affiliation{Institute of Physics, University of Bonn, Meckenheimer Allee 166a, Bonn}
\author{Jer\^ome Dubail}
\affiliation{Centre Europ\'een de Sciences Quantiques and ISIS (UMR 7006), Universit\'e de Strasbourg and CNRS, Strasbourg, France}

\title{The shape of rare charge fluctuations in quantum ground states
}

\date{\today}
\begin{abstract}

We investigate the state of quantum many-body systems with a conserved U(1) charge after a projective measurement of the charge in an extended subsystem of the ground state. We focus on particularly rare measurement outcomes for which the subsystem density differs from its expected value by a finite amount in the thermodynamic limit. Our study is motivated in part by the possibility of imaging density profiles of ultracold quantum gases with atomic resolution, and by previous results in mathematical physics on the so-called ‘emptiness formation probability’, corresponding to the extreme case of minimum charge in the subsystem. Here we generalize this problem to arbitrary large deviations of the subsystem charge.

Using a combination of analytical and quantum Monte Carlo techniques, we find that such large deviations are generically accompanied by a charge bunching phenomenon near the subsystem boundary. The resulting density profiles are highly non-trivial, exhibiting, in the scaling limit, extended regions where the density vanishes or saturates at its maximum value. We relate these features to a limit shape phenomenon in the imaginary-time description of the post-measurement state. To this end, we develop an imaginary-time hydrodynamic approach that relates the effective Lagrangian density to the ground-state energy of the microscopic Hamiltonian with an imaginary twist. We relate our findings to known results in random matrix theory and discuss prospects for experimental observation.

\end{abstract}

\maketitle

\tableofcontents

\section{Introduction}\label{sec:intro}

When measuring all of the local degrees of freedom in a many-body quantum state, observed outcomes often have subtle correlations. This is one way of understanding the complexity of sampling from the outputs of shallow quantum circuits where, conditional on having measured most of the degrees of freedom, the probabilities of remaining measurements can depend on outcomes arbitrarily far away \cite{napp2022efficient,bao2024finite,mcginley2025measurement}. Long-range conditional correlations have also been identified in wide varieties of ground states through calculations of measurement-induced entanglement \cite{popp2004entanglement,else2012symmetry,rajabpour2016entanglement,lin2023probing,cheng2024universal,khanna2026measurement}. A qualitatively different effect of conditioning is implied by the suppression of emptiness formation probabilities in ground states of systems with fixed particle number. While in a generic pure or thermal state the probability to observe a `void' containing no particles is exponentially small in its $d$-dimensional spatial volume $\sim L^d$, in typical ground states of local Hamiltonians it is instead exponentially small in a $(d+1)$-dimensional Euclidean \emph{spacetime} volume $\sim L^{d+1}$ \cite{abanov2006hydrodynamics,Crawford2016}. This behavior implies extremely strong correlations between local measurements conditional on there being a void.

More broadly, this behavior raises the question of how the suppression of large deviations in quantum ground states (not necessarily to the extreme limit of a void) is related to behavior on the microscopic scale. In particular, one can ask about the microscopic density profile conditional on there being a large deviation of the density in a mesoscopic subregion. Results in this direction have already been obtained in studies of eigenvalue distributions in random matrices, or equivalently one-dimensional free fermions in continuous space \cite{fogler1995probability,majumdar2009index,majumdar2011many,marino2014phase,marino2016number,smith2021full}; observed deviations of the mean density in a subregion are associated with the formation of voids at the \emph{edges} of the subregion, as well as singularities where the density diverges. However, the generality of this behavior is essentially open. What is the effect of conditioning on a large deviation in different quantum phases, beyond one spatial dimension, and in experimentally relevant lattice systems where density divergences are not possible?

Here we answer these questions using a theory for imaginary-time hydrodynamics, supporting our results using (i) a quantum Monte Carlo (QMC) method for post-measurement states \cite{Baweja2025}, (ii) a related classical Monte Carlo method appropriate for quantum states whose amplitudes are Gibbs distributions, which we apply to the lattice Coulomb-gas wavefunctions of Ref.~\cite{cirac2010infinite}, and (iii) calculations based on Slater determinants. Our key result is to show that, quite generally, large deviations of the density are associated with a limit-shape phenomenon in the density profile in the conditional state. On a lattice, the density profile features distinct voids and regions where the density saturates (reflecting the divergence identified for free fermions in the continuum). Heuristically, subregions with enhanced densities can be understood as arising when particles near the boundary shift inside, leaving a void just outside of the subregion. We also show that, in systems of free fermions in one and two spatial dimensions, the probability for a subregion to have a fixed deviation of the density is exponentially small in a spacetime volume in both metallic and insulating phases. The condition for these results to apply is essentially that the system has a non-divergent compressibility.

Our theoretical approach is based on a representation of the ground state as a temporal boundary of Euclidean spacetime, and an effective action for spacetime configurations that is a local functional of the density and current. The effect of conditioning on a large deviation in a subregion in this theory, or equivalently of measuring the coarse-grained density (and post-selecting for a large deviation), is captured by inserting a defect into the spacetime at a single imaginary time \cite{rajabpour2016entanglement,Garratt2023}. As in Refs.~\cite{murciano2020entanglement,milekhin2025observable} our defect corresponds to a non-projective measurement that reweights contributions from different subsystem densities. We then use a saddle-point approximation to the path integral representation of the conditional state to estimate the distribution over projective measurement outcomes and the structure of the corresponding post-measurement states. 

Effective theories for imaginary-time hydrodynamics have been used extensively to study large deviations in Galilean-invariant one-dimensional systems~\cite{abanov2003emptiness,abanov2006hydrodynamics,baik2007discrete,kenyon2007limit,stephan2014emptiness,yeh2020emptiness,abanov2024emptiness,pallister2025phase,bezzaz2026logarithmic,jordan2026arctic,khanikati2026emptiness,abanov2026emptiness}, and one of our contributions is to extend these ideas to systems on a lattice. The key step is to relate the Lagrangian density to the `ground-state energy' of a non-Hermitian Hamiltonian system with a kind of twisted boundary condition. In parity-symmetric systems the eigenvalue with the minimum real part is itself real, and we take this eigenvalue as the definition of the ground-state energy (for simplicity we restrict ourselves to parity-symmetric systems throughout this work). To test this idea we first analytically compute the ground-state energy of a twisted XX chain as a function of the twist and, by converting this into a Lagrangian density for the effective theory, we calculate conditional density profiles. We then extend our analysis to the XXZ model, solving for the ground-state energy using Bethe ansatz. 

Altogether, this framework involves first converting the twisted ground-state energy into an effective field theory, and then into a conditional density profile through a saddle-point approximation. With this framework in place we compare our predictions for behavior in one spatial dimension with numerics. The foundation of our approach is the QMC method introduced in \cite{Baweja2025}, which provides us with a way of efficiently sampling from post-measurement quantum states (we note also that Refs.~\cite{hauser2026strong,weinstein2026quantum} have recently used post-measurement QMC methods to study strong-to-weak spontaneous symmetry breaking and quantum error correction, respectively). In our case the post-measurement state is defined by conditioning on a large deviation in a mesoscopic region, and we sample from this state using nonlocal directed loop updates which do not change the particle number (or, in spin language, the $\hat{S}^z$ component of magnetization). Remarkably, we find quantitative agreement between exact post-measurement density profiles extracted from QMC, analytical predictions for the XXZ chain based on the hydrodynamic theory, and numerical studies of lattice Coulomb-gas wavefunctions. The density profiles feature distinct voids of the particle density as well as regions where the density saturates, and we numerically demonstrate similar behavior in two spatial dimensions.

We then use QMC to investigate the spacetime structure of the path integrals defining conditional states. Imaginary-time hydrodynamics predicts that the probability for a mesoscopic density deviation in a region of volume $\sim L^d$ is exponentially small in $\sim L^{d+1}$, and this can be understood as arising from the fact that a defect of size $\sim L^d$ at a fixed imaginary time leads to a change in the structure of the saddle point out to a temporal distance $\sim L$. We confirm this explicitly in one dimension, showing that the density decays exponentially with imaginary time away from the defect, with a characteristic imaginary time scale proportional to $L$. 

Understanding these phenomena is timely due to advances in adiabatic state preparation, as well as improvements in imaging, particularly in quantum gas microscope experiments~\cite{dixmerias2026universal,karch2025probing}. For instance, in Ref.~\cite{dixmerias2026universal}, by exploiting translations of subregions in large two-dimensional Fermi gases and probing the post-measurement state by observables diagonal in the measurement basis, the authors were able to experimentally probe the emptiness formation probability as well as the particle number distribution of subsystems of mesoscopic size. Similarly, by focusing on not-too-large subsystems in one-dimensional out-of-equilibrium lattice gases, the authors of  Ref.~\cite{karch2025probing} were able to experimentally probe the (otherwise exponentially small) overlaps with their initial state, when restricted to those subsystems. In principle, such setups allow to study the phenomena we describe in this paper by pure post-processing of density data, as done for instance in Ref.~\cite{dixmerias2026universal}, in order to provide sufficient statistical power for subsystems of reasonable size.

\begin{figure*}[ht]
    \centering
    \includegraphics[width=0.495\textwidth]
    {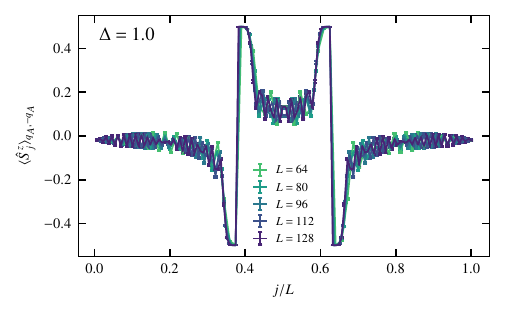}
    \quad \includegraphics[width=0.48\textwidth]{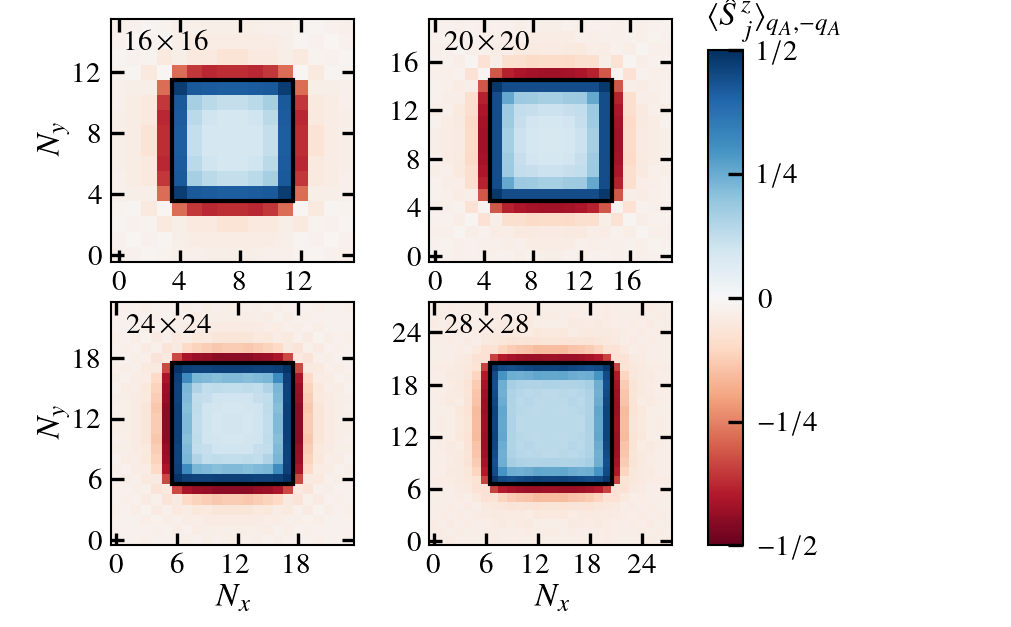}
    \caption{Summary of findings. Left: Magnetization profile in the 1D antiferromagnetic Heisenberg chain Eq.~(\ref{eqn:xxzhamiltonian}) with $\Delta=1.0$ and periodic boundary conditions after projectively measuring a charge $q_A=3L/16$ or magnetization $m_A=L/16$ in the subsystem. The U(1) charge corresponds to the local magnetization $\hat{q}_j = \hat{S}^z_j + \frac{1}{2}$. Here the subsystem $A$ is the interval  $[3L/8 , 5L/8]$. The magnetization $m_A$ of the projected region is hence $1/4$ per site. Right: magnetization profiles in the 2D Heisenberg model on the square lattice with periodic boundary conditions. Here $A$ is the $L/2\times L/2$ square in the middle of the lattice, indicated by the black square, which is projected onto magnetization $L^2/16$, again $1/4$ per site.}
    \label{fig:findings}
\end{figure*}

The paper is organized as follows. Section~\ref{sec:setup} sets up the problem of conditioning the magnetization (or particle number) of a subsystem in the ground state, and Sec.~\ref{sec:main_results} summarizes our main findings. In Sec.~\ref{sec:imag_time_hydrodynamics} we develop an imaginary-time hydrodynamic description of the post-measurement density profile for a generic system with a U(1) charge, and use it to explain the emergence of saturated regions, illustrated for the XX chain. Section~\ref{sec:QMC} presents the post-measurement quantum Monte Carlo method for the XXZ model, which avoids the post-selection problem and accesses the ground state at large inverse temperature. Sec.~\ref{sec:results} presents the results: path-integral
profiles of the density structure in imaginary time, followed by the post-measurement density profiles of the XXZ model in one and two dimensions. In Sec.~\ref{sec:cartoon_wavefunction} we study the Cirac–Sierra Jastrow ansatz as an approximate wavefunction for the finite-size XXZ chain, and show how conditioning it on a fixed subsystem magnetization, using classical Monte Carlo sampling, gives the density profile. We conclude in Sec.~\ref{sec:discussion} with a discussion and open problems. Technical details, including the SSE implementation, post-measurement density matrices, and free-fermion formulas used to produce some of the Figures are discussed in the Appendices.

\section{Setup}\label{sec:setup}

We are interested in extended quantum systems with a local Hamiltonian $\hat{H}$ and a conserved U(1) charge $\hat{Q}$ and take the ground state as the pre-measurement state. For concreteness, we think of a translationally invariant lattice system of dimension $d$ where the Hamiltonian is a sum of local terms $\hat{H} = \sum_{{\bf x}} \hat{h}_{{\bf x}}$, and a charge operator that is a sum of local charge density operators $\hat{q}_{\bf x}$ on each lattice site ${\bf x}$, $\hat{Q} = \sum_{\bf x} \hat{q}_{\bf x}$. $\hat{Q}$ and $\hat{H}$ commute, $[\hat{H}, \hat{Q}]=0$. We fix a subsystem $A$, and we call $\hat{Q}_A = \sum_{{\bf x} \in A} \hat{q}_{\bf x}$ the charge in that subsystem.

\subsection{Conditioning of subsystem density}

We focus on the subspace of total charge $q$, spanned by all states such that $\hat{Q} \left| \varphi \right> = q \left| \varphi \right>$, and we consider the ground state of $\hat{H}$ in that sector, noted $\left| \psi_q \right>$, as the pre-measurement state. 
We perform a projective measurement of the subsystem charge $\hat{Q}_A$, and we are interested in the state of the full system \emph{after} that measurement with a given outcome of the measurement denoted as $q_A$. The post-measurement state then is
\begin{equation}
    \label{eq:psiqqA_def}
    \left| \psi_{q , q_A} \right> \overset{{\rm def}}{=}  \frac{ \hat{\Pi}_{q_A} \left| \psi_q \right> }{ \sqrt{\left<\psi_q \right| \hat{\Pi}_{q_A} \left| \psi_q\right>} } \, ,
\end{equation}
where $\hat{\Pi}_{q_A}$ is the projector on the subspace where $\hat{Q}_A=q_A$. The 
probability to observe the measurement outcome is $p(q_A) = \left<\psi_q \right| 
\hat{\Pi}_{q_A} \left| \psi_q\right>$.

Let $N$ be the total number of lattice sites in the system, and $N_A$ the number 
of lattice sites of the subsystem $A$. Typically, if the subsystem $A$ is large, 
then the vast majority of the measurement outcomes $q_A$ are very close to the 
mean value $q N_A/N$, up to small fluctuations. Such small fluctuations 
typically follow the law of large numbers and are Gaussian, 
with a variance that depends on the physical 
properties of the system.

For non-interacting bosons, the variance would be proportional to the volume of 
$A$, while in a gapped system it is typically proportional to the area of the 
boundary $|\partial A|$. In systems with a Fermi surface it generally goes as 
$N_A^{\frac{d-1}{d}} \log N_A$ or equivalently as $L_A^{d-1} \log L_A$ where $L_A \propto N_A^{\frac{1}{d}}$  is the linear size of the subsystem~\cite{gioev2006entanglement}, and in one-dimensional quantum critical systems it goes as $\log N_A$~\cite{song2012bipartite}. In 
any case, large deviations of the subsystem density $\rho_A = q_A/N_A$ from the 
mean density $\rho = q/N$ are expected to be extremely rare. Notwithstanding 
this post-selection issue, which is particularly severe here as we will see 
shortly, the state $ \left| \psi_{q , q_A} \right>$ becomes particularly 
interesting in the regime of large deviations, when the subsystem density 
$\rho_A$ deviates from $\rho$ by a finite amount --- equivalently, when the ratio 
$(q_A - \rho N_A) /N_A $ is kept fixed while taking the large $N_A$  limit. It is precisely
these rare measurement outcomes that we investigate in this paper.

\subsection{Main findings} \label{sec:main_results}

We study the state $\left| \psi_{q,q_A} \right>$ arising after observing the charge $q_A$ in subsystem $A$ of size $N_A$ in the ground state of one- and two-dimensional quantum systems with conserved total charge. Our focus is on the density profile in the post-measurement state, $q_{\bf x} =  \left< \psi_{q,q_A} \right| \hat{q}_{\bf x} \left| \psi_{q,q_A} \right> $. We find that it generically exhibits the following striking features (see also Fig.~\ref{fig:findings}, where we show results for the spin-$1/2$ Heisenberg model in 1D and 2D, with U(1) charge corresponding to the local magnetization $\hat{q}_{\bf x} = \hat{S}^z_{\bf x} + \frac{1}{2}$).
\begin{itemize}
    \item In the scaling limit $N_A \rightarrow \infty$, keeping the ratio $\frac{(q_A- \rho N_A)}{N_A}$ fixed, the density profile is not modified only in a small region localized near the `cut' between $A$ and its complement, but instead it is drastically modified in the whole region $A$ and in a region around it of comparable size. 
    \item In fact, in the scaling limit, the density profile is given by a scaling function
    \begin{equation}
        \label{eq:scaling_f}
        q_{\bf x} = f_{\rho_A}({\bf x}/N_A) \, .
    \end{equation}
    \item Near the `cut' between $A$ and its complement, the density either vanishes or equals the maximum lattice density (set to $1$ in our models) in the scaling limit. This effect is not limited to a few lattice sites near the cut, but it happens in an extensive domain around it. In other words, the scaling function $f$ in Eq.~(\ref{eq:scaling_f}) reaches the extremal values $f=0$ or $f=1$ in a `saturated region' around the position of the cut.
\end{itemize}
Another important observation is that the state $\left| \psi_{q,q_A} \right>$ is observed with a probability  $p(q_A)$ that obeys a large deviation principle of the form
\begin{equation}
    \label{eq:scaling_pqA}
    p (q_A) \underset{N_A \gg 1}{\propto} \exp \left( - N_A^{\frac{d+1}{d}}  I (q_A/N_A) \right) 
\end{equation}
for some rate function $I(\rho_A)$ that vanishes when $\rho_A = \rho$. This scaling form was known to hold for the emptiness formation probability, i.e. the special case $q_A = 0$ of our setup, see e.g. Refs.~\cite{shiroishi2001emptiness,abanov2003emptiness,abanov2006hydrodynamics,stephan2014emptiness,Crawford2016,abanov2024emptiness,khanikati2026emptiness,abanov2026emptiness}. We will show that this scaling holds generically also for non-vanishing subsystem density $\rho_A = q_A/N_A$.

\begin{figure}[ht]
\centering
    \includegraphics{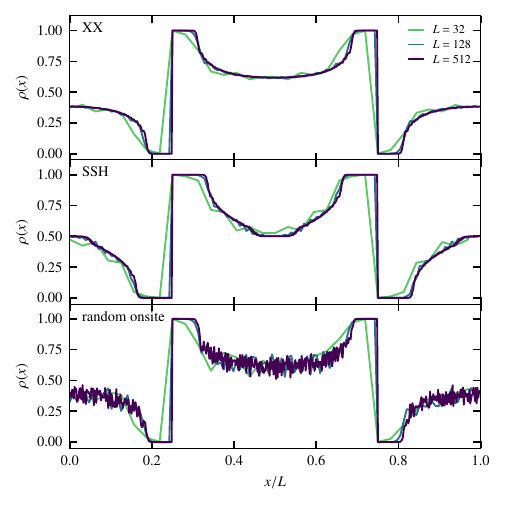}
    \caption{Density profiles in the post-measurement state $\ket{\psi_{q,q_A}}$ in three different one-dimensional free fermion ground states. (Top) Ground state of Hamiltonian corresponding to the XX chain, $\hat{H} \propto \sum_x \hat{c}_x^\dagger \hat{c}_{x+1} + {\rm h.c}$. (Middle) Ground state of Su-Schrieffer-Heeger Hamiltonian, $\hat{H} \propto \sum_j [(1+\delta)\hat{c}_{2j}^\dagger \hat{c}_{2j+1} + (1-\delta) \hat{c}^\dagger_{2j+1} \hat{c}_{2j+2} + {\rm h.c} ]$ with $\delta=0.2$. (Bottom) Ground state of chain with random onsite energy $\hat{H} \propto \sum_x \hat{c}_x^\dagger ( V_x \hat{c}_x + \hat{c}_{x+1} + \hat{c}_{x-1})$ where $V_x$ is uniformly distributed in $[-0.3,0.3]$; we show a single disorder realization (no disorder average).
    In all three cases we take the ground state at half-filling, $q=L/2$, and we show the post-measurement profiles for a subsystem charge $q_A = 3L/4$. See Appendix~\ref{sec:ffprobs} for the free fermion formulas used to produce these density profiles.}
    \label{fig:3density_profiles_FF}
\end{figure}

We stress that, in our opinion, these results are surprising in that they are in stark contrast with the expectation for non-interacting particles, for instance for a Bose-Einstein condensate (BEC). Indeed, in a BEC the ground state is of the form
\begin{equation}
  ({\rm BEC}) \qquad  \left| \psi_q \right> =  \frac{1}{\sqrt{q!}} \left( \frac{1}{\sqrt{N}}\sum_{{\bf x}} \hat{b}^\dagger_{{\bf x}} \right)^q \left| 0 \right> ,
\end{equation}
where $\hat{b}_{\bf x}^\dagger$ is the boson creation operator on site ${\bf x}$, and $\left| 0 \right>$ is the vacuum. This state can be decomposed as  
$ \left| \psi_q \right> = \sum_{q_A=0}^q  \sqrt{ p(q_A) } \left| \psi^A_{q_A} \right> \otimes \left| \psi^{\bar{A}}_{q-q_A} \right>$ where $ \left| \psi^A_{q_A} \right> = \frac{1}{\sqrt{q_A!}} \left( \frac{1}{\sqrt{N_A}}\sum_{{\bf x} \in A} \hat{b}^\dagger_{{\bf x}} \right)^{q_A} \left| 0 \right>$ and $\left| \psi^{\bar{A}}_{q-q_A} \right>$ is the analogous state for the complement $\bar{A}$. 
Consequently, the post-measurement state in that case would simply be a product of two BEC states, one in $A$ with $q_A$ particles, and the other in $\bar{A}$ with $q-q_A$ particles,
\begin{equation}
   ({\rm BEC}) \qquad \left| \psi_{q,q_A} \right> \, = \, \left| \psi^A_{q_A} \right> \otimes \left| \psi^{\bar{A}}_{q-q_A} \right>.
\end{equation}
Thus, in this particular case, the post-measurement state would be trivial, with constant particle density both in $A$ and in $\bar{A}$, and with no correlations at all between $A$ and $\bar{A}$.

The BEC is in fact a degenerate case, and it is strikingly different from what we observe in more generic systems of interacting quantum particles and spins, where the post-measurement density profile is strongly altered by the observation of the (far from typical) subsystem charge. This occurs regardless of whether the Hamiltonian is gapped or gapless, and even in Hamiltonians with disorder. This is illustrated in Fig.~\ref{fig:3density_profiles_FF}, where the striking features listed above are found in three different free-fermion models in one dimension: one gapless Hamiltonian (the XX chain), one gapped model (the Su-Schrieffer-Heeger Hamiltonian) and one disordered Hamiltonian (the XX chain with random onsite potential, which leads to Anderson localization). The observation of post-measurement density bunching in these different models as well as in the spin models of Fig.~\ref{fig:findings}  confirms the universality of this phenomenon, which reveals an interesting signal of many-body correlations in atypical parts of many-body ground states. The rest of our paper is devoted to analyzing this phenomenon in greater detail by a combination of analytical arguments (Secs.~\ref{sec:imag_time_hydrodynamics} and \ref{sec:cartoon_wavefunction}) and numerics based on a specifically designed Quantum Monte Carlo approach (Secs.~\ref{sec:QMC} and \ref{sec:results}).

\section{Imaginary-time hydrodynamics}\label{sec:imag_time_hydrodynamics}

In this Section we introduce the imaginary-time hydrodynamic theory which underpins the bunching phenomenon described in this paper. The theory is adapted from Ref.~\cite{abanov2006hydrodynamics} by Abanov, who used it to analyze the emptiness formation probability, corresponding to the special case $q_A = 0$, in specific systems (namely Galilean-invariant systems and lattice free fermions systems).

The imaginary-time hydrodynamic approach consists in formulating an action principle in a coarse-grained theory, which relies on an effective Lagrangian density. Then the minimization of the action gives access to the scaling function (\ref{eq:scaling_f}) that describes the density profiles. An important point underlying this approach is that the resulting minimization problem should be non-degenerate. While we believe that for generic quantum many-body systems this is the case, there can exist physically relevant systems where the minimization problem is degenerate. In fact the Bose-Einstein condensate discussed in Section~\ref{sec:main_results} is precisely one of those systems. Another physically relevant example is the XXZ chain at $\Delta = -1 $, which will be discussed in more details in paragraph \ref{sec:results_1d_fss}.c below. Importantly both systems have an infinite compressibility. Thus we believe that the condition for applicability of the hydrodynamic approach of this Section is a finite (non-divergent, but possibly vanishing) compressibility.

As this Section is rather long and technical, we now briefly describe how it is organized. A summary of the main points will also be provided at the end, in subsection~\ref{subsec:summary_sectionIII}.

In subsection~\ref{subsec:scaling_pqA} we introduce the action principle and explain how it leads to the scaling (\ref{eq:scaling_pqA}) of the probability distribution $p(q_A)$, and in subsection~\ref{subsec:hydro_density_profiles} we explain why the same action principle can be used to compute the post-measurement density profiles. Subsections \ref{subsec:scaling_pqA} and \ref{subsec:hydro_density_profiles} are formulated in terms of a generic effective Lagrangian density. In subsection~\ref{subsec:Leff} we explain how to compute that  Lagrangian density in microscopic quantum model. Formulas (\ref{eq:def_mathcalE}) and (\ref{eq:Leff_from_E}) express the effective Lagrangian density in terms of the ground state energy of the microscopic model's Hamiltonian with a twist. They are a cornerstone of this paper, and they extend Abanov's  results~\cite{abanov2006hydrodynamics}, which were restricted to interacting Galilean-invariant systems or to non-interacting lattice systems, to the general case of interacting lattice systems. Formulas (\ref{eq:def_mathcalE}) and (\ref{eq:Leff_from_E}) are used extensively in the rest of the paper, in particular to produce the numerical hydrodynamic profiles that we will later compare to Quantum Monte Carlo calculations. In subsections~\ref{eq:discussion_minimization} and~\ref{subsec:saturated_argument} we analyze the mathematical structure of the minimization problem arising from the action principle, and argue that it implies the formation of the  `saturated' regions. In~\ref{subsec:XX_profile} we describe one free-fermion example where the full hydrodynamic program can be implemented analytically in full detail, culminating in analytical expressions for the post-measurement density profiles illustrated in Fig.~\ref{fig:xx_density_saddle}. That subsection can be skipped by readers not interested in the technical details specific to free fermion systems. In subsection~\ref{subsec:Bethe} we explain how the general formulas (\ref{eq:def_mathcalE}) and (\ref{eq:Leff_from_E}) can be exploited in the particular case of interacting integrable spin chains, by exploiting the structure of Bethe equations for efficient numerical calculations. This technique is used later on in the paper to produce numerical results for the XXZ chain. Again, this is a subsection that can be skipped by readers not interested in technical aspects specific to Bethe-Ansatz solvable models.

\subsection{Scaling of the probability $p(q_A)$}
\label{subsec:scaling_pqA}

We consider extended subsystems $A$ with many lattice sites $N_A$, and we want to find the scaling of the probability $p(q_A)$ with $N_A$ in the aforementioned regime where $q_A/N_A$ is a fixed fraction of order $O(1)$ and $N_A \gg 1$. In this subsection we explain why $p(q_A)$ must scale as claimed in Eq.~(\ref{eq:scaling_pqA}). Note that this equation means that the probability of observing large deviations of the subsystem density $\rho_A = q_A/N_A$ from the mean value $\rho = q/N$ decays faster than exponentially in $N_A$. In particular, in one-dimensional systems it decays as a Gaussian in the subsystem size.

To derive the scaling (\ref{eq:scaling_pqA}), we exploit an idea developed by Abanov for the emptiness formation probability in Ref.~\cite{abanov2006hydrodynamics}, which we adapt to our setup. We look at the expectation value
\begin{equation}
    \label{eq:ZAmotiv}
    Z_A(\lambda) = \left< \psi_q \right| e^{ \lambda \hat{Q}_A}\left| \psi_q \right> = \sum_{q_A} p(q_A) e^{\lambda q_A} ,
\end{equation}
which will give us access to $p(q_A)$ through a Legendre transform, see Eq.~(\ref{eq:fF}) below. $Z_A(\lambda)$ can be rewritten as an imaginary time evolution, starting from some arbitrary state $\left| \varphi \right>$ with total charge $q$ and non-zero overlap with the ground state $\left| \psi_q \right>$,
\begin{equation}
    \label{eq:ZA1}
   Z_A(\lambda) \, = \, \lim_{\tau\to\infty}
\frac{\big\langle \varphi \big|e^{-\tau \hat{H}}\,e^{\lambda \hat{Q}_A}\,e^{-\tau \hat{H}}\big|\varphi\big\rangle}
     {\big\langle \varphi \big|e^{-2\tau \hat{H}}\big| \varphi \big\rangle} .
\end{equation}
Here $e^{-\tau \hat{H}}$ is the projector on the ground state when $\tau \rightarrow \infty$, up to a factor $e^{-\tau E_0}$ that depends on the ground state energy $E_0$. That factor is cancelled by the denominator in Eq.~(\ref{eq:ZA1}).
The ratio in the r.h.s of (\ref{eq:ZA1}), when treated in the path integral formalism, is of the form
\begin{equation}
   Z_A(\lambda) \, = \,
\frac{\int [d\phi] e^{-\int_{-\infty}^\infty d\tau \sum_{\bf x}  \mathcal{L}[\phi({\bf x},\tau)]} e^{ \lambda \sum_{{\bf x} \in A} \rho({\bf x},\tau=0) } }{ \int [d\phi] e^{-\int_{-\infty}^\infty d\tau \sum_{\bf x}  \mathcal{L}[\phi({\bf x}, \tau)]}   }
\end{equation}
for some (generally multi-component) field $\phi({\bf x}, \tau)$ representing all the degrees of freedom. The Hamiltonian of Eq.~(\ref{eq:ZA1}) enters through the Lagrangian density $\mathcal{L}[\phi(\bf x,\tau)]$. The components of $\phi(\bf x,\tau)$ should correspond respectively to the charge density $\rho({\bf x}, \tau)$ and its associated current ${\bf j}({\bf x}, \tau)$, which are part of the local degrees of freedom of the system. The charge density and the current are not independent fields, as they are constrained by the continuity equation:
$
\partial_\tau \rho+\boldsymbol{\nabla}\!\cdot{\bf j}=0 .
$

Upon coarse-graining and integrating out all microscopic degrees of freedom
except the conserved density $\rho({\bf x},\tau)$ and its associated current
${\bf j}({\bf x},\tau)$, we obtain a hydrodynamic effective action of the form
\begin{equation}
S^{\rm eff}[\rho,{\bf j}]
=
\int d\tau\,d^d{\bf x}\,
\mathcal{L}^{\rm eff}(\rho,{\bf j}) .
\end{equation}
Since the U(1) charge is locally conserved, the functional integral is
restricted to configurations satisfying
\begin{equation}
\partial_\tau \rho+\boldsymbol{\nabla}\!\cdot{\bf j}=0 .
\end{equation}
Therefore,
\begin{equation}
\label{eq:ZA2}
Z_A(\lambda)
=
\frac{
\displaystyle
\int[d\rho\,d{\bf j}]\,
\exp\!\left[
-S^{\rm eff}[\rho,{\bf j}]
+
\lambda\int_A d^d{\bf x}\,
\rho({\bf x},0)
\right]
}{
\displaystyle
\int[d\rho\,d{\bf j}]\,
\exp\!\left[-S^{\rm eff}[\rho,{\bf j}]\right]
}.
\end{equation}

The path integrals in both the numerator and the denominator of (\ref{eq:ZA2}) can be evaluated in the saddle-point approximation. Let $(\rho_0 , j_0)$ be the configuration that minimizes the action in the denominator, $\int d\tau \, d^d{\bf x}\, \mathcal{L}^{\rm eff}$, and $(\rho_\lambda , j_\lambda)$ the one that minimizes the action in the numerator $\int d\tau \, d^d{\bf x}\, \mathcal{L}^{\rm eff} - \lambda \int_A d^d {\bf x} \,\rho$. The latter is the same as in the denominator with the addition of a  `defect' term at imaginary time $\tau = 0$ . 

We see that, if $\lambda$ is kept fixed while taking the limit of large $N_A$, then the bulk free energy $\int d\tau \, d^d{\bf x}\, \mathcal{L}^{\rm eff}$, which scales extensively with the $(d+1)$-dimensional volume of the system,  always dominates over the defect free energy, which is proportional to the area of the $d$-dimensional defect, in the determination of the saddle point. Then $(\rho_\lambda , j_\lambda)$ is identical to $(\rho_0 , j_0)$, which implies that $q_A = \int d^d {\bf x} \rho({\bf x}, \tau=0)$ is equal to the mean value $\rho N_A$. Thus, if $\lambda$ is of order $O(1)$, it cannot produce an extensive change in the subsystem charge in the thermodynamic limit.

To have a change in the saddle point configuration in the numerator of Eq.~(\ref{eq:ZA2}), we need the defect free energy to be of the same order as the bulk free energy. This requires to scale $\lambda$ with $N_A$, 
\begin{equation}
    \lambda  \propto N_A^{1/d} .
\end{equation}
When we do that, both terms can compete in the determination of the saddle point configuration, so that $(\rho_\lambda , j_\lambda)$ differs from $(\rho_0 , j_0)$ in an extensive region in the $d+1$-dimensional volume. Then we conclude that
\begin{equation}
    Z_A(\lambda) \, \propto \, \exp \left( N_A^{\frac{d+1}{d}} F( \lambda/N_A^{\frac{1}{d}} ) \right)  ,
\end{equation}
for some function $F$. Plugging this into Eq.~(\ref{eq:ZAmotiv}), we see that 
\begin{equation}
    \label{eq:scaling_ZA}
    \exp \left( N_A^{\frac{d+1}{d}} F( \tilde{\lambda} ) \right)  = 
\sum_{q_A} p(q_A) \exp \left(  N_A^{\frac{d+1}{d}}  \tilde{\lambda}  \rho_A \right)  
\end{equation}
with $\tilde{\lambda}= \lambda/N_A^{\frac{1}{d}} $ and $\rho_A= \frac{q_A}{N_A}$. Replacing the sum in the r.h.s by an integral that one evaluates by saddle-point in the limit of large $N_A$, one finds that $p(q_A)$ must scale as claimed in Eq.~(\ref{eq:scaling_pqA}), and that the function $F$ in Eq.~(\ref{eq:scaling_ZA}) is 
\begin{equation}
    \label{eq:Ff}
    F(\tilde{\lambda})\, = \, \underset{\rho_A}{\rm max} [ \rho_A \tilde{\lambda}  - I(\rho_A) ]   \, .
\end{equation}
Since the Legendre transform is involutive, this last relation may be rewritten as
\begin{equation}
    \label{eq:fF}
    I(\rho_A)  \,= \, \underset{\tilde{\lambda}}{\rm max} [ \tilde{\lambda} \rho_A - F(\tilde{\lambda}) ] \, .
\end{equation}
Therefore we conclude that $p(q_A)$ scales according to Eq.~(\ref{eq:scaling_pqA}), where the function $I$ is given by the Legendre transform~(\ref{eq:fF}).

\begin{figure*}[t]
\centering
\includegraphics{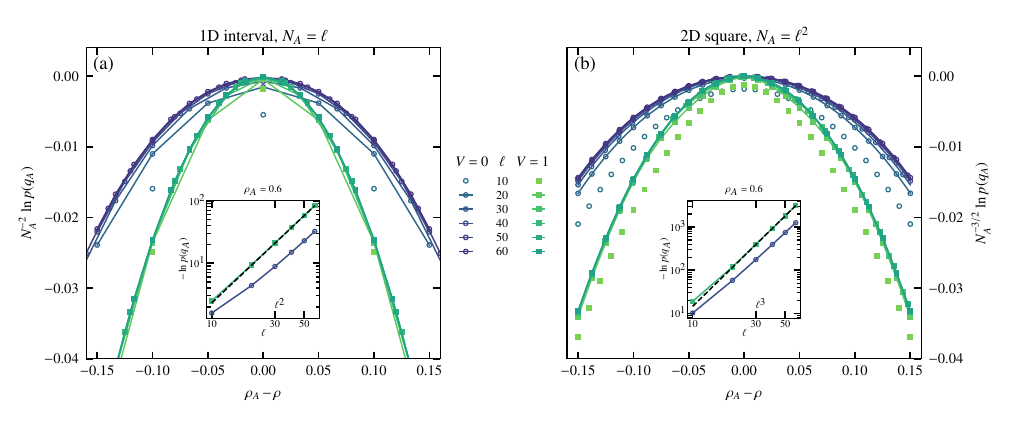}
\caption{Subsystem charge fluctuations of free fermions at half filling
($\rho=1/2$) in one and two spatial dimensions.
The subsystem $A$ is (a) an interval of $\ell$ sites on a
$1000$-site ring or (b) an $\ell\times\ell$ square on a periodic
$1000\times1000$ lattice. Blue circles denote the metal ($V=0$)
and green squares the insulator ($V=1$). Darker shades indicate
larger $\ell$. The main panels show the collapse of
$N_A^{-(d+1)/d}\ln p(q_A)$ as a function of $\rho_A-\rho$,
in accordance with Eq.~\eqref{eq:scaling_pqA}.
The log-log insets show $-\ln p(q_A)$ at fixed subsystem
density $\rho_A=0.6$. Dashed lines indicate the predicted
scaling $\ell^2$ in (a) and $\ell^3$ in (b).
For details of the free-fermion computation, see
Appendix~\ref{sec:ffprobs}.}
\label{fig:logpAcollapse}
\end{figure*}

To provide numerical support for Eq.~\eqref{eq:scaling_pqA},
we consider ground states of free fermions at half
filling in one and two dimensions. We set the
nearest-neighbor hopping amplitude to unity and introduce a
staggered potential $V(-1)^x$ in one dimension and a
checkerboard potential $V(-1)^{x+y}$ in two dimensions.
For $V=0$ the system is metallic, while for $V\neq0$ it is
insulating. As shown in Fig.~\ref{fig:logpAcollapse}, for
each dimension and potential, the curves of
$N_A^{-(d+1)/d}\ln p(q_A)$ approach a common limiting shape
as $N_A$ increases. The finite-size corrections are more
pronounced in the metallic case, particularly in two dimensions.

For simplicity, let us now restrict ourselves to one spatial
dimension. The simplest connection between
Eq.~\eqref{eq:scaling_pqA} and the structure of post-measurement states comes from considering emptiness formation probabilities. Conditioning on there being no particles $q_A=0$ in region $A$ we can ask about the probability that there are no particles in the larger (contiguous) region $A'$ of $N_A+1$ sites, which includes one additional site at the edge of $A$:
\begin{align}
    p(q_{A'}=0|q_A=0) = \exp\big(-[2N_A+1]I(0)\big).
\end{align}
Since this conditional probability is exponentially small in $N_A$, if the region $A$ is empty, then there \emph{is} a particle just outside of $A$ with probability exponentially close to unity.

In the regime of large density deviations, the occupations of nearby sites are therefore extremely highly correlated. The example above is indicative of the general phenomenon that we study throughout this work. If we condition on a large subsystem having a suppressed density, then immediately outside of that subsystem the density will saturate at its maximum value. Conversely, if we condition on the subsystem having an enhanced density, then just outside we will find voids containing no particles.

\subsection{Density profiles in the post-measured states}
\label{subsec:hydro_density_profiles}

The ideas of the previous subsection can be extended to analyze the density profile in the post-measured state $\left| \psi_{q,q_A} \right>$. Indeed, we can use the effective action of Eq.~(\ref{eq:ZA2}) to write expectation values of the form
\begin{equation}
    \label{eq:Olambda}
    \langle \hat{\mathcal{O}} \rangle_\lambda \, =
    \frac{1}{Z_A(\lambda)}
    \, \sum_{q_A} p(q_A) e^{\lambda q_A} \left< \psi_{q,q_A} \right| \hat{\mathcal{O}} \left| \psi_{q,q_A} \right>
\end{equation}
as (path) integrals over configurations of the density field $\rho({\bf x},\tau)$ and the associated current ${\bf j}({\bf x},\tau)$,
\begin{equation}
    \label{eq:expectOlambda}
    \langle \hat{\mathcal{O}} \rangle_\lambda \, = \,
\frac{\int [d\rho \, d {\bf j}] \mathcal{O}  \exp( -S^{\rm eff}_\lambda[\rho,{\bf j}] ) }{ \int [d\rho \, d {\bf j}]  \exp( -S^{\rm eff}_\lambda[\rho,{\bf j}] ) } ,
\end{equation}
with
\begin{equation}
    \label{eq:Seff}
    S_\lambda^{\rm eff}[\rho,{\bf j}] = \int d\tau \, d^d {\bf x} \, \mathcal{L}^{\rm eff} ( \rho, {\bf j})  -  \lambda \int_A d^d {\bf x} \, \rho({\bf x},0) \, . 
\end{equation}
In particular, this applies when the observable $\hat{O}$ is the charge density itself. Therefore one can get the density profile $\langle \hat{q}_{\bf x} \rangle_\lambda$ by minimizing the effective action (\ref{eq:Seff}), for $\lambda = N_A^{\frac{1}{d}} \tilde{\lambda}$ selected such that $q_A/N_A = {\rm argmax}_{\rho_A} [\tilde{\lambda} \rho_A - I(\rho_A)]$.  This gives the expectation value of the density in states (\ref{eq:Olambda}) with a subsystem charge peaked around the targeted $q_A$.

Strictly speaking, however, this is not yet the expectation value of the density  in the state $\left| \psi_{q,q_A} \right>$, but rather in a statistical mixture of states that all resemble $\left| \psi_{q,q_A} \right>$.
To project on a single state $\left| \psi_{q,q_A} \right>$, one can insert a projector $\hat{\Pi}_{q_A}$ in the form of the following Fourier transform,
\begin{equation}
    \label{eq:fourier}
   \hat{\Pi}_{q_A} \, = \,  \int_{-\pi}^\pi \frac{d\alpha}{2\pi} e^{i \alpha (\hat{Q}_A - q_A)}  \, ,
\end{equation}
before evaluating the expectation value (\ref{eq:expectOlambda}). This leads to
\begin{eqnarray}
    \label{eq:expectOpsi}
 \nonumber  && \left< \psi_{q,q_A} \right| \hat{q}_{\bf x} \left| \psi_{q,q_A} \right>  \, = \,  \\ 
&& \qquad  \frac{ \int \frac{d\alpha}{2\pi} e^{- i \alpha q_A} \int [d\rho \, d {\bf j} ] \rho({\bf x})  \exp( -S^{\rm eff}_{\lambda+ i \alpha} [\rho,{\bf j}] )  }{ \int \frac{d\alpha}{2\pi} e^{- i \alpha q_A}  \int [d\rho d {\bf j}]  \exp( -S^{\rm eff}_{\lambda + i \alpha} [\rho,{\bf j}] )  } .  \qquad 
\end{eqnarray}
This can be calculated by first finding the saddle point of the effective action (\ref{eq:Seff}). The profile obtained in this way does not differ from the one in Eq.~(\ref{eq:expectOlambda}), except for small fluctuations. So in the following we will focus first on the density profile obtained with Eq.~(\ref{eq:expectOlambda}).

\subsection{Extracting the Lagrangian density $\mathcal{L}^{\rm eff}(\rho,{\bf j})$ from a microscopic Hamiltonian with U(1) charge}

\label{subsec:Leff}

To implement the imaginary-time hydrodynamic approach, we need to know the effective Lagrangian density $\mathcal{L}^{\rm eff}(\rho,{\bf j})$, a quantity that is determined by  the underlying microscopic model. Here we relate $\mathcal{L}^{\rm eff}(\rho,{\bf j})$ to the microscopic Hamiltonian $\hat{H}$. The relation is given by Eqs.~(\ref{eq:def_mathcalE}) and (\ref{eq:Leff_from_E}) below.

To our knowledge, these equations are new. Indeed, the imaginary-time hydrodynamic approach, pioneered by Abanov in the context of the emptiness probability in Ref.~\cite{abanov2006hydrodynamics}, has been applied to free fermion models~\cite{baik2007discrete,kenyon2007limit,stephan2014emptiness,pallister2025phase,bezzaz2026logarithmic,jordan2026arctic}, to Galilean-invariant interacting models~\cite{abanov2003emptiness,yeh2020emptiness,abanov2024emptiness,khanikati2026emptiness,abanov2026emptiness}, and to two-dimensional classical stat-mech models that cannot be mapped to free fermions~\cite{allison2005numerical,colomo2008emptiness,reshetikhin2010lectures,reshetikhin2018limit,granet2019inhomogeneous}. All these previous works have determined the Lagrangian density $\mathcal{L}^{\rm eff}(\rho, {\bf j})$ from the microscopic model under scrutiny. However, to our knowledge, this was never done for lattice (i.e. non-Galilean-invariant) interacting quantum Hamiltonians, and in such systems it was not known how to express the effective Lagrangian density $\mathcal{L}^{\rm eff} (\rho, {\bf j})$. Here we fill this gap with our Eqs.~(\ref{eq:def_mathcalE})-(\ref{eq:Leff_from_E}).

We will give a direct path-integral argument. For concreteness, consider a translation-invariant one-dimensional lattice Hamiltonian with a conserved U(1) charge,
\begin{equation}
\hat{H}=\sum_x \hat{h}_x,
\qquad
\hat{Q}=\sum_x \hat{q}_x,
\qquad
[\hat{H},\hat{Q}]=0.
\end{equation}
The corresponding local current operator $\hat{j}_x$ is defined through the imaginary-time continuity equation
\begin{equation}
\partial_\tau \hat{q}_x
+
\hat{j}_{x+1}-\hat{j}_x
=0,
\qquad
\partial_\tau \hat{q}_x=[\hat{H},\hat{q}_x].
\end{equation}
We introduce a uniform imaginary gauge field $\varphi$ coupled to the conserved U(1) charge. On an infinite or open chain away from the boundaries, this deformation can be written locally as
\begin{equation}
\hat{H}_\varphi
=
e^{\varphi \hat{P}}
\hat{H}
e^{-\varphi \hat{P}},
\qquad
\hat{P}=\sum_x x \hat{q}_x  ,
\end{equation}
where $\hat{P}$ is the charge-polarization operator. If
$\ket{\eta}$ and $\ket{\eta'}$ are eigenstates of all the local charge
operators, a matrix element of the deformed Hamiltonian is therefore
\begin{equation}
\label{eq:twisted_matrix_element_main}
\bra{\eta'}\hat{H}_\varphi\ket{\eta}
=
e^{\varphi d(\eta',\eta)}
\bra{\eta'}\hat{H}\ket{\eta},
\end{equation}
where
\begin{equation}
d(\eta',\eta)
=
\sum_x x
\big(q'_x-q_x\big)
\end{equation}
is the total signed charge transported across bonds during that transition, where $q_x$ and $q_x'$ are the components of 
$\ket{\eta}$ and $\ket{\eta'}$ on site $x$ respectively.
Thus a
process transporting one unit of charge by one lattice spacing to the right
(left) is weighted by $e^{+\varphi}$ ($e^{-\varphi}$).

On a periodic chain, the expression above should not be interpreted as a
global similarity transformation, which would leave the spectrum unchanged.
Rather, $\varphi$ specifies a uniform imaginary gauge field on the bonds.
By a gauge transformation this uniform field can be moved to a single bond,
where it appears as a boundary twist. The corresponding total twist around a
ring of length $L$ is $\Phi=\varphi L$.
Explicitly,
\begin{equation}
    \label{eq:finite-twisted-Hamiltonian}
    \hat{H}_{\varphi}
    =
    \sum_{x=1}^{L-1}\hat{h}_{x,x+1}
    +
    e^{L\varphi\hat{q}_1}\,
    \hat{h}_{L,1}\,
    e^{-L\varphi\hat{q}_1}.
\end{equation}
Consequently, a term transporting $m$ units of charge from site $L$ to
site $1$ is multiplied by $e^{mL\phi}$, whereas the reverse process is
multiplied by $e^{-mL\phi}$.

It follows that the imaginary twist acts as a counting field for the
integrated current. For a trajectory on a chain of length $L$ and imaginary
time extent $\beta$, define
\begin{equation}
\mathcal{J}
=
\int_0^\beta d\tau
\int_0^L dx\,
j(x,\tau).
\end{equation}
The product of the microscopic factors associated with all charge-transfer
events along the trajectory is then $e^{\varphi\mathcal{J}}$.

Using the hydrodynamic effective path-integral representation introduced
above, the imaginary twist modifies the effective action according to
\begin{equation}
    \label{eq:eff_action_phi}
S^{\rm eff}[\rho,j]
\longrightarrow
S^{\rm eff}_\varphi[\rho,j]
=
\int_0^\beta d\tau
\int_0^L dx\,
\left[
\mathcal{L}^{\rm eff}(\rho,j)-\varphi j
\right].
\end{equation}
Therefore, in the path-integral formulation, the partition function of the twisted Hamiltonian becomes
\begin{eqnarray}
\label{eq:path_integral_twisted}
\operatorname{Tr}_{N}e^{-\beta\hat{H}_\varphi}
& = &
\int[d\rho\,dj]\,
e^{-S^{\rm eff}_\varphi[\rho,j]} ,
\end{eqnarray}
where the functional integral is restricted to fields satisfying
$\partial_\tau\rho+\partial_x j=0$ and to the sector of fixed total charge
$N$. Here it is important to stress one subtlety about the path integral in the right-hand side and the definition of $S^{\rm eff}_\varphi$, which can be seen by performing a saddle-point integration. For small fluctuations around the constant mean density $\rho = q/N$ and constant current $j$ that minimizes $S^{\rm eff}_\varphi$, the right-hand side of (\ref{eq:path_integral_twisted}) is approximated by
\begin{eqnarray*}
\nonumber  & & e^{- S^{\rm eff}_\varphi [\rho,j] } \int [d \delta \rho \, d \delta j] \,
e^{-S^{\rm eff}_\varphi[\rho + \delta_\rho , j + \delta j] + S^{\rm eff}_\varphi[\rho, j ] } \\
\nonumber & & \simeq  \,e^{- S^{\rm eff}_\varphi [ \rho, j ] }
\int[d\rho\,dj]\,
e^{ - \frac{1}{2}  \int dx d \tau   \left( \begin{array}{cc} \delta \rho & \delta j \end{array} \right) {\rm Hess} (S^{\rm eff}_\varphi) \left( \begin{array}{c} \delta \rho \\ \delta j \end{array} \right) }  \\
 & & =  \,e^{- S_\varphi^{\rm eff} [ \rho, j ] }
\, \det \left( {\rm Hess} (S^{\rm eff}_\varphi) \right)^{-\frac{1}{2}} \, .
\end{eqnarray*}
The `fluctuation determinant' that appears here is in general UV-divergent, so it needs to be properly regularized, and consequently the effective action $S^{\rm eff}_\varphi[\rho,j]$ itself depends on that regularization. However we may always choose a regularization scheme such that the determinant does not contribute to the extensive part of the free energy, i.e. such that $\lim_{\beta , L \rightarrow \infty} \frac{1}{\beta L} \log \det \left( {\rm Hess} (S^{\rm eff}_\varphi) \right) = 0$. (For instance, standard zeta-regularization possesses this property.) Then all the extensive part of the free energy is inside the effective action $S^{\rm eff}_{\varphi}[\rho, j]$, and the contribution from the fluctuations is always subleading in the path integral (\ref{eq:path_integral_twisted}).

Having lifted this ambiguity about our path-integral formulation, let us now define
the ground-state energy density of the twisted Hamiltonian by
\begin{equation}
\label{eq:def_mathcalE}
\mathcal E(\rho,\varphi)
=
\lim_{L\to\infty}
\lim_{\beta\to\infty}
\left[
-\frac{1}{\beta L}
\log \operatorname{Tr}_{N}
e^{-\beta \hat{H}_\varphi}
\right],
\quad
\frac{N}{L}=\rho.
\end{equation}
Taking the thermodynamic limit on both sides of (\ref{eq:path_integral_twisted}) leads to 
$\mathcal E(\rho,\varphi)
=
\min_j
\left[
\mathcal L^{\rm eff}(\rho,j)-\varphi j
\right]$. Thus the effective Lagrangian density can be obtained directly from the twisted ground-state energy by the inverse Legendre transform,
\begin{equation}
\label{eq:Leff_from_E}
\mathcal L^{\rm eff}(\rho,j)
=
\sup_\varphi
\left[
\mathcal E(\rho,\varphi)+\varphi j
\right].
\end{equation}
When the two functions are differentiable, the corresponding saddle-point relations are
\begin{equation}
\label{eq:E_current_relation}
j=-\frac{\partial\mathcal E}{\partial\varphi},
\qquad
\varphi=
\frac{\partial\mathcal L^{\rm eff}}{\partial j}.
\end{equation}

Equations~\eqref{eq:def_mathcalE},  \eqref{eq:Leff_from_E} are the main result of this Section. They provide a practical microscopic route to the effective Lagrangian density used in the hydrodynamic theory: one must first compute the ground-state energy density $\mathcal E(\rho,\varphi)$ of the microscopic Hamiltonian in the presence of an imaginary U(1) twist, and then perform the Legendre transform. The latter step is sometimes not necessary, as it is sometimes convenient to work directly with $\mathcal E(\rho,\varphi)$, rather than with $L^{\rm eff}(\rho, j)$. We will see examples of this below.

In the rest of this paper, it is convenient to restrict to models where $\mathcal E(\rho,\varphi)$ and $L^{\rm eff}(\rho, j)$ are real-valued. A sufficient condition for this is that the
untwisted Hamiltonian is parity invariant, $ \hat{\mathcal{P}} \hat{H} \hat{\mathcal{P}}^{-1}  = \hat{H}$, with $\hat{\mathcal{P}}$ the parity transformation. Indeed, since parity
reverses the direction of charge transport, one has
\begin{equation}
    \hat{\mathcal{P}}\hat{H}_{\varphi}\hat{\mathcal{P}}^{-1}
    =
    \hat{H}_{-\varphi} .
\end{equation}
 Moreover, the Hermiticity of the untwisted Hamiltonian implies
$\hat{H}_{\varphi}^\dagger=\hat{H}_{-\varphi}$. Hence
\begin{equation}
    \operatorname{Spec}\hat{H}_{\varphi}
    =
    \operatorname{Spec}\hat{H}_{\varphi}^*,
\end{equation}
so that
$\operatorname{Tr}_{N}e^{-\beta\hat{H}_{\varphi}}$ is real. The ground-state energy defined by Eq.~(\ref{eq:def_mathcalE})
is therefore real. Unless stated otherwise, the models considered throughout this paper will always be parity-symmetric.

\subsection{Discussion of the minimization problem}
\label{eq:discussion_minimization}

The next step in the imaginary-time hydrodynamic approach is to minimize the effective action (\ref{eq:Seff}) under the constraint $\partial_{\tau} \rho + \partial_x j = 0$. This is a hard task in general, and it must be done case-by-case, depending on the specific form of the Lagrangian density. However, there are a few interesting facts that are generally valid and are worth pointing out. This is what we discuss here.

First, the constraint provided by the continuity equation is most easily implemented by introducing a {\it height field} $h(x,\tau)$~\cite{abanov2006hydrodynamics}, defined such that
\begin{equation}
   \rho(x,\tau)= \partial_x h(x,\tau),
  \qquad
   j (x,\tau) =-\partial_\tau h (x,\tau) .
\end{equation}
Then one must minimise
\begin{equation}
    \label{eq:Seff_h}
    S^{\rm eff}_\lambda[h]
    =
    \int d\tau\,dx\,
    \mathcal L^{\rm eff}
    \bigl(\partial_xh,-\partial_\tau h\bigr)
    -
    \lambda\int_{-\ell/2}^{\ell/2}dx\,
    \partial_xh(x,0).
\end{equation}
From now on, let us assume that the subsystem $A$ is the interval $[-\ell/2,\ell/2]$. Then the second term becomes $- \lambda \int_A (\partial_x h) dx = \lambda [h (-\ell/2,\tau=0) - h(\ell/2,\tau=0)]$.
Thus, away from the two `cut' points $(x,\tau) = (\pm \ell/2,0)$, the second term in (\ref{eq:Seff_h}) does not play any role in the Euler-Lagrange equations.

The localized term nevertheless produces a matching condition at
$\tau=0$. Splitting the time integral into the regions $\tau<0$ and
$\tau>0$, and defining the spacetime-varying field
$\varphi(x,\tau)=\partial\mathcal L^{\rm eff}/\partial j$ (which reduces to Eq.~\eqref{eq:E_current_relation} in the homogeneous case), the terms in the
variation supported at $\tau=0$ are
\begin{equation}
\begin{aligned}
    \left.\delta S^{\rm eff}_\lambda\right|_{\tau=0}
    ={}&
    \int dx\,
    \left[
        \varphi(x,0^+)-\varphi(x,0^-)
    \right]\delta h(x,0)
    \\
    &+
    \lambda\,\delta h(-\ell/2,0)
    -
    \lambda\,\delta h(\ell/2,0).
\end{aligned}
\end{equation}
Since $\delta h(x,0)$ is arbitrary, this gives the jump condition
\begin{equation}
    \varphi(x,0^+)-\varphi(x,0^-)
    =
    \lambda\left[
        \delta(x-\ell/2)-\delta(x+\ell/2)
    \right].
\end{equation}

Away from the two cut points, and wherever the density $\rho$ is strictly between zero and the maximal lattice density, the Euler-Lagrange equation $\partial_\tau \frac{\partial \mathcal{L}^{\rm eff}} {\partial (\partial_\tau h)} +  \partial_x \frac{\partial \mathcal{L}^{\rm eff}} {\partial (\partial_x h)} = 0$ must hold. Note that  the latter equation can also be written as
\begin{equation}
\label{eq:Euler_Lagrange}
    \frac{\partial}{\partial \tau} \left( \frac{\partial \mathcal{L}^{\rm eff}}{\partial j} \right) -  \frac{\partial}{\partial x} \left(  \frac{\partial \mathcal{L}^{\rm eff}}{\partial \rho}\right) = 0 .
\end{equation}
It is interesting to rewrite this equation in terms of the conjugate variable $\varphi$ and of $\mathcal{E}(\rho, \varphi)$. After some simple manipulations one finds that Eq.~(\ref{eq:Euler_Lagrange}) is equivalent to
\begin{subequations}
\label{eq:2ham_coupled}
    \begin{equation}
    \label{eq:ham-a}
        \frac{\partial \varphi}{\partial \tau} - \frac{\partial}{\partial x} \left( \frac{\partial \mathcal{E}}{\partial \rho} \right) \, = \, 0 \, ,
    \end{equation}
while the continuity equation becomes, thanks to Eq.~(\ref{eq:E_current_relation}),
 \begin{equation}
 \label{eq:ham-b}
        \frac{\partial \rho}{\partial \tau} - \frac{\partial}{\partial x} \left( \frac{\partial \mathcal{E}}{\partial \varphi} \right) \, = \, 0 \, .
    \end{equation}
\end{subequations}

The minimization problem can thus be summarized as
\begin{equation}
    \label{eq:minimization_summary}
    \left\{
    \begin{array}{rcl}
    \displaystyle
    \partial_\tau\rho
    -
    \partial_x\left(
        \frac{\partial\mathcal E}{\partial\varphi}
    \right)
    &=&0,
    \\[3mm]
    \displaystyle
    \partial_\tau\varphi
    -
    \partial_x\left(
        \frac{\partial\mathcal E}{\partial\rho}
    \right)
    &=&0,
    \\[3mm]
    \displaystyle
    \varphi(x,0^+)-\varphi(x,0^-)
    &=&
    \displaystyle
    \lambda\left[
        \delta(x-\ell/2)-\delta(x+\ell/2)
    \right].
    \end{array}
    \right.
\end{equation}
These equations are supplemented by the asymptotic conditions
\begin{equation}
    \rho(x,\tau)\longrightarrow\rho_\infty,
    \qquad
    \varphi(x,\tau)\longrightarrow0,
    \qquad
    j(x,\tau)\longrightarrow0,
\end{equation}
far from the measurement insertion, together with conservation of the
total charge.

In order for a solution to be a stable minimum of the action (\ref{eq:Seff_h}), 
a sufficient condition is that the
Hessian matrix of $\mathcal{L}^{\rm eff}$,
\begin{equation}
{\rm Hess}(\mathcal{L}^{\rm eff})=
\begin{pmatrix}
\partial_\rho^2\mathcal{L}^{\rm eff} &
\partial_\rho\partial_j\mathcal{L}^{\rm eff}\\
\partial_\rho\partial_j\mathcal{L}^{\rm eff} &
\partial_j^2\mathcal{L}^{\rm eff}
\end{pmatrix},
\end{equation}
be positive definite along the solution.
This condition is, however, stronger than necessary for
the existence of a stable minimum. In particular, the
Lagrangian density may be strictly convex even when its
Hessian is not defined everywhere, as happens for free
fermions with a staggered potential at half-filling.

A physically relevant example where the minimization
problem becomes degenerate is the Bose--Einstein
condensate discussed in subsection~\ref{sec:main_results}.
Indeed, for free bosons on a one-dimensional lattice with
dispersion $\varepsilon(k)=-\cos k$, one can show using
formulas (\ref{eq:def_mathcalE}) and (\ref{eq:Leff_from_E})
that $\mathcal{E}(\rho,\varphi)=-\rho\cosh\varphi$ and
therefore
\begin{equation}
\mathcal{L}^{\rm eff}(\rho,j)
=j\,{\rm arcsinh}(j/\rho)-\sqrt{\rho^2+j^2}.
\end{equation}
Thus the Hessian is
\begin{equation}
{\rm Hess}(\mathcal{L}^{\rm eff})
=\frac{1}{\sqrt{\rho^2+j^2}}
\begin{pmatrix}
j^2/\rho^2 & -j/\rho\\
-j/\rho & 1
\end{pmatrix},
\end{equation}
which has one vanishing eigenvalue.
In particular, since
$\mathcal{L}^{\rm eff}(\rho,0)=-\rho$,
all time-independent density profiles with zero current
have the same action at fixed total charge.
Gradient corrections to the effective
Lagrangian density become essential for determining
the post-measurement density profile.

In the following, we restrict ourselves to systems
for which the above minimization problem admits a stable
minimum and the local Lagrangian density determines
the leading contribution to the excess action.

The equations (\ref{eq:minimization_summary}) can be viewed as the classical Hamilton equations for the
field $h$. At fixed $\tau$, the Lagrangian functional is
obtained by integrating the Lagrangian density over space,
\[
L^{\rm eff}[h,\partial_\tau h]
:=
\int dx\,
\mathcal{L}^{\rm eff}
\bigl(\partial_x h,-\partial_\tau h\bigr).
\]
The canonical momentum field conjugate to $h$ is therefore
\[
p_h
:=
\frac{\delta L^{\rm eff}}
{\delta(\partial_\tau h)}
=
-\frac{\partial\mathcal{L}^{\rm eff}}{\partial j}
=
-\varphi.
\]
Similarly, the Hamiltonian functional is obtained by integrating the
Hamiltonian density,
\[
H^{\rm eff}[h,p_h]
:=
\int dx\,
\mathcal{H}^{\rm eff}\bigl(\partial_x h,-p_h\bigr).
\]
with $\mathcal{H}^{\rm eff}=-\mathcal{E}$. In terms of the canonical pair
$(h,p_h)$, Eqs.~\eqref{eq:2ham_coupled} can then be written in the standard
Hamiltonian form
\begin{equation}
\partial_\tau h
=
\frac{\delta H^{\rm eff}}{\delta p_h},
\qquad
\partial_\tau p_h
=
-\frac{\delta H^{\rm eff}}{\delta h}.
\end{equation}

Note that Eq.~\eqref{eq:ham-a} implies a conservation law for the field
$\varphi$. This follows from the fact that the Lagrangian depends on $h$
only through its derivatives, and is therefore invariant under the global
shift $h\rightarrow h+\mathrm{const}$. By Noether's theorem, this symmetry
gives rise to a conservation law, which is precisely Eq.~\eqref{eq:ham-a}.

The effective energy density $\mathcal{E}$ also satisfies a conservation
law. Indeed, using Eqs.~\eqref{eq:2ham_coupled},
\[
\partial_\tau \mathcal{E}
=
(\partial_\rho\mathcal{E})\,\partial_\tau\rho
+
(\partial_\varphi\mathcal{E})\,\partial_\tau\varphi
=
\partial_x\!\left[
(\partial_\rho\mathcal{E})(\partial_\varphi\mathcal{E})
\right].
\]
This is the usual conservation of the Hamiltonian associated with the
absence of any explicit time dependence in the Lagrangian.

\subsection{Emergence of saturated regions in the conditioned density profile}

\label{subsec:saturated_argument}

Assume that the local charge is bounded,
$q_-\leq q_x\leq q_+$, and denote by $\ket{\eta_\pm}$ the completely
saturated configurations, in which $q_x=q_\pm$ at every site.
If
\begin{equation}
    \bra{\eta'}\hat{H}\ket{\eta_\pm}\neq0,
\end{equation}
charge conservation requires $\sum_xq'_x=Lq_\pm$. Since the local
charge is bounded, this implies that $q'_x=q_\pm$ at every site and,
therefore,
\begin{equation}
    d(\eta',\eta_\pm)=0.
\end{equation}
It then follows from Eq.~\eqref{eq:twisted_matrix_element_main} that
\begin{equation}
    \bra{\eta'}\hat{H}_\varphi\ket{\eta_\pm}
    =
    \bra{\eta'}\hat{H}\ket{\eta_\pm}.
\end{equation}
The twist thus acts trivially in the saturated sectors, leading to a
vanishing current in these sectors:
\begin{equation}
    \mathcal E(\rho_\pm,\varphi)
    =
    \mathcal E(\rho_\pm,0),
    \qquad
    j(\rho_\pm,\varphi)=0.
\end{equation}
As a simple example, the current in a fermionic model vanishes in the
empty state, since there are no fermions to transport.

We have also seen that parity or time-reversal invariance implies that
$\mathcal E(\rho,\varphi)$ is even in $\varphi$. Assume additionally
that $\mathcal E(\rho,\varphi)$ is differentiable and strictly concave
in $\varphi$ for every nonsaturated density
$\rho_-<\rho<\rho_+$. In this fluid region, the current then vanishes if
and only if $\varphi=0$.

For a time-reflection-symmetric saddle, $\varphi$ is odd in $\tau$.
Since $j=-\partial_\varphi\mathcal E$ is odd in $\varphi$, the current
is also odd in imaginary time:
\begin{equation}
    j(x,-\tau)=-j(x,\tau).
\end{equation}
Consequently, at every regular point where the current is continuous
through $\tau=0$,
\begin{equation}
    j(x,0)=0.
\end{equation}

Under the preceding assumptions, the current can therefore vanish only in
either of the following cases:
\begin{enumerate}
    \item $\varphi=0$;
    \item the density is saturated.
\end{enumerate}

Away from the endpoints of $A$, the fluid part of the profile has
$\varphi(x,0)=0$. Near the endpoints, however, the boundary condition
derived in the previous subsection forces $\varphi$ to change rapidly. Hence around these endpoints, we can not enforce the current to vanish through $\varphi=0$ and there will be regions in which
the density is saturated. We will see concrete examples of this
phenomenon in the following subsection.

\subsection{Example: exact post-measurement density profiles in the XX chain}
\label{subsec:XX_profile}

In general, implementing the above program analytically is hard. It can be done for models that map to free fermions~\cite{abanov2006hydrodynamics,stephan2014emptiness,pallister2025phase,bezzaz2026logarithmic,jordan2026arctic} and, to some extent, in some integrable models~\cite{yeh2020emptiness,khanikati2026emptiness,abanov2024emptiness,abanov2026emptiness}. For other models it must be implemented numerically. In this subsection we give one example of a model in one dimension that maps to free fermions  where the full program sketched above can be carried out analytically, from the computation of the effective Lagrangian density $\mathcal{L}^{\rm eff}(\rho, j)$ to the solution of the minimization problem that gives the density profile in the state $\left| \psi_{q,q_A} \right>$. This model is the XX spin chain, with the Hamiltonian
\begin{equation}
\hat{H} =-\frac12\sum_{x\in\mathbb Z}
\left(
\hat{\sigma}_x^+\hat{\sigma}_{x+1}^-+
\hat{\sigma}_x^-\hat{\sigma}_{x+1}^+
\right)
\end{equation}
where $\hat{\sigma}^{\pm}_x$ are the Pauli matrices acting on the spin-$1/2$ degree of freedom on site $x$. It is well known that, when it is rewritten in terms of the Jordan-Wigner fermions
$\hat{c}^\dagger_x = \left( \prod_{j< x} \hat{\sigma}^z_j \right) \hat{\sigma}^+_x$, this Hamiltonian is quadratic, with a dispersion relation $\varepsilon(k) = -\cos k$,
\begin{eqnarray}
    \label{eq:Ham_XX}
\nonumber \hat{H}  &= & -\frac{1}{2} \sum_{x \in \mathbb{Z}} \hat{c}_x^\dagger \hat{c}_{x+1} +  \hat{c}_{x+1}^\dagger \hat{c}_x \\
    &= &  \int_{-\pi}^\pi \frac{dk}{2\pi}  \varepsilon(k) \hat{c}^\dagger(k) \hat{c}(k) .
\end{eqnarray}
Here $\hat{c}^\dagger(k) = \sum_x e^{i k x} \hat{c}^\dagger_x$ is the Fourier mode of the fermion creation operator.

\subsubsection{Effective Lagrangian density for the XX chain}

Let us apply the main formulas (\ref{eq:def_mathcalE}) and (\ref{eq:Leff_from_E}) of subsection~\ref{subsec:Leff} to evaluate the effective Lagrangian density $\mathcal{L}^{\rm eff}(\rho,j)$. We consider the Hamiltonian (\ref{eq:Ham_XX}) on a finite chain of length $L$ with (Euclidean) twisted boundary conditions for the fermions,
\begin{eqnarray}
 \nonumber   \hat{c}^\dagger_{x+L} &=& e^{\varphi L \hat{c}_x^\dagger \hat{c}_x}\, \hat{c}^\dagger_x  \, e^{-\varphi L \hat{c}_x^\dagger \hat{c}_x} \\
    &=& e^{\varphi L} \hat{c}^\dagger_{x} \, ,
 \end{eqnarray}
which leads to the following quantization condition in momentum space,
\begin{equation}
    \label{eq:twisted_k}
    k = \frac{2\pi n}{L} + i \varphi , \qquad n \in \mathbb{Z} .
\end{equation}
Here we are assuming that the number $N$ of fermions is odd, such that when $\varphi=0$ the boundary conditions are periodic. For $N$ even the fermion boundary conditions would be antiperiodic and we would need to replace `$n$' by `$n+1/2$' in Eq.~(\ref{eq:twisted_k}). Now, the `ground state energy' in the sector with $N$ fermions is
\begin{equation}
   E^{\rm g.s.}_{N,L} (\varphi) \, = \,  \min_{K_N} \left[ {\rm Re} \, \sum_{k \in K_N } \varepsilon (k) \right] \, ,
\end{equation}
where the $K_N$'s are sets of $N$ non-equivalent lattice momenta $k$ satisfying the quantization condition (\ref{eq:twisted_k}), and the minimum is taken over all such sets. Since $\varepsilon(k) = -\cos k = -\cos \left( \frac{2\pi n}{L} + i \varphi \right) = - \cosh \varphi \cos  \frac{2\pi n}{L}  + i \sinh \varphi  \sin  \frac{2\pi n}{L}$, we see that the minimum of the real part is obtained for $n = - \frac{N-1}{2}, - \frac{N-1}{2} + 1, \dots, \frac{N-1}{2}- 1, \frac{N-1}{2}$. Thus
\begin{eqnarray}
    E^{\rm g.s.}_{N,L} &=& \sum_{n = - (N-1)/2}^{(N-1)/2} \varepsilon (\frac{2\pi n}{L} + i \varphi) \\
 \nonumber   & \underset{N,L \rightarrow \infty}{\simeq} & L \int_{-\pi \rho}^{\pi \rho} \frac{dp}{2\pi} \varepsilon (p + i \varphi) \, = \, L \, \frac{ - \sin (\pi \rho) \cosh  \varphi }{\pi} . 
\end{eqnarray}
We can read off the ground state energy density of the twisted Hamiltonian:
\begin{equation}
    \mathcal{E}(\rho, \varphi) \, = \, -\frac{  \sin (\pi \rho) \cosh  \varphi }{\pi} \, .
\end{equation}
The current is related to $\varphi$ by Eq.~(\ref{eq:E_current_relation}),
\begin{eqnarray}
  j &=& - \frac{\partial  \mathcal{E} (\varphi,\rho)}{\partial \varphi} \, = \,  \frac{\sin (\pi \rho) \sinh \varphi}{\pi} , 
\end{eqnarray}
and taking the Legendre transform of $\mathcal{E} (\varphi,\rho)$, one arrives at the effective Lagrangian density for the XX chain,
\begin{equation}
    \mathcal{L}^{\rm eff} (\rho, j) \,  = \,  {\rm arcsinh} \left( \frac{\pi j}{\sin \pi \rho} \right) j  -
  \sqrt{ \left( \frac{\sin \pi\rho}{\pi} \right)^2 + j^2}  .
\end{equation}

\subsubsection{Solution of the minimization problem for the XX chain}

One can then plug that result into the effective action (\ref{eq:Seff}) to obtain a coarse-grained hydrodynamic description of our XX spin chain. As we saw in subsection~\ref{eq:discussion_minimization}, the Euler-Lagrange equation and the continuity equation are equivalent to Eqs.~(\ref{eq:2ham_coupled}). Here there is an additional simplification that occurs, already pointed out by Abanov for general free fermion models~\cite{abanov2006hydrodynamics}, coming from the fact that the energy density $\mathcal{E}(\rho,\varphi)$ is of the form
\begin{equation}
    \label{eq:splitting}
    \mathcal{E}(\rho, \varphi) \, = \, - \frac{\sin z}{2\pi} - \frac{\sin \bar{z}}{2\pi}, \qquad z = \pi \rho + i \varphi \, .
\end{equation}
Indeed, Eqs.~(\ref{eq:2ham_coupled}) can be rewritten as
\begin{equation}
    \partial_\tau z - i 2 \pi \partial_x (\partial_z  \mathcal{E}) = 0 \, , \qquad   \partial_\tau \bar{z} + i 2 \pi \partial_x (\partial_{\bar{z}}  \mathcal{E}) = 0 \, ,
\end{equation}
where $\partial_z = \frac{1}{2} ( \frac{1}{\pi}\partial_\rho - i \partial_\varphi) $ and $\partial_{\bar{z}} = \frac{1}{2} ( \frac{1}{\pi}\partial_\rho + i \partial_\varphi)$. Because of (\ref{eq:splitting}), we see that the evolution equations for $z(x,\tau)$ and $\bar{z}(x,\tau)$ completely decouple. In fact, the evolution equation is equivalent to the {\it complex Burgers equation}~\cite{abanov2006hydrodynamics,kenyon2007limit},
\begin{equation}    \label{eq:complex_Burgers}
    \partial_\tau \zeta - i \zeta  \partial_x \zeta = 0 
\end{equation}
for the complex-valued function
\begin{equation}
    \zeta(x,\tau) \, = \, \sin z(x,\tau) \, = \, \sin (\pi \rho(x,\tau) +  i \varphi(x,\tau)) \, .
\end{equation}
The method of characteristics tells us that any solution to the complex Burgers equation (\ref{eq:complex_Burgers})  automatically satisfies 
\begin{equation}
    \label{eq:ODE}
    \zeta (x,\tau) = F (x + i \tau \zeta(x,\tau) ) ,
\end{equation}
for some complex-analytic function $F$ that depends on the boundary conditions for the minimization problem.

At $\tau=0$, the function $F$ determines $z$ through
\begin{equation}
    \sin z(x,0)=F(x+i0),
\end{equation}
where the branch is fixed by requiring
$z(x,0)\rightarrow\pi\rho_\infty$ as $|x|\rightarrow\infty$.
The density profile is then
\begin{equation}
    \label{eq:density_XX}
    \rho(x,0)=\frac{1}{\pi}\operatorname{Re}z(x,0).
\end{equation}
The real part is important here because, as we shall see below, the saddle
generically contains regions in which the density is saturated at either
$\rho=0$ or $\rho=1$.

\begin{figure*}[t]
    \centering
\begin{minipage}{0.7\textwidth}
        \textbf{(a)}
        \centering
        \includegraphics[width=\linewidth]
        {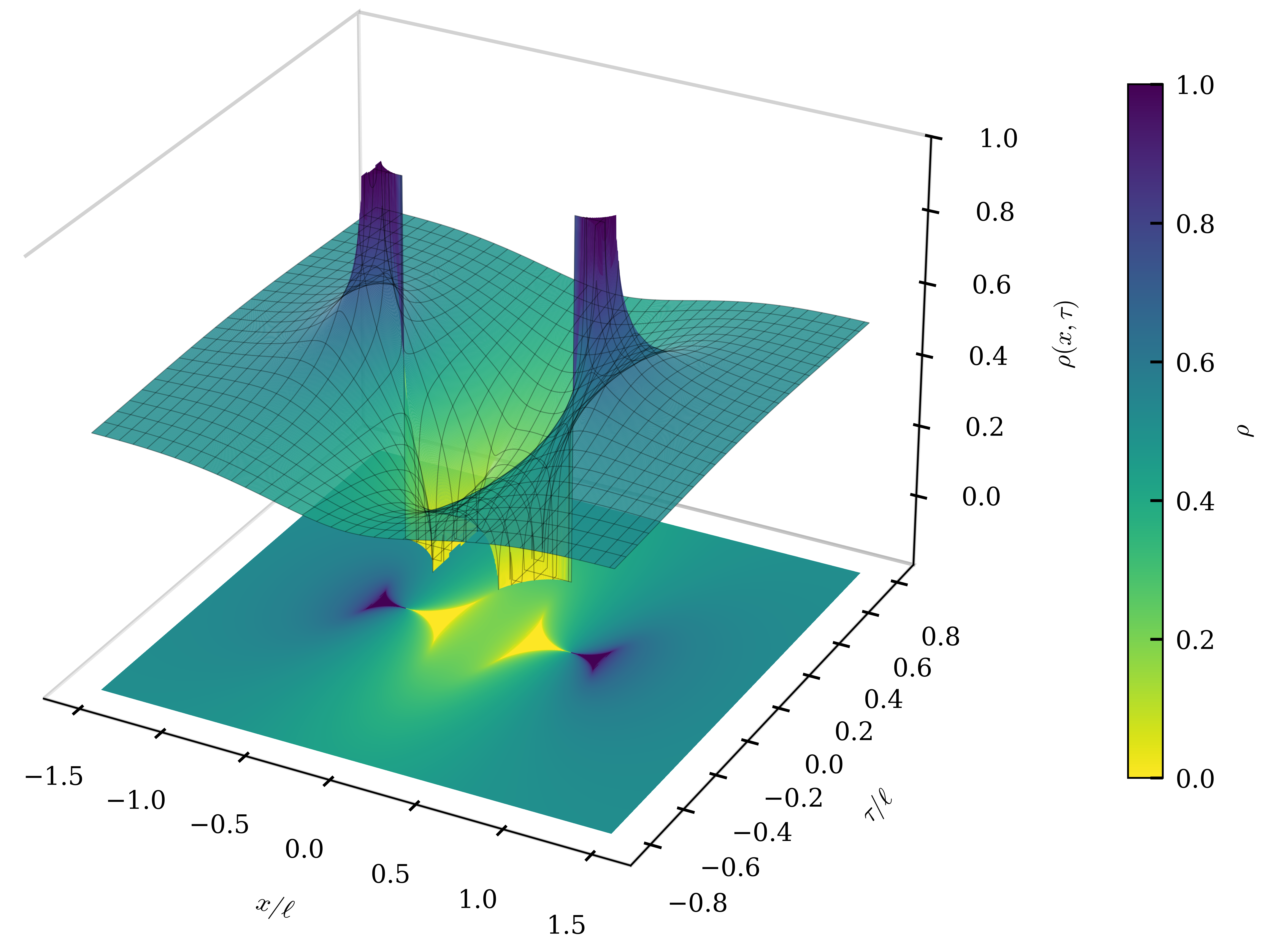}
    \end{minipage}

    \vspace{0.5em}

    \begin{minipage}{0.95\textwidth}
        \textbf{(b)}
        \centering
        \includegraphics[width=\linewidth]
        {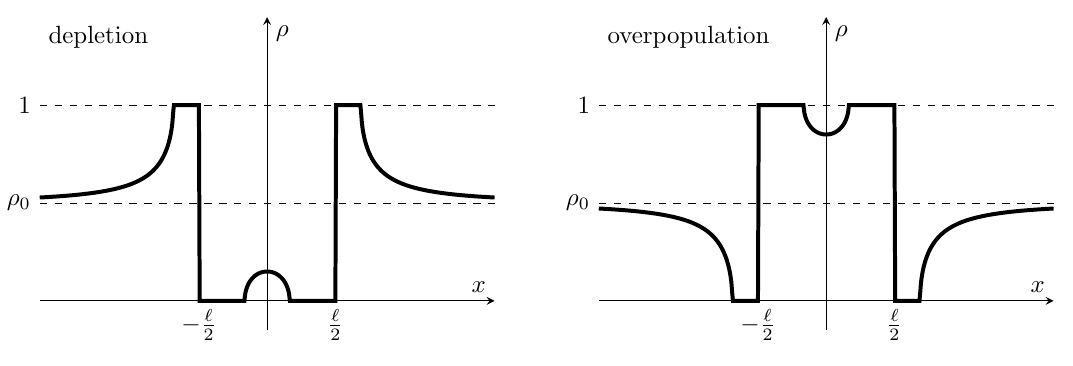}
    \end{minipage}

    \caption{
    Density profiles of the hydrodynamic saddle for the XX chain.
    \textbf{(a)} Imaginary-time density
    $\rho(x,\tau)$ for $\rho_\infty=1/2$ and $\rho_0=0.2$.
    The density surface is shown together with its heat-map projection
    near the plane $\rho=0$.
    \textbf{(b)} Schematic profiles on the measurement slice $\tau=0$
    for depletion (left) and overpopulation (right), illustrating the saturated regions adjacent to the endpoints of the
    measured interval.
    }
    \label{fig:xx_density_saddle}
\end{figure*}

The analyticity properties of the solution, together with its asymptotic
behavior, determine $F$ to be of the form
\begin{equation}
    \label{eq:F_XX}
    F(w)
    =
    \sin(\pi\rho_\infty)
    \frac{
        \sqrt{(w^2-a^2)(w^2-b^2)}
    }{
        w^2-\ell^2/4
    } ,
\end{equation}
where the branch of the square root is chosen such that
\begin{equation}
    F(w)\longrightarrow\sin(\pi\rho_\infty),
    \qquad |w|\rightarrow\infty.
\end{equation}
Here $a$ and $b$ satisfy
\begin{equation}
    0\leq a\leq\frac{\ell}{2},
    \qquad
    b\geq\frac{\ell}{2},
\end{equation}
and correspond to the boundaries of the saturated regions.
The two parameters $a$ and $b$ are not independent. Indeed, inverting
$F=\sin z$ can generically create branch points beyond those already built
 into Eq.~(\ref{eq:F_XX}). Since $\arcsin F$ is branched at $F=\pm1$, a
simple zero of $1-F^2$ produces an additional square-root branch point of
$z(w)$. The equation $F^2=1$ is quadratic in $w^2$,
\begin{equation}
\begin{aligned}
    - \cos^2(\pi\rho_\infty)\, w^4
    + \Big[\tfrac{\ell^2}{2}
    - \sin^2(\pi\rho_\infty)\,(a^2+b^2)\Big] w^2
    \\
    + \sin^2(\pi\rho_\infty)\, a^2 b^2
    - \tfrac{\ell^4}{16}
    =0 .
\end{aligned}
\end{equation}
For generic values of $a$ and $b$, this equation has two distinct roots in
$w^2$, and therefore gives four additional branch points in the complex
$w$-plane. To avoid these additional branch points, the zeros of
$1-F^2$ must be double zeros. This requires the discriminant of the above quadratic to
vanish. Its two factors give the two particle-hole-related branches. For
the depletion branch (see Fig.~\ref{fig:xx_density_saddle}) one obtains
\begin{equation}
    \label{eq:ab_relation}
    a^2 \sin^2\!\Big(\frac{\pi\rho_\infty}{2}\Big)
    + b^2 \cos^2\!\Big(\frac{\pi\rho_\infty}{2}\Big)
    = \frac{\ell^2}{4},
\end{equation}
while for the overpopulation branch the sine and cosine are exchanged.
On this constraint, $1-F^2$ becomes the square of a rational function of
$w$, and therefore its square root introduces no additional branch cuts.
The only branch points of $z(w)$ are then the prescribed square-root
branch points $\pm a$ and $\pm b$, together with the logarithmic
singularities at the endpoints $\pm\ell/2$ of the measured interval.

Thus only one independent parameter remains. It is fixed below by imposing
the required average density $\rho_A$ inside $A$.

Let $\rho_0=\rho(0,0)$ denote the density at the center of the interval.
For a depletion, $\rho_0<\rho_\infty$, the two parameters are
\begin{equation}
    \label{eq:ab_depletion}
    a
    =
    \frac{\ell}{2}
    \frac{
        \sin(\pi\rho_0/2)
    }{
        \sin(\pi\rho_\infty/2)
    },
    \qquad
    b
    =
    \frac{\ell}{2}
    \frac{
        \cos(\pi\rho_0/2)
    }{
        \cos(\pi\rho_\infty/2)
    } .
\end{equation}
In this case the density is completely depleted in the region
\begin{equation}
    a<|x|<\frac{\ell}{2},
    \qquad
    \rho(x,0)=0,
\end{equation}
whereas the region immediately outside $A$ is fully occupied,
\begin{equation}
    \frac{\ell}{2}<|x|<b,
    \qquad
    \rho(x,0)=1.
\end{equation}
Thus the lattice saddle contains two types of saturated regions, one empty
inside the measured interval and one fully occupied immediately outside it.

The overpopulation case, $\rho_0>\rho_\infty$, follows by particle-hole
symmetry. In this case
\begin{equation}
    \label{eq:ab_overpopulation}
    a
    =
    \frac{\ell}{2}
    \frac{
        \cos(\pi\rho_0/2)
    }{
        \cos(\pi\rho_\infty/2)
    },
    \qquad
    b
    =
    \frac{\ell}{2}
    \frac{
        \sin(\pi\rho_0/2)
    }{
        \sin(\pi\rho_\infty/2)
    } ,
\end{equation}
and the saturated regions are reversed:
\begin{equation}
    a<|x|<\frac{\ell}{2}
    \quad\Rightarrow\quad
    \rho(x,0)=1,
\end{equation}
while
\begin{equation}
    \frac{\ell}{2}<|x|<b
    \quad\Rightarrow\quad
    \rho(x,0)=0.
\end{equation}

The parameter $\rho_0$ is fixed by imposing the desired average density
$\rho_A$ inside the measured interval,
\begin{equation}
    \label{eq:rhoA_constraint}
    \frac{1}{\ell}
    \int_{-\ell/2}^{\ell/2}
    \rho(x,0)\,dx
    =
    \rho_A .
\end{equation}
For $\rho_0=\rho_\infty$, one has
$a=b=\ell/2$, the saturated regions collapse, and the homogeneous
ground-state profile is recovered.

The resulting post-measurement density profiles, obtained by combining  Eqs.~(\ref{eq:density_XX}), (\ref{eq:ODE}) and (\ref{eq:ab_depletion}) or (\ref{eq:ab_overpopulation}) are plotted in Fig.~\ref{fig:xx_density_saddle}. In Fig.~\ref{fig:xx_density_saddle}(a) we show the Euclidean spacetime density profile $\rho(x,\tau)$, and in Fig.~\ref{fig:xx_density_saddle}(b) we show the post-measurement density profile in the case of the depletion and the overpopulation respectively.

We note that very similar results were obtained recently by Pallister et al.~\cite{pallister2025phase} in the context of the evaluation of the full-counting statistics in free fermion models. The latter problem has a long history in mathematical physics, going back to the evaluation of the number of eigenvalues of random matrices in intervals~\cite{dyson1962statistical,fogler1995probability,majumdar2009index,majumdar2011many,marino2014phase,marino2016number,smith2021full}. The main difference between lattice models like the XX chain and previously known results for random matrices is the fact that the density $\rho(x)$ is not only bounded from below (as it is non-negative) but also from above (it cannot exceed one). This is reflected in the dispersion relation, which is no longer quadratic $\varepsilon(k) \propto k^2/2$ but instead is periodic $ \varepsilon(k) = - \cos k$ (for the XX spin chain). For recent work with more general free fermion dispersion relations see Ref.~\cite{jordan2026arctic}.

\subsection{Ground state energy density $\mathcal{E}(\rho, \varphi)$ in the XXZ spin chain and Bethe equations with imaginary twist}

\label{subsec:Bethe}

In Section~\ref{sec:QMC} we will investigate post-measurement magnetization profiles in the XXZ model in one and two dimensions via a Quantum Monte Carlo procedure. Imaginary-time hydrodynamics allows us to make predictions for these profiles, at least in the one-dimensional case. However, for this we first need to evaluate the effective Lagrangian density (\ref{eq:Leff_from_E}), and therefore the energy density (\ref{eq:def_mathcalE}) of the twisted XXZ Hamiltonian. It turns out that this can be done numerically efficiently using the integrability of the XXZ spin chain.

The Hamiltonian of the XXZ spin chain with an imaginary twist $\varphi$ is
\begin{eqnarray}
    \label{eq:Ham_XXZ}
  \nonumber  \hat{H}_\varphi & = & J \sum_{j=1}^{L-1} [ \frac{1}{2} (\hat{S}^+_j \hat{S}^-_{j+1} + \hat{S}^+_{j+1} \hat{S}^-_{j} ) + \Delta \hat{S}^z_j \hat{S}^z_{j+1} ] \\
    & & + J [ \frac{1}{2} ( e^{\varphi L} \hat{S}^+_L \hat{S}^-_{1} + e^{-\varphi L} \hat{S}^+_{1} \hat{S}^-_{L} )  + \Delta \hat{S}^z_L \hat{S}^z_{1} ] \, . \qquad
\end{eqnarray}
The eigenstates of this Hamiltonian in the sector with $N$ magnons are Bethe wavefunctions labeled by sets of parameters $\{ \lambda_j \}_{1 \leq j \leq N}$ that are solutions to the Bethe equations. 
For an introduction to the Bethe Ansatz and to the Bethe equations in the XXZ spin chain, see e.g. Ref.~\cite{korepin1993quantum}. Using the conventions of Ref.~\cite{korepin1993quantum} ---up to a change of sign for $\Delta$, compared to that reference, coming from our use of antiferromagnetic convention rather than ferromagnetic one for the Hamiltonian (\ref{eq:Ham_XXZ})---, the Bethe equations read
\begin{equation}
    \label{eq:bethe_eqns}
    p_0 (\lambda_j, \eta)  + \frac{1}{L} \sum_{k=1}^N \theta (\lambda_j - \lambda_k,\eta) = i \varphi + \frac{2 \pi}{L} I_j
\end{equation}
where
\begin{align}
\nonumber    & \Delta = - \cos (2\eta) ,  \qquad p_0(\lambda,\eta) = i \log \frac{\cosh(\lambda-i \eta)}{\cosh( \lambda+ i \eta)} , \\
    &  \theta(\lambda,\eta) =  i \log \frac{\sinh (2 i \eta + \lambda)}{ \sinh (2i \eta - \lambda) } .
\end{align}
The `Bethe integers' $I_j$ are integers or half-integers depending on the parity of $N$. Here we assume that $N$ is even, and then the $I_j$'s are half-integers, $I_j \in \mathbb{Z} + 1/2$. The energy of an eigenstate defined by a set of `Bethe roots' $\{ \lambda_j \}_{1 \leq j \leq N}$ satisfying the Bethe equations (\ref{eq:bethe_eqns}) is
\begin{equation}
    E( \{ \lambda_j \} ) = - \frac{J}{2} \sum_{j=1}^N  \frac{ \sin(2 \eta )^2 }{ \cosh ( \lambda + i \eta ) \cosh ( \lambda - i \eta ) } \, .
\end{equation}

\begin{figure}[htb]
\includegraphics{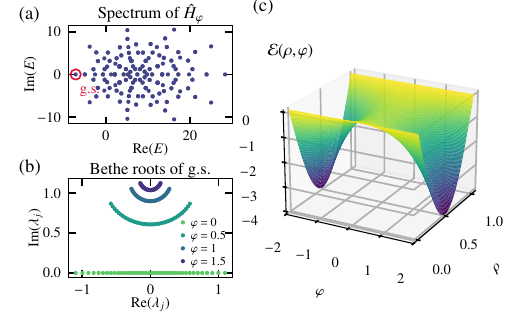}
    \caption{Computation of $\mathcal{E}(\rho, \varphi)$ in the XXZ spin chain. (a)~Spectrum of the XXZ Hamiltonian with $\Delta = - 0.75, \varphi = 0.8, J=4.0, L=10$ and $N=5$. We see that the ground state is non-degenerate. (b) Bethe roots $\{ \lambda_j \}_{1 \leq j\leq N}$ corresponding to the ground state, for different values of the twist parameter $\varphi$ (with $\Delta = - 0.75, L=120, N=40$). For $\varphi = 0$ the Bethe roots are real, and they move in the upper half-plane as one increases $\varphi$. (c)~Ground state energy density extracted from the method described in the text based on the solution of twisted Bethe equations (\ref{eq:bethe_eqns}), here for $\Delta = - 0.5$.}
    \label{fig:Erhophi_XXZ}
\end{figure}

Crucially, the twist parameter $\varphi$ of the Hamiltonian (\ref{eq:Ham_XXZ}) enters the Bethe equations (\ref{eq:bethe_eqns}). In fact, we note that the same Bethe equations with an imaginary twist have appeared in the extraction of the free energy of the six-vertex model with fixed `slopes' in Ref.~\cite{granet2019inhomogeneous}, a problem that is intimately related to the evaluation of $\mathcal{E}(\rho,\varphi)$ in the XXZ spin chain. The effect of the imaginary twist is to move the Bethe roots, which are real for the ground state of the untwisted Hamiltonian, into the complex plane, see Fig.~\ref{fig:Erhophi_XXZ}(b).

Diagonalizing the Hamiltonian (\ref{eq:Ham_XXZ}) for small system sizes, we observe that the ground state is always non-degenerate, see Fig. \ref{fig:Erhophi_XXZ}(a) for a typical situation. Moreover, we find numerically for small system sizes that the ground state always corresponds to the configuration of Bethe roots obtained by solving (\ref{eq:bethe_eqns}) with the set of Bethe (half-)integers
\begin{equation}
    \label{eq:bethe_integers}
    I_j = -\frac{N+1}{2} + j , \qquad j = 1, \dots, N .
\end{equation}
Thus, to compute the ground state energy density (\ref{eq:def_mathcalE}), we proceed as follows. For any $\rho$ and $\varphi$, we solve numerically the Bethe equations with the choice of Bethe (half-)integers (\ref{eq:bethe_integers}) for $N$ large (typically we use $N = 50$ in our numerics), fixing $L = \lfloor{ N/\rho} \rfloor$. This gives us a very accurate estimate of $\mathcal{E}(\rho, \varphi)$, see Fig.~\ref{fig:Erhophi_XXZ} for a typical situation.

Using this method, we have tabulated the values of $\mathcal{E}(\rho, \varphi)$ for different values of $\Delta$. The function $\mathcal{E}(\rho, \varphi)$ can then be used to numerically evaluate the effective Lagrangian density from the Legendre transform (\ref{eq:Leff_from_E}), and this can be plugged into the minimization problem (\ref{eq:Seff_h}) to find the post-measurement density profile. This is what we will do in Section~\ref{sec:results}, when we compare the results of the imaginary-time hydrodynamic approach to our Quantum Monte Carlo results.

\subsection{Summary of imaginary-time hydrodynamics}
\label{subsec:summary_sectionIII}

The goal of this Section was to introduce the imaginary-time hydrodynamic framework that allows us to understand the post-measurement density profiles. This hydrodynamic framework was introduced by Abanov for the emptiness formation probability~\cite{abanov2006hydrodynamics}, but it is much more general and it can be  adapted to our problem. Let us summarize the main points of the approach:
\begin{enumerate}
    \item The post-measurement density profiles can be obtained by minimizing the functional (\ref{eq:Seff}), $S_\lambda^{\rm eff}[\rho,{\bf j}] = \int d\tau \, d^d {\bf x} \, \mathcal{L}^{\rm eff} ( \rho, {\bf j})  -  \lambda \int_A d^d {\bf x} \, \rho({\bf x},0)$, as explained in subsection~\ref{subsec:hydro_density_profiles}.
    \item The effective Lagrangian density $\mathcal{L}^{\rm eff}[\rho, {\bf j}]_\lambda$ is computed from the microscopic lattice Hamiltonian by considering the Hamiltonian with  twisted boundary conditions, with an imaginary twist. The precise relation between $\mathcal{L}^{\rm eff}_\lambda$ and the lattice Hamiltonian is given by Eqs.~(\ref{eq:def_mathcalE}) and (\ref{eq:Leff_from_E}), as explained in subsection~\ref{subsec:Leff}.
    \item In the large-deviation regime, there must always exist regions around the boundary of the subsystem $A$ where the density saturates, either to zero density or to the maximum lattice density ($\rho=1$ in our conventions). This is a consequence of the Euler-Lagrange equations for the functional $S^{\rm eff}_\lambda [\rho, {\bf j}]$, as explained in  subsection~\ref{subsec:saturated_argument}.
    \item We provided one example of a model (the XX chain) where the full program above can be implemented analytically, see Fig.~\ref{fig:xx_density_saddle}. However in general it has to be implemented numerically. This is what we do in the next Section, when we compare results from the hydrodynamic approach in the XXZ spin chain to Quantum Monte Carlo results.
    \end{enumerate}

\section{Post-measurement Quantum Monte Carlo}\label{sec:QMC}

Building on the framework of post-measurement states described in Sec.~\ref{sec:setup}, we now introduce a
post-measurement quantum Monte Carlo (QMC) algorithm that samples the
ground-state of a quantum lattice model conditioned on a measurement outcome: a fixed
magnetization $q_A$ (equivalently, a fixed particle number) in
subsystem $A$. The constraint
is enforced directly during sampling rather than by
post-selecting an unconstrained simulation. Both approaches would yield the same expectation values, but post-selection succeeds only with the Born probability $p(q_A)$ which for extensive deviations $q_A/N_A=O(1)$ is very small, see Eq.~(\ref{eq:scaling_pqA}). The post-measurement algorithm presented here, inspired by recent work by some of us~\cite{Baweja2025}, allows a much more efficient sampling. The algorithm is
implemented in the stochastic series expansion (SSE)
framework~\cite{Sandvik2002}, and we demonstrate it on the XXZ model. The detailed implementation is given in
Sec.~\ref{subsec:algo_postmeas_sse}, with technical details deferred to
Appendix~\ref{sec:pmsse_numeriqs}.

Formally, the measurement outcome is imposed by the projector $\hat{\Pi}_{q_A}$ onto the sector with particle number $q_A$ in $A$. In an imaginary-time path integral representation, such as the SSE, this projector acts on a single time slice, which we take to be $\tau=0$. It therefore breaks imaginary-time translation invariance, and all observables of the post-measurement state are measured at $\tau=0$. The modifications to the SSE required to enforce the constraint are described in Sec.~\ref{subsec:algo_postmeas_sse}.

\begin{figure}[h]
    \centering
\includegraphics[width=0.85\linewidth]{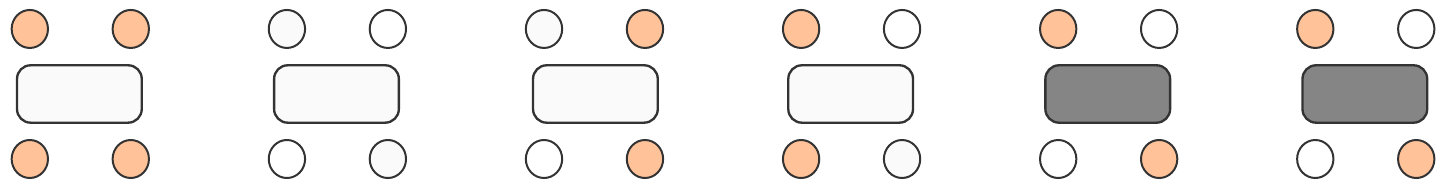}
    \caption{Diagrammatic representation of the six non-zero matrix
    elements of $\hat{H}_b$ given in Eq.~\eqref{eqn:matrix_elements_H_b}. Empty
    and filled rectangles represent diagonal ($\hat{H}_{1,b}$) and
    off-diagonal ($\hat{H}_{2,b}$) operators, respectively. Circles below
    (above) the rectangles represent the spin states (filled for
    $\uparrow$, open for $\downarrow$) before (after) the action of
    $\hat{H}_{a,b}$.}
    \label{fig:vertices_XXZ}
\end{figure}

\subsection{XXZ Model}
\label{sec:XXZ_model}

We demonstrate the post-measurement SSE on the spin-$1/2$ XXZ model on two
bipartite lattices, a one-dimensional chain and a two-dimensional square
lattice, both with periodic boundary conditions,
\begin{equation}
\begin{split}
\hat{H} &= J\sum_{\langle j, k \rangle} \left( \hat{S}_j^x \hat{S}_k^x + \hat{S}_j^y \hat{S}_k^y
    + \Delta \hat{S}_j^z \hat{S}_k^z \right) \\
  &= J\sum_{\langle j, k \rangle} \left[ \frac{1}{2} \left( \hat{S}_j^{+} \hat{S}_k^{-}
    + \hat{S}_j^{-} \hat{S}_k^{+} \right) + \Delta \hat{S}_j^z \hat{S}_k^z \right],
\end{split}
\label{eqn:xxzhamiltonian}
\end{equation}
where $\langle j,k\rangle$ denotes nearest-neighbor pairs, $J>0$ sets the
energy scale, and $\Delta$ is the anisotropy; we set $J=1$. The $U(1)$
symmetry of the model corresponds to conservation of total magnetization, $[\hat{H},\hat{S}^z_\text{tot} ] = 0$, where $\hat{S}^z_\text{tot}=\sum_j \hat{S}^z_j$.  Throughout this section we work in the $S^z_\text{tot} =0$ sector.

On a finite, connected bipartite lattice with $J>0$, the lowest state in each
sector of fixed total $\hat{S}^z$ is unique for all $\Delta$. This follows from the Marshall
sign rule~\cite{Marshall1955}, as strengthened by Lieb and
Mattis~\cite{LiebMattis1962}. The argument uses only the signs of the off-diagonal (XY) terms, so the diagonal Ising term, and hence $\Delta$, does not affect it (Ref.~\cite{LiebMattis1962}). For equal sublattices, the $\hat{S}^z_{\rm tot}=0$ sector ground state is also the global ground state: at $\Delta=1$ it is a total-spin singlet in any dimension
~\cite{LiebMattis1962}, and for the other values of $\Delta$ used here we see this in Appendix~\ref{sec:ed_benchmark}.

\subsection{Algorithm}
\label{subsec:algo_postmeas_sse}

We first summarize the standard SSE for the XXZ model~\cite{
Sandvik2002} and then describe the modifications that impose the
magnetization constraint on the projected region $A$.

The SSE expands $Z=\mathrm{Tr}[e^{-\beta \hat{H}}]$ as a power series in $-\beta \hat{H}$
over computational basis states $\ket{\alpha}=\ket{s_1,\dots,s_N}$.
Following Ref.~\cite{Sandvik2002}, we write $\hat{H}=-\sum_b \hat{H}_b$, up to a
constant, with each bond operator split into diagonal and off-diagonal parts,
\begin{equation}
\begin{split}
\hat{H}_{b} &= \hat{H}_{1,b} - \hat{H}_{2,b}, \\
\hat{H}_{1,b} &= C - \Delta \hat{S}_j^z \hat{S}_k^z, \\
\hat{H}_{2,b} &= \frac{1}{2} \left( \hat{S}_j^{+} \hat{S}_k^{-} + \hat{S}_j^{-} \hat{S}_k^{+} \right),
\end{split}
\label{eqn:two_site_diag_offdiag_expression}
\end{equation}
where $C = \Delta/4 + \epsilon$ is a constant shift. With $\epsilon$ chosen
as in Eq.~(\ref{eqn:epsilon_choice}) of
Appendix~\ref{sec:directed_loop_tau0}, all diagonal matrix elements are
non-negative for $-1\le\Delta\le 1$; $\epsilon$ does not affect physical
observables. The non-zero matrix elements of $\hat{H}_b$ in the $\hat{S}^z$ basis are
\begin{equation}
    \label{eqn:matrix_elements_H_b}
    \begin{split}
        \braket{\uparrow\uparrow|\hat{H}_b|\uparrow\uparrow}=\epsilon &\quad
        \braket{\downarrow\downarrow|\hat{H}_b|\downarrow\downarrow}=\epsilon,\\
        \braket{\uparrow\downarrow|\hat{H}_b|\downarrow\uparrow}=\tfrac{1}{2} &\quad
        \braket{\downarrow\uparrow|\hat{H}_b|\uparrow\downarrow}=\tfrac{1}{2},\\
        \braket{\uparrow\downarrow|\hat{H}_b|\uparrow\downarrow}=\Delta/2+\epsilon
        &\quad
        \braket{\downarrow\uparrow|\hat{H}_b|\downarrow\uparrow}=\Delta/2+\epsilon,
    \end{split}
\end{equation}
which admit the diagrammatic representation shown in
Fig.~\ref{fig:vertices_XXZ}.

Expanding $e^{-\beta \hat{H}}=\sum_{n}(-\beta \hat{H})^n/n!$ and inserting
$\hat{H}=-\sum_b \hat{H}_b$ yields, up to the constant factor,
\begin{equation}
    Z=\sum_{\alpha}\sum_{n=0}^{\infty}\sum_{\{\mathcal{S}_n\}}
    \frac{\beta^n}{n!} \braket{\alpha|\prod_{i=1}^{n}{H_{a_i,b_i}}|\alpha},
    \label{eqn:simplified_Z}
\end{equation}
where $\mathcal{S}_n=\{(a_1,b_1),\dots,(a_n,b_n)\}$ is a string of $n$
bond operators, with $a_i\in\{1,2\}$ labeling diagonal and off-diagonal
operators. Each term carries a sign $(-1)^{n_2}$, where $n_2$ is the number
of off-diagonal operators; on a bipartite lattice $n_2$ must be even for a
non-vanishing matrix element, so all weights in Eq.~(\ref{eqn:simplified_Z})
are non-negative~\cite{Sandvik2002}.
\begin{figure}
    \centering
    \includegraphics[width=0.65\linewidth]{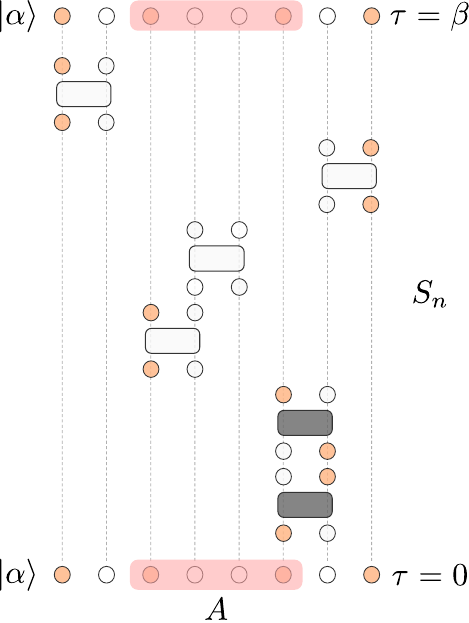}
    \caption{Example of a stochastic series expansion (SSE)
    configuration for a spin chain with $L=8$ sites, showing a
    sequence of two-site operators $S_n$ acting on the basis state
    $\ket{\alpha}$ at imaginary time $\tau=0$. The region $A$ at
    $\tau = 0$, which is projected into a fixed magnetization sector,
    is highlighted in pink. The configuration can be interpreted as a
    discretized path integral, with the trace identifying
    $\ket{\alpha(\tau=0)} = \ket{\alpha(\tau=\beta)}$. Open and
    filled circles represent $\ket{\downarrow}$ and $\ket{\uparrow}$
    respectively.}
    \label{fig:example_sse_configuration}
\end{figure}
The operator string acting on $\ket{\alpha}$ defines a path of propagated
basis states, with the position in the string playing the role of imaginary
time; the trace enforces periodicity,
$\ket{\alpha(\tau=0)}=\ket{\alpha(\tau=\beta)}$
(Fig.~\ref{fig:example_sse_configuration}). QMC sampling of
Eq.~(\ref{eqn:simplified_Z}) alternates diagonal updates, which change the
expansion order $n$, and loop updates, which change operator types in
$\mathcal{S}_n$ and the basis state $\ket{\alpha}$.
\paragraph{Post-measurement SSE.}
Building on the single-site projection of Ref.~\cite{Baweja2025}, we
extend the magnetization constraint to a contiguous region $A$. The target state is the
post-measurement density matrix
\begin{equation}
    \hat{\rho}_{q_A} = \frac{\hat{\Pi}_{q_A}\, e^{-\beta \hat{H}}\, \hat{\Pi}_{q_A}}
                      {\text{Tr}\!\left[ \hat{\Pi}_{q_A}\, e^{-\beta \hat{H}}\right]},
    \qquad
    \hat{\Pi}_{q_A} = \sum_{\substack{\alpha \\ \sum_{j \in A} \hat{S}^z_j = q_A}}
              \ket{\alpha}\!\bra{\alpha},
    \label{eqn:rho_qA}
\end{equation}
Since the off-diagonal terms of the XXZ Hamiltonian transfer magnetization across the
boundary of $A$, $[\hat{\Pi}_{q_A}, \hat{H}] \neq 0$, and the projection is non-trivial. In the SSE expansion, the projector $\hat{\Pi}_{q_A}$ enters at the trace boundary $\tau = 0$ where it restricts
$\ket{\alpha(\tau=0)}$ to the $q_A$ sector. Diagonal updates do not modify $\ket{\alpha(\tau=0)}$ so only the loop updates must be constrained such that they preserve the magnetization of the projected region $A$ at $\tau = 0$.\\

\begin{figure}
    \centering
    \includegraphics[width=0.95\linewidth]{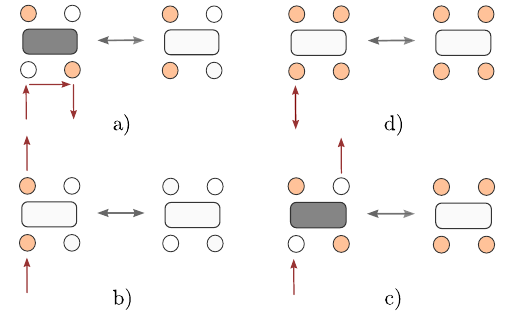}
    \caption{Loop-update exit directions for the XXZ model, classified by
their effect on the bond magnetization. Types~a and~d preserve it
(a: exchange $\uparrow\downarrow \leftrightarrow \downarrow\uparrow$;
d: bounce along the incoming leg); types~b and~c change it. For bonds
within $A$ at $\tau=0$, only types~a and~d are permitted.}
    \label{fig:updates_XXZ}
\end{figure}

To enforce this constraint, the simulation is initialized in a state such that $\sum_{j\in A} \ket{\alpha(\tau=0)}=q_A$, and the loop update is modified at vertices whose legs connect to $\tau=0$ sites in $A$. Of the exit directions shown in Fig.~\ref{fig:updates_XXZ}, only types~a) and~d) preserve the magnetization on the bond; at these vertices exits that would change the magnetization of $A$ are forbidden, and the exit probabilities follow from the directed-loop equations restricted to the
allowed exits (Appendix~\ref{sec:directed_loop_tau0}). All other vertices are
updated with the standard directed-loop rules. A schematic of the
constrained update on a representative operator string is given in
Fig.~\ref{fig:algo_sketch} of Appendix~\ref{sec:algorithm_details}. The
constrained update retains the $O(N\beta)$ cost per Monte Carlo step of the
standard directed-loop SSE, with only the additional bookkeeping of
constrained legs near $\tau=0$. \\

Ergodicity within the constrained configuration space is preserved
(Appendix~\ref{sec:ergodicity}): type a) exchanges at $\tau=0$ connect all
configurations of the contiguous region $A$ with the same $q_A$. Because the
magnetization of $A$ at $\tau=0$ is redistributed only through
nearest-neighbor exchanges, its relaxation is slow, and the integrated
autocorrelation time $\tau_\text{int}$ of observables at $\tau=0$ is larger
than in an unconstrained simulation. This increase can be reduced by tuning
the parameter $c$ in Eq.~(\ref{eqn:epsilon_choice})
(Appendix~\ref{sec:directed_loop_tau0}).

\begin{figure}
    \centering
\includegraphics[width=0.95\linewidth]{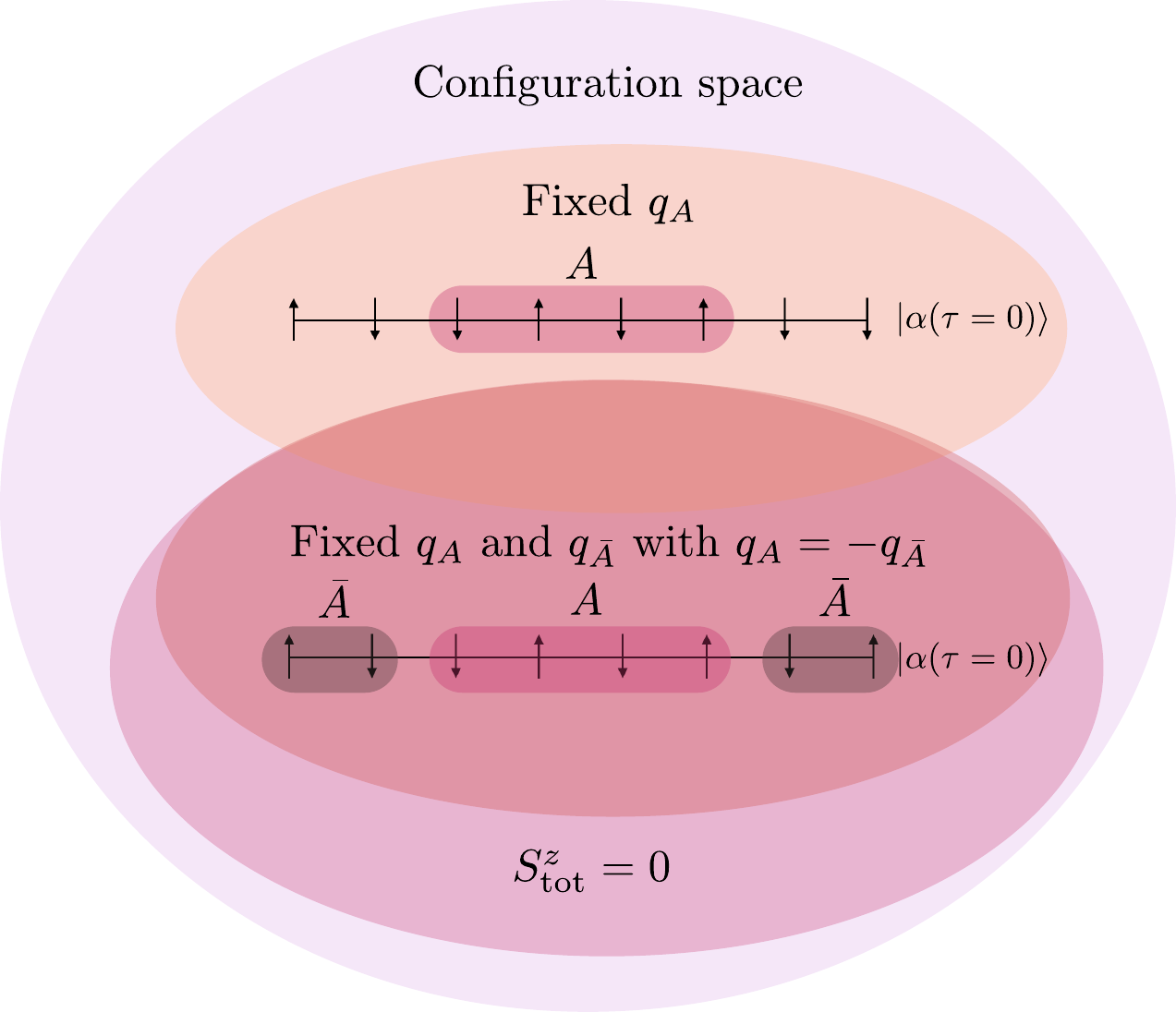}
    \caption{Configuration spaces of the two constraints, as a Venn diagram.
The outer region is the full spin configuration space. The orange region
fixes only $q_A$ in $A$ (Eq.~\eqref{eqn:rho_qA}); the red region additionally
fixes $q_{\bar A}=-q_A$, i.e.\ $S^z_\text{tot}=0$ (Eq.~\eqref{eqn:Z_variant2}).
Both constraints yield the same state in the $\beta\to\infty$ limit when the
global ground state lies in the $S^z_\text{tot}=0$ sector.}
    \label{fig:config_space_comparison}
\end{figure}

\paragraph{Restriction to $S^z_\text{tot}=0$.}
The projector in Eq.~(\ref{eqn:rho_qA}) constrains only $A$, so
$S^z_\text{tot}=q_A+q_{\bar A}$ fluctuates at finite $\beta$. Since we work in
the $S^z_\text{tot}=0$ sector (Sec.~\ref{sec:XXZ_model}), we additionally fix
$q_{\bar A}=-q_A$ by applying the same $\tau=0$ restriction to $\bar A$, which
is also contiguous, so that ergodicity carries over by symmetry
(Appendix~\ref{sec:pmsse_numeriqs}). The sampled partition function is
\begin{equation}
    Z_{q_A,-q_A} = \text{Tr}\!\left[ \hat{\Pi}_{q_A}\,\hat{\Pi}^{\bar A}_{-q_A}\,
              e^{-\beta \hat{H}}\right],
    \label{eqn:Z_variant2}
\end{equation}
where $\hat{\Pi}^{\bar A}_{-q_A}$ projects $\bar A$ onto magnetization $-q_A$. For
fixed $q_A$, the condition $q_{\bar A}=-q_A$ is equivalent to
$S^z_\text{tot}=0$, so $\hat{\Pi}_{q_A}\hat{\Pi}^{\bar A}_{-q_A}= \hat{\Pi}_{q_A} \hat{\Pi}_{S^z_\text{tot}=0}$.
Since $\hat{\Pi}_{S^z_\text{tot}=0}$ commutes with $\hat{H}$, Eq.~(\ref{eqn:Z_variant2})
projects for sufficiently large $\beta$ onto $\hat{\Pi}_{q_A}\ket{\psi_0}$, with
$\ket{\psi_0}$ the unique ground state in the $S^z_\text{tot}=0$ sector.
Whenever $\ket{\psi_0}$ is also the global ground state, this coincides with
$\hat{\rho}_{q_A}$ of Eq.~(\ref{eqn:rho_qA}), while the configuration space
sampled at finite $\beta$ is strictly smaller (Fig.~\ref{fig:config_space_comparison}). Constraining $\bar A$ also lowers the $\beta$ needed to reach this limit, since with only $A$ constrained the lowest states of other $S^z_\text{tot}$ sectors, which for $\Delta<1$ lie below the gap within the $S^z_\text{tot}=0$ sector, must be suppressed thermally; at $\Delta=-0.95$ and $L=16$ this requires $\beta\approx 10^3$ instead of $\beta= 64$ (Appendix~\ref{sec:ed_benchmark}). At $\Delta=-1$, where the ground
state is degenerate across $S^z_\text{tot}$ sectors, fixing $q_{\bar A}$ is
required to select the $S^z_\text{tot}=0$ state.  We adopt this choice throughout unless
stated otherwise.

\paragraph{Simulation parameters.}
We choose the inverse temperature $\beta \gg 1/\Delta E$, where $\Delta E$ is
the finite-size gap of $\hat{H}$ within the $S^z_\text{tot}=0$ sector. In the
critical regime $-1 < \Delta \leq 1$ of the XXZ chain, the gap scales as
$\Delta E \sim v(\Delta)/L$~\cite{Giamarchi2003}, which sets
$\beta \propto L/v(\Delta)$. At the ferromagnetic SU(2) point $\Delta = -1$
the dispersion becomes quadratic, and $\beta \propto L^2$ is required. The
$\beta$ scaling used in our simulations is identified in
Sec.~\ref{sec:results}.

\section{Results}\label{sec:results}
Having established the post-measurement SSE algorithm, we now apply it to
characterize the post-measurement state. The central quantity of interest is
the conditioned density profile
\begin{equation}
    \langle \hat{S}_j^z \rangle_{q_A,-q_A} \;=\; \mathrm{Tr}\!\left[\hat{\rho}_{q_A,-q_A}\,\hat{S}_j^z\right],
    \label{eqn:obs_density}
\end{equation}
the local magnetization after measuring the magnetization of $A$ to be
$q_A$. We evaluate it in the $S^z_\text{tot}=0$ ensemble of
Eq.~(\ref{eqn:Z_variant2}), with density matrix
\begin{equation}
    \hat{\rho}_{q_A,-q_A} = \frac{\hat{\Pi}_{q_A}\,\hat{\Pi}^{\bar A}_{-q_A}\,e^{-\beta \hat{H}}\,
    \hat{\Pi}^{\bar A}_{-q_A}\,\hat{\Pi}_{q_A}}{Z_{q_A,-q_A}},
    \label{eqn:rho_variant2}
\end{equation}
which in the limit $\beta\to\infty$ yields the projected ground state
$\hat{\Pi}_{q_A}\ket{\psi_0}$ and coincides with $\hat{\rho}_{q_A}$ whenever $\ket{\psi_0}$
is the global ground state (Sec.~\ref{subsec:algo_postmeas_sse}). All
observables are evaluated at the projector slice $\tau=0$ apart from ones in Sec.~\ref{sec:results_imag_time}.

Without the measurement, the system is homogeneous and
$\langle \hat{S}^z_j \rangle = 0$ on every site, as enforced by the
$\mathbb{Z}_2$ spin-flip symmetry of the zero-field XXZ Hamiltonian; any
inhomogeneity in $\langle \hat{S}^z_j \rangle_{q_A,-q_A}$ therefore originates entirely
from the conditioning. The projectors fix the integrated magnetization of
$A$ and $\bar A$ but leave the local profile to be set by $\hat{H}$. Two practical
questions then arise: over what imaginary-time scale $\tau_*$ does the
disturbance introduced by the projector heal, and what inverse temperature $\beta$ is sufficient to project onto $\hat{\Pi}_{q_A}\ket{\psi_0}$?

We address both questions in Sec.~\ref{sec:results_imag_time}, which
characterizes the imaginary-time profile of the post-measurement state and
fixes the inverse temperature used in the remainder of this work.
Section~\ref{sec:results_1d_fss} then analyzes the density profile
$\langle \hat{S}^z_j \rangle_{q_A,-q_A}$ at $\tau = 0$ for the one-dimensional XXZ chain
across a range of anisotropies $\Delta$, showing that profiles at different
system sizes collapse onto a scaling function of $j/L$ in the atypical-$q_A$
regime, and compares them with the imaginary-time hydrodynamic prediction
of Sec.~\ref{sec:imag_time_hydrodynamics}. Section~\ref{sec:results_2d_fss} extends the analysis to the square lattice, showing that the features identified in one
dimension persist in two dimensions.

\subsection{Imaginary-time profile and choice of $\beta$}\label{sec:results_imag_time}

\begin{figure*}[bt]
\centering
  \begin{minipage}[c]{0.45\linewidth}
    \centering
    \includegraphics[width=\linewidth]{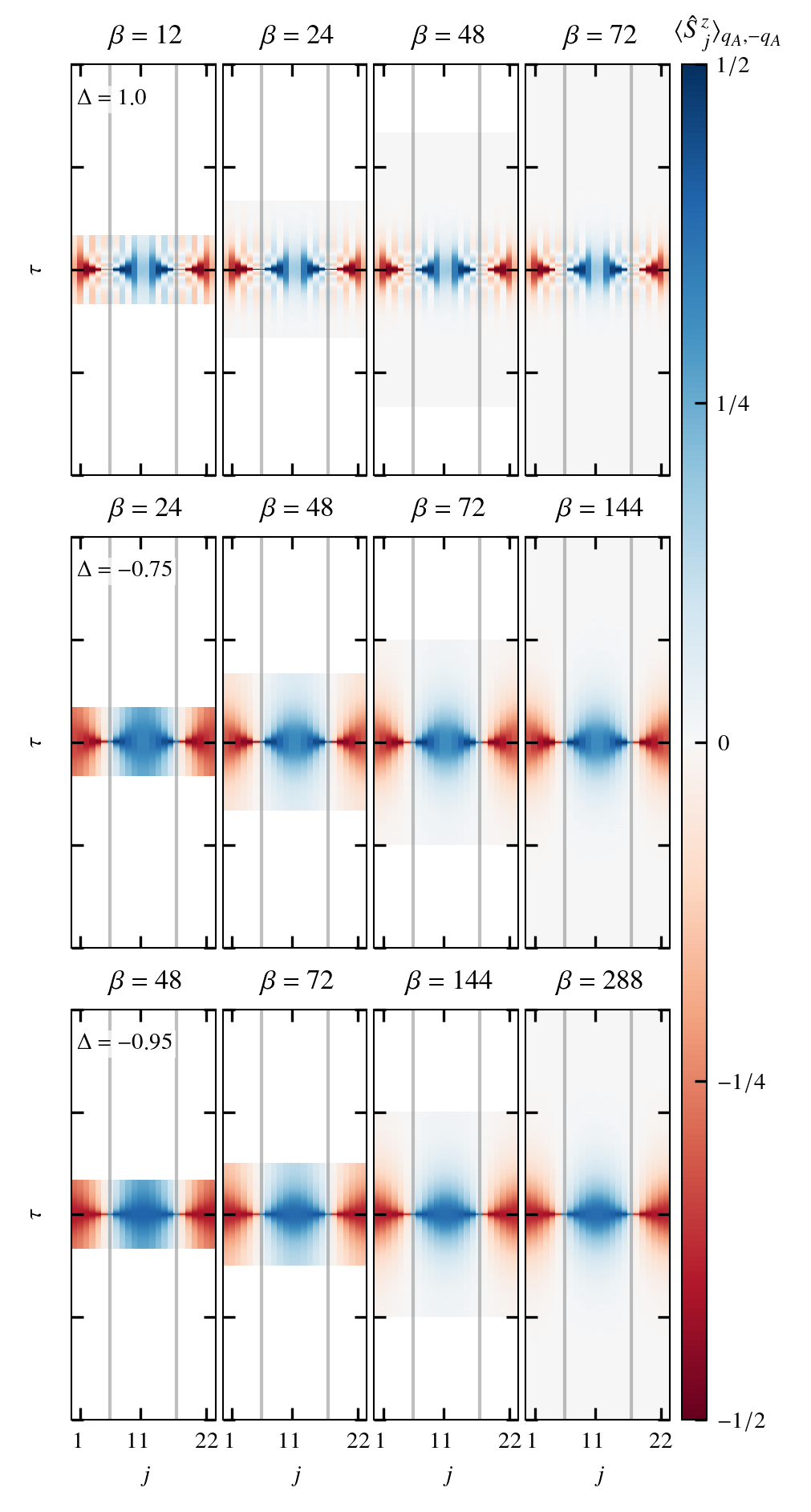}
  \end{minipage}\hfill
  \begin{minipage}[c]{0.53\linewidth}
    \centering
    \includegraphics[width=\linewidth]{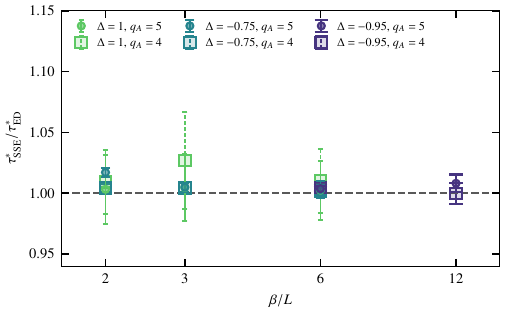}
    \includegraphics[width=\linewidth]{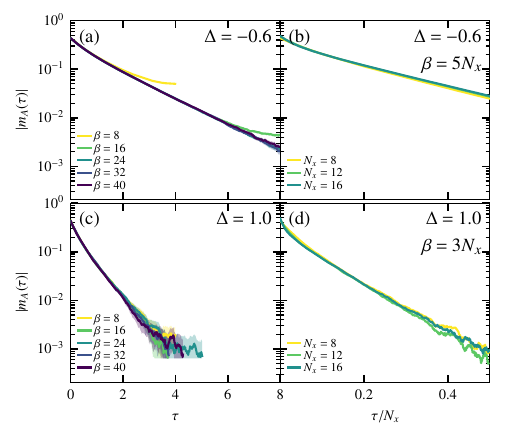}
  \end{minipage}

   \caption{Imaginary time profiles for one and two dimensional XXZ model with periodic boundaries. (Left) Imaginary-time profile of the post-measurement disturbance.
Heat maps of $\langle \hat{S}^z_j(\tau) \rangle$ for a chain of $L = 24$ sites with
$|A| = 12$ central sites projected into the sector $q_A = 5$; the projector
slice $\tau = 0$ is at the centre of each panel, and grey lines mark the
first and last sites of $A$. Rows correspond to $\Delta = 1.0$
($\beta \in \{12, 24, 48, 72\}$), $\Delta = -0.75$
($\beta \in \{24, 48, 72, 144\}$) and $\Delta = -0.95$
($\beta \in \{48, 72, 144, 288\}$). Within a row, all panels share the
$\tau$ axis of the largest $\beta$, showing that the width of the
disturbance is independent of $\beta$. The $\tau$ range doubles from row to
row, so widths should not be compared across rows by eye. (Top right) Healing scale $\tau_*$ from the fit of
    Eq.~(\ref{eqn:cosh_fit}), normalized by the ED value
    $\tau_*^{\rm ED}$ of Eq.~(\ref{eqn:ed_correlator}), for a chain of
    $L=24$ sites with $|A|=12$ in the sectors $q_A=5$ (filled) and
    $q_A=4$ (open). Error bars combine the statistical fit error and half
    the spread over fit windows in quadrature. The horizontal axis is
    logarithmic. (Bottom right) Determination of $\beta$ in two dimensions from the block magnetization $|m_A(\tau)|$ in the sector $q_A=\text{max}(q_A)-1$. (a), (c): $8 \times 8$
lattice with a $4 \times 4$ projected block at $\Delta = -0.6$ and $\Delta = 1.0$, for $\beta \in \{8, 16, 24, 32, 40\}$. (b), (d): $|m_A(\tau)|$ against $\tau/N_x$ for $N_x = 8, 12, 16$ with $|A| = (N_x/2)^2$, at $\beta/N_x = 5$ ($\Delta = -0.6$) and $\beta/N_x = 3$ ($\Delta = 1.0$). Shaded bands are statistical errors. Only $0 \le \tau \le \beta/2$ is shown; curves end at $\tau = \beta/2$, at the edge of the plotted range, or
where $|m_A(\tau)|$ reaches the statistical noise level.}
    \label{fig:heatmap_pi}
\end{figure*}

The left panel of Fig.~\ref{fig:heatmap_pi} shows the local profile
$\langle \hat{S}^z_j(\tau)\rangle_{q_A,-q_A}$, the expectation value of $\hat{S}^z_j$ at
imaginary-time separation $\tau$ from the projector, as a function of site
$j$ and $\tau \in [-\beta/2,\,\beta/2]$, with the projector slice $\tau = 0$
at the center of each panel. The measurement leaves a disturbance at
$\tau = 0$ that heals as one moves away from this slice in either direction.
Its extent depends strongly on the anisotropy: at $\Delta = 1.0$ it is
confined to a narrow strip, and the profile returns to the unmeasured value
$\langle \hat{S}^z_j\rangle = 0$ within a few units of imaginary time, whereas at
$\Delta = -0.75$ and $\Delta = -0.95$ it extends over a progressively larger
range of $\tau$, so that larger $\beta$ is required for it to heal within the
window. Periodicity in $\tau$ makes it necessary to choose $\beta$ large enough so that the disturbance heals well before
$\tau=\pm\beta/2$,  so that observables at $\tau=0$ are not affected by it. We now quantify this healing scale.

We use the block magnetization
$m_A(\tau) = |A|^{-1}\sum_{j\in A}\langle \hat{S}^z_j(\tau)\rangle_{q_A,-q_A}$. Since $\hat{H}$ and
the projectors are real and symmetric in the $\hat{S}^z$ basis, the trace closure
$\ket{\alpha(0)} = \ket{\alpha(\beta)}$ makes $m_A(\tau)$ symmetric under
$\tau \to -\tau$, as seen in Fig.~\ref{fig:heatmap_pi}. We therefore fit the
finite-$\beta$ form
\begin{equation}
    m_A(\tau) \;=\; A_0\,
    \frac{\cosh\!\big[(\beta/2 - \tau)/\tau_*\big]}
         {\cosh\!\big[(\beta/2)/\tau_*\big]},
    \label{eqn:cosh_fit}
\end{equation}
the symmetric combination of the direct decay and its periodic image, which
defines the healing scale $\tau_*$; an analogous single-mode form is
standard for finite-temperature imaginary-time
correlators~\cite{Qin2017}. The amplitude $A_0$ is fitted freely rather than fixed to $m_A(0)$, since the disturbance immediately after the measurement is not
described by a single decay mode. We therefore fit the signed data on
the tail $\tau\in[w\,\tau_*,\tau_{\max}]$ with $w\in\{1.5,2,2.5\}$,
where $\tau_{\max}\le\beta/2$ is the largest $\tau$ at which
$|m_A(\tau)|\ge 10^{-2}$; the windows are placed self-consistently on
the fitted $\tau_*$, and windows shorter than $0.5\,\tau_*$ are
discarded. We quote the mean over windows, with an error combining in
quadrature half the spread over windows and the largest statistical
fit error, the latter only indicative because $m_A(\tau)$ at
different $\tau$ is correlated. When $\tau_{\max}<2\tau_*$ no window
remains and $\tau_*$ cannot be extracted.

To check these values independently, we compute a ground-state correlator
by exact diagonalization at the same $L = 24$. With $\ket{\psi_0}$ the ground
state in the $S^z_\text{tot} = 0$ sector and $\hat{O} = \sum_{j\in A} \hat{S}^z_j$, we
form $\ket{\phi} = (\hat{O} - \braket{\hat{O}})\ket{\psi_0}$, where $\braket{\hat{O}}=0$ by
spin-flip symmetry, and evaluate
\begin{equation}
    C(\tau) \;=\; \braket{\phi | e^{-\tau (\hat{H} - E_0)} | \phi}
    \;=\; \sum_{n>0} \big| \braket{n | \hat{O} | \psi_0} \big|^2 e^{-\tau (E_n - E_0)}
    \label{eqn:ed_correlator}
\end{equation}
by imaginary-time propagation; the second form follows on inserting a
complete set of eigenstates. $C(\tau)$ is not the same
observable as $m_A(\tau)$, whose spectral weights also involve the projector,
but both generically decay with the gap to the lowest state that couples to
$\hat{O}$, so that $C(\tau) \sim e^{-\tau/\tau_*}$ at large $\tau$. Fitting this
asymptotic tail gives $\tau_*^{\rm ED}=2.391$, $8.607$ and $17.721$ at
$\Delta=1$, $-0.75$ and $-0.95$. The top right panel of Fig.~\ref{fig:heatmap_pi} compares
the SSE values with these in two magnetization sectors and for several
$\beta$. Over a range in which $\tau_*$ varies by a factor of about seven,
all values agree with ED within $3\%$. For $\beta\ge 3L$ the two sectors
agree with each other within errors, as expected since the decay rates are
eigenvalues of $\hat{H}$ in the $S^z_\text{tot}=0$ sector and $q_A$ enters only
through the spectral weights, and there is no trend with
$\beta$. The one significant deviation, at $\Delta=-0.75$, $q_A=5$ and
$\beta=2L$, occurs where $\beta/2$ is only about $2.8\,\tau_*$ and the fit
window is short.

The decay rate is that of the lowest state with
$\braket{n|\hat{O}|\psi_0}\neq 0$, not necessarily the first excited state. At
$\Delta=1$ the first excited state carries momentum $\pi$, for which
$\braket{n|\hat{O}|\psi_0}\propto\sum_{j\in A}e^{i\pi j}$ vanishes for even $|A|$,
so that $\tau_*=2.39$ is shorter than $1/\Delta E=5.47$; at
$\Delta=-0.75$ and $-0.95$ the lowest excitation couples to $\hat{O}$ and
$\tau_*=1/\Delta E$.\\

\begin{figure*}[t]
    \centering \includegraphics{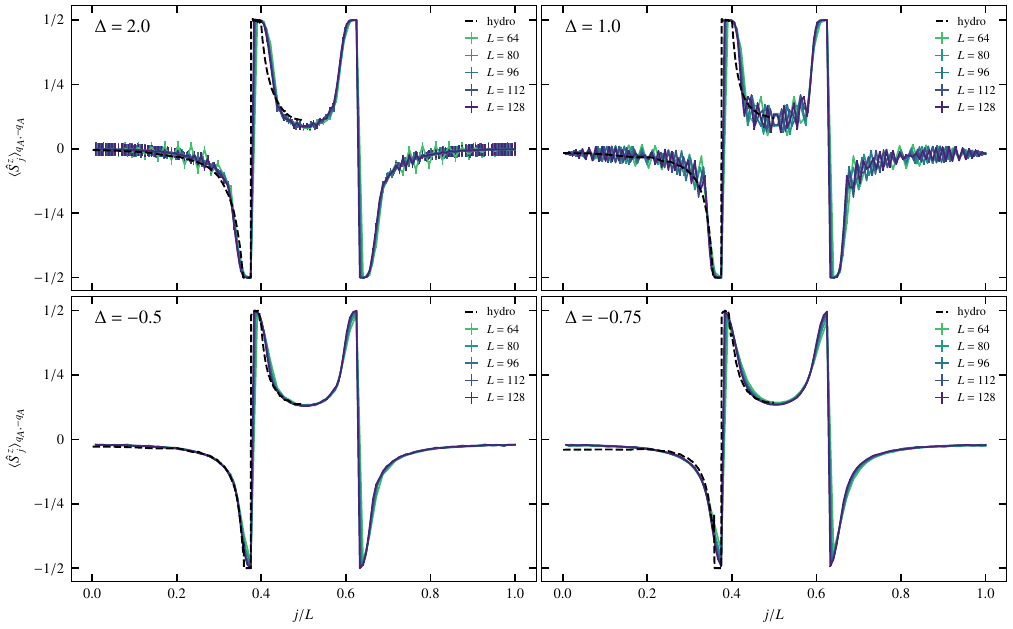}
   \caption{Post-measurement density profile $\langle \hat{S}^z_j \rangle_{q_A,-q_A}$ in
one dimension for $L \in \{64, 80, 96, 112, 128\}$, plotted against the
rescaled coordinate $j/L$, at the critical anisotropies
$\Delta = 1.0,\, -0.5,\, -0.75$ and the gapped point $\Delta = 2.0$. The
projected region of $|A| = L/4$ sites is centred in the chain, with
$q_A = |A|/4$. The inverse temperature is $\beta = 2L$, $5L$, $8L$, and
$L/2$ at $\Delta = 1.0$, $-0.5$, $-0.75$, and $2.0$, respectively. Dashed
lines show the imaginary-time hydrodynamic prediction of
Sec.~\ref{sec:imag_time_hydrodynamics}.}
    \label{fig:1d_fss}
\end{figure*}

The $\Delta$ dependence of $\tau_*$ follows from the spinon velocity. For a
critical chain, the finite-size gap in the channel identified above is
$\Delta E \simeq 2\pi v(\Delta)/L$, with the spinon
velocity~\cite{DesCloizeaux1966}
\begin{equation}
    v(\Delta) \;=\; \frac{\pi}{2}\,
    \frac{\sqrt{1-\Delta^2}}{\arccos\Delta},
    \label{eqn:spinon_velocity}
\end{equation}
so that $\tau_* \simeq L/2\pi v(\Delta)$, and healing slows as $v \to 0$ on
approach to the ferromagnetic point. At $L = 24$ this estimate gives
$\tau_* = 2.43$ and $8.89$ at $\Delta = 1.0$ and $\Delta = -0.75$, within a
few percent of the ED values, but $21.99$ at $\Delta = -0.95$, well above
$\tau_*^{\rm ED}=17.72$.

This deviation reflects the crossover to the ferromagnetic point. At
$\Delta=-1$ the lowest excitation is a magnon with quadratic dispersion
$E(k)=1-\cos k$, so that the gap scales as $L^{-2}$. Close to $\Delta=-1$
the dispersion is linear only for $k \ll v(\Delta)$, while the curvature
remains of order one; the estimate $\Delta E\simeq 2\pi v/L$ therefore
requires $L \gg \pi/v(\Delta)$. At $L=24$ this condition is satisfied at
$\Delta=1.0$ ($\pi/v=2.0$) and $\Delta=-0.75$ ($\pi/v=7.3$), but only
marginally at $\Delta=-0.95$ ($\pi/v=18.1$), where the quadratic correction
raises the gap and the conformal estimate overestimates $\tau_*$. Setting
$\beta$ as a multiple of $L/2\pi v(\Delta)$ is therefore conservative, since
this scale exceeds the measured $\tau_*$ at all anisotropies studied;
convergence is verified directly in Appendix~\ref{sec:beta_convergence}. Note: for $\Delta=2.0$ the chain has a finite gap and we observe that keeping $\beta=L/2$ in the simulations is sufficient to get scaling collapse for different $L$'s.

\paragraph{$\beta$ scaling in 2d.} The inverse temperatures follow from the healing
scale, as in one dimension, and are determined in two steps (bottom-right panel of
Fig.~\ref{fig:heatmap_pi}). For the $N_x\times N_x$ square lattice we scale $\beta$
linearly with $N_x$. This suppresses the spin-wave excitations, whose finite-size gap
scales as $c/N_x$ with $c$ the spin-wave velocity, but at $\Delta=1.0$ it does not
suppress the tower of states, whose gap scales as
$1/N_x^2$~\cite{auerbach2012interacting}. (At $\Delta=-0.6$ the tower states lie outside the $S^z_{\rm tot}=0$ sector~\cite{Tasaki2019}). We do not expect the tower of states to change the physics of the post-measurement state. Similar to one dimension we use $q_A=\max(q_A)-1$ to determine the healing scale $\tau_*$ which is then used to get an estimate of $\beta$ for each value of $\Delta$. First, varying $\beta$ on an $8 \times 8$ lattice with a $4 \times 4$ projected block fixes the prefactor [panels (a) and (c)]: at $\Delta = -0.6$, the window $0 \le \tau \le \beta/2 = N_x/2$ at $\beta = N_x$ is too short for $m_A(\tau)$ to heal, whereas all $\beta \geq 2N_x$ agree within statistical errors; at $\Delta = 1.0$, where $\tau_*$ is shorter, no deviation is resolved even at the smallest value $\beta = N_x$. 
Second, we test whether this scaling survives as the system
size grows [panels (b) and (d)]: plotted against $\tau/N_x$ at fixed $\beta/N_x$, the curves for $N_x = 8$, $12$, and $16$ collapse, showing that the healing scale grows proportionally to $N_x$, so that the chosen ratio remains
sufficient at larger sizes. By the symmetry of $m_A(\tau)$, only $0 \le \tau \le \beta/2$ is shown; each curve ends either at $\tau = \beta/2$, which is why the $\beta = N_x$ curve in panel (a) stops at
$\tau = 4$, or where $|m_A(\tau)|$ reaches the statistical noise level, beyond which its sign is no longer resolved.

\subsection{Post-measurement density profile in one dimension}
\label{sec:results_1d_fss}
We now turn to the central object of this work: the conditioned density
profile $\left< \hat{q}_j \right> = \frac{1}{2} + \langle \hat{S}^z_j \rangle$ at $\tau = 0$ as a function of the
anisotropy $\Delta$ and the system size $L$. Throughout this section a
contiguous central region $|A| = L/4$ is projected into the 
sector with U(1) charge $q_A = 3|A|/4$, so that the conditioned magnetization per site in $A$
is fixed at $q_A/|A|-1/2 = 3/4-1/2 = 1/4$ across all system sizes. The inverse temperature
is chosen as a function of $\Delta$ from the finite-size gap, following the
healing analysis of Sec.~\ref{sec:results_imag_time}; representative values
and convergence checks are given in Appendix~\ref{sec:beta_convergence}.

\paragraph{Scaling collapse.}
Figure~\ref{fig:1d_fss} shows the profiles for
$L \in \{64, 80, 96, 112, 128\}$. At all anisotropies, the curves for
different $L$ collapse onto a single function of $j/L$ within the simulated
sizes, both inside and outside the projected region. For $\Delta > 0$, the
charge saturates, $\langle \hat{S}^z_j\rangle = \pm 1/2$, in regions
on either side of the boundary of $A$ that occupy a fixed fraction of the
chain. The saturated regions are present at the critical point $\Delta = 1.0$ as
well as at the gapped point $\Delta = 2.0$, indicating that they result from
conditioning on an atypical $q_A$ rather than from criticality. The
hydrodynamic prediction of Section~\ref{sec:imag_time_hydrodynamics} (dashed lines) follows the collapsed profiles
closely; as a coarse-grained description, it does not capture the
site-to-site oscillations at $\Delta = 1.0$.

\paragraph{Negative anisotropy.}
For $\Delta < 0$, the SSE and hydrodynamic profiles differ at the boundary
of $A$. The hydrodynamic prediction again possesses regions with saturated magnetization $\pm 1/2$, whereas the SSE profile reaches close to $\pm 1/2$ only at the
boundary itself, so that no saturated regions are visible with the simulated
system sizes. We attribute this discrepancy to a finite-size effect that we analyze in more detail in 
Sec.~\ref{sec:cartoon_wavefunction}.

\paragraph{Ferromagnetic point.}
At $\Delta = -1$, the ground state is $(N+1)$-fold degenerate, and its
member in the $S^z_\text{tot} = 0$ sector is
$\ket{\psi_0} \propto (\hat{J}^-)^{N/2}\ket{\uparrow_1\cdots\uparrow_N}$ with
$\hat{J}^- = \sum_j (-1)^j \hat{S}^-_j$, where the sign accounts for the
sublattice rotation. All basis states of the sector therefore appear in
$\ket{\psi_0}$ with equal probability. After the projection, permutation
symmetry within $A$ and within $\bar A$ yields a flat profile,
$\langle \hat{S}^z_j\rangle_{q_A} = q_A/|A|$ for $j \in A$ and
$-q_A/(L - |A|)$ for $j \in \bar A$, as confirmed numerically in
Appendix~\ref{sec:ed_benchmark}. Since the gap at this point scales as
$L^{-2}$, the required $\beta$ grows as $L^2$, and we do not include
$\Delta = -1$ in Fig.~\ref{fig:1d_fss}.

\begin{figure*}[ht]
    \centering
    \includegraphics{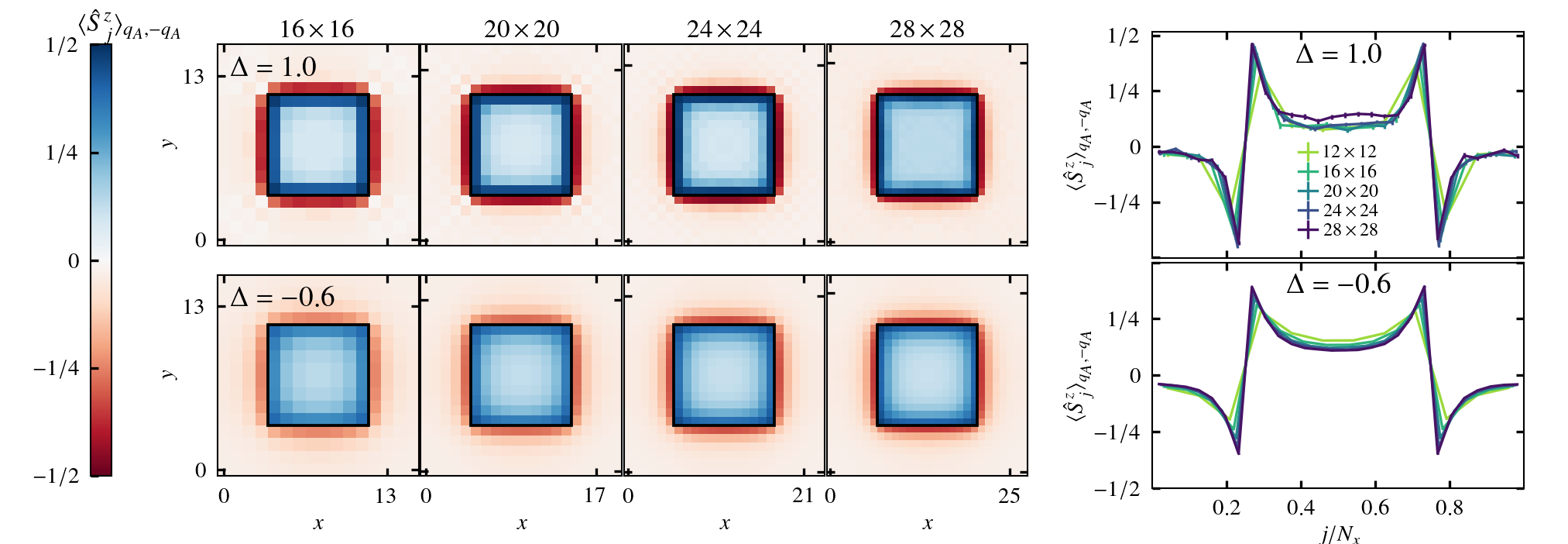}
    \caption{Post-measurement profile $\langle \hat{S}^z_j \rangle_{q_A,-q_A}$ of the XXZ
model on $N_x \times N_x$ square lattices at $\Delta = 1.0$ (top,
$\beta = 3N_x$) and $\Delta = -0.6$ (bottom, $\beta = 5N_x$). The central
$(N_x/2)\times(N_x/2)$ block $A$ (black square) of $|A| = N_x^2/4$ sites is
projected onto $q_A = |A|/4$. (Left) Heat maps for
$N_x \in \{16, 20, 24, 28\}$; blue (red) indicates spin-up (spin-down)
polarization. (Right) Cuts along $y = N_x/2$ for
$N_x \in \{12, 16, 20, 24, 28\}$, plotted against $j/N_x$.}
\label{fig:2d_results}
\end{figure*}

\subsection{Post-measurement density profile in two dimensions}
\label{sec:results_2d_fss}
To test whether the features identified in one dimension are specific to
the chain geometry, we study the post-measurement profile
$\langle \hat{S}^z_j \rangle$ at $\tau = 0$ on $N_x \times N_y$ square lattices,
$ N_x = N_y$, with $N_x \in \{12, 16, 20, 24, 28\}$. A central
$(N_x/2)\times(N_x/2)$ block of $|A| = N_x^2/4$ sites is projected onto the sector
$q_A = |A|/4$, so that, as in one dimension, the magnetization per site in
$A$ is $1/4$. We consider $\Delta = 1.0$ and $\Delta = -0.6$, with
$\beta = 3N_x$ and $\beta = 5N_x$, respectively; these choices are justified in Sec.~\ref{sec:results_imag_time}.

\paragraph{Profiles in two dimensions.}
Figure~\ref{fig:2d_results} (left) shows the conditioned profile as heat maps. As in one dimension, the conditioning polarizes the spins on either side of the boundary of $A$, and the polarization is stronger at
$\Delta = 1.0$ than at $\Delta = -0.6$. In two dimensions, this produces a
polarized perimeter at the boundary of $A$, with an oppositely polarized perimeter
just outside it. At the sizes simulated with Post-measurement Quantum Monte Carlo, however, the polarized layer is only about one site deep and it barely reaches full polarization at $N_x=28$, even at
$\Delta = 1.0$.
\paragraph{Finite-size scaling in two dimensions.}
Figure~\ref{fig:2d_results} (right) shows the profiles along the cut
$y = N_x/2$, plotted against $j/N_x$. The cuts for different $N_x$
approximately collapse and reproduce the structure of the one-dimensional
profiles, but the deviations between sizes show that finite-size effects
remain significant at the simulated $N_x$. For $\Delta > 0$, we therefore expect fully polarized boundary layers, as in one dimension, to emerge at larger system sizes. For $\Delta < 0$,
the one-dimensional analysis of Sec.~\ref{sec:cartoon_wavefunction} shows that polarized boundaries also emerge in the thermodynamic limit, and we expect the same in two dimensions.

\section{Insights from cartoon wavefunctions}

\label{sec:cartoon_wavefunction}

The QMC results of Sec.~\ref{sec:results} have revealed the main features of post-measurement states. However, as seen in Fig.~\ref{fig:1d_fss} and discussed in paragraph \ref{sec:results_1d_fss}.{\it b}, for negative $\Delta$ the expected  saturated regions are not visible for the system sizes that can be reached with QMC. In Sec.~\ref{sec:results} we attributed the absence of saturated regions in this regime to a finite-size effect. Here we provide stronger support for this claim, with an analysis based on 
cartoon wavefunctions for the XXZ ground state in one dimension proposed by Cirac and Sierra in Ref.~\cite{cirac2010infinite}.

Cirac and Sierra proposed a Jastrow ansatz as an approximate ground-state wavefunction for the critical XXZ chain (i.e. for $-1 < \Delta \leq 1$). 
With this ansatz, the squared amplitude of configurations in the $\hat{S}^z$ basis defines a classical long-range
statistical-mechanics problem equivalent to a Coulomb gas, which gives direct access to the conditioned magnetization profile by minimizing the Coulomb energy of the charge distribution. In this Section we argue that this simplified description of the true ground state of the XXZ chain is a good model to capture the finite-size effects at play.

Throughout this Section, we work
in the zero-total-magnetization sector,
$\hat{S}^z_{\mathrm{tot}}=\sum_{j=1}^L \hat{S}_j^z=0$,
and all sums over spin configurations are understood to be restricted to this
sector.

\subsection{Cirac--Sierra Jastrow ansatz}
\label{subsec:cirac_sierra_state}

Let $\mathbf{s}=(s_1,\ldots,s_L)$ denote an $\hat{S}^z$-basis configuration,
\begin{equation}
    \hat{S}_j^z\ket{\mathbf{s}}=s_j\ket{\mathbf{s}},
    \qquad s_j=\pm\frac12 .
\end{equation}
For a periodic chain of even length $L$, the Cirac-Sierra Jastrow ansatz for the ground state reads~\cite{cirac2010infinite}
\begin{equation}
\label{eq:CS_wavefunction}
    \Psi(\mathbf{s})
    =
    \frac{1}{\sqrt{\mathcal Z_0}}
    \exp\!\left[
        i\pi\sum_{j\ {\rm odd}}\left(s_j-\frac12\right)
    \right]
    \prod_{1\le j<k\le L}
    (z_j-z_k)^{4\alpha s_js_k},
\end{equation}
where
\begin{equation}
    z_j=e^{2\pi i j/L},
    \qquad
    \Delta=-\cos(2\pi\alpha),
    \qquad
    0<\alpha\le\frac12 .
\end{equation}
The phase in Eq.~\eqref{eq:CS_wavefunction} drops when one evaluates expectation values of observables that are diagonal in the $\hat{S}^z$-basis.
It is therefore convenient to introduce the logarithmic chord kernel
\begin{equation}
\label{eq:CS_kernel}
    K_{jk}
    =
    \begin{cases}
    \displaystyle
    \log\!\left[
        2\left|\sin\!\left(\frac{\pi(j-k)}{L}\right)\right|
    \right], & j\ne k,\\[2mm]
    0, & j=k,
    \end{cases}
\end{equation}
and write the normalized probability of a spin configuration as
\begin{equation}
\label{eq:CS_probability}
    p_0(\mathbf{s})
    =|\Psi(\mathbf{s})|^2
    =
    \frac{1}{\mathcal Z_0}
    \exp\!\left[
        8\alpha
        \sum_{1\le j<k\le L}s_js_k K_{jk}
    \right].
\end{equation}
Thus, for observables diagonal in the $\hat{S}^z$-basis, the squared amplitude of
the ansatz is equivalent to the Gibbs weight of a classical Ising-type model
on a ring with long-range logarithmic interactions.

\begin{figure*}[ht]
    \centering
    \includegraphics{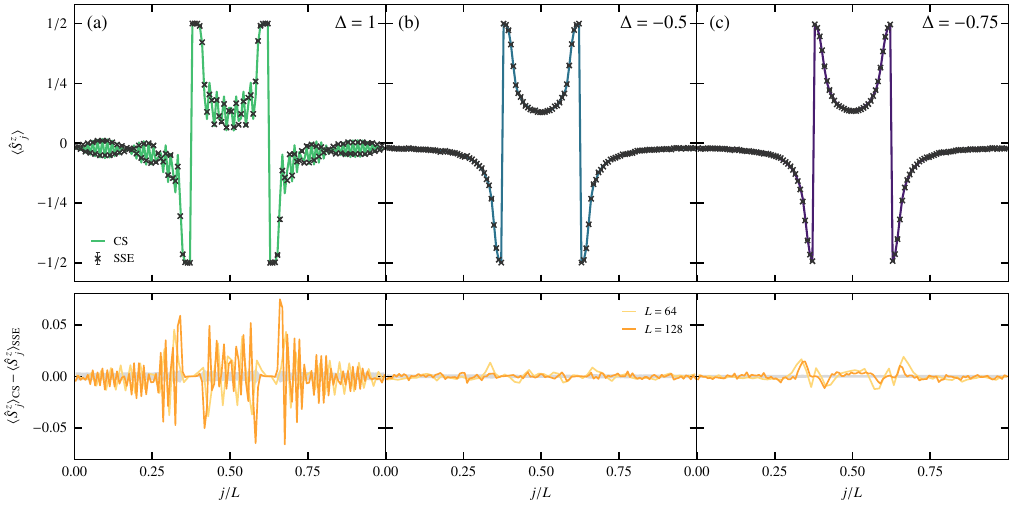}
    \caption{Comparison of Cirac–Sierra and SSE profiles for the XXZ
chain, with the central block of $|A| = L/4$ sites projected onto $q_A = |A|/4$ in the $S^z_\text{tot} = 0$ sector. Top: $\langle \hat{S}^z_j \rangle$ from CS (lines) and SSE (cross) at $L = 128$ for (a) $\Delta = 1$, (b) $\Delta = -0.5$, and (c) $\Delta = -0.75$, with SSE at $\beta/L = 2$, $5$, and $8$, respectively; SSE error bars are smaller than the symbols. Bottom: difference
$\langle \hat{S}^z_j \rangle_\text{CS} - \langle \hat{S}^z_j \rangle_\text{SSE}$ for
$L = 64$ (light orange) and $L = 128$ (dark orange); the grey band marks the SSE
uncertainty ($\pm 1\sigma$) at $L = 128$.}
    \label{fig:CS_vs_SSE}
\end{figure*}

\subsection{Conditioning the subsystem magnetization}
\label{subsec:CS_conditioning}
As in Sec.~\ref{sec:setup}, denote $q_A$ the magnetization in the subsystem $A$:
\begin{equation}
q_A(\mathbf{s})=\sum_{j\in A}s_j .
\end{equation}
The biased ensemble associated with the parameter $\lambda$ introduced
in Eq.~\eqref{eq:ZAmotiv} is
\begin{equation}
\label{eq:CS_biased_measure}
    p_{\lambda}(\mathbf{s})
    =
    \frac{p_0(\mathbf{s})
          e^{\lambda q_A(\mathbf{s})}}
         {Z_A(\lambda)},
    \qquad
    Z_A(\lambda)
    =
    \sum_{\mathbf{s}}p_0(\mathbf{s})
          e^{\lambda q_A(\mathbf{s})}.
\end{equation}
Its local magnetization profile is
\begin{equation}
\label{eq:CS_biased_profile}
    m_j(\lambda)
    :=\left\langle \hat{S}_j^z\right\rangle_{\lambda}
    =\sum_{\mathbf{s}}
      s_j p_{\lambda}(\mathbf{s}).
\end{equation}

The ensemble that corresponds directly to a projective measurement with
outcome $q_A$ is instead
\begin{equation}
\label{eq:CS_fixed_measure}
    p(\mathbf{s}\mid q_A)
    =
\frac{p_0(\mathbf{s})
          \delta_{q_A(\mathbf{s}),q_A}}
         {p(q_A)},
    \qquad
    p(q_A)
    =
    \sum_{\mathbf{s}}p_0(\mathbf{s})
          \delta_{q_A(\mathbf{s}),q_A},
\end{equation}
with conditioned profile
\begin{equation}
\label{eq:CS_fixed_profile}
    m_j(q_A)
    :=\left\langle \hat{S}_j^z\right\rangle_{q_A}
    =\sum_{\mathbf{s}}
      s_j p(\mathbf{s}\mid q_A).
\end{equation}
For small $L$, Eqs.~\eqref{eq:CS_biased_profile} and
\eqref{eq:CS_fixed_profile} can be evaluated by enumerating the
$\binom{L}{L/2}$ configurations in the zero-magnetization sector.  At finite
$L$ the biased and fixed-$q_A$ ensembles are distinct.  In the large-deviation
scaling limit, however, tuning $\lambda$ so that
$\langle q_A(\mathbf{s})\rangle_{\lambda}$ equals the target value
selects the same leading saddle-point profile.

\subsection{Classical Monte Carlo sampling}
\label{subsec:CS_monte_carlo}

For system sizes beyond exact enumeration, we sample the classical probability
distribution defined by the Cirac-Sierra ansatz using a Metropolis algorithm.
The elementary updates exchange an up spin and a down spin, thereby preserving
the total magnetization. After thermalization, the conditioned magnetization
profile is obtained by averaging the local spins over the sampled
configurations.

The biased ensemble in Eq.~\eqref{eq:CS_biased_measure} is sampled by including
the field $\lambda$ in the Metropolis weight. Alternatively, the fixed-$q_A$
ensemble in Eq.~\eqref{eq:CS_fixed_measure} is sampled directly by allowing
only exchanges that preserve the magnetization of the measured region $A$. See Figures \ref{fig:CS_vs_SSE} and \ref{fig:limit_shape} for examples on which we elaborate in the next subsection.

\subsection{Comparison with QMC for the true XXZ ground state wavefunction}\label{sec:cs_vs_sse}
In Fig.~\ref{fig:CS_vs_SSE} we compare the Cirac-Sierra Jastrow ansatz for the critical XXZ chain with
the SSE results for the exact ground state at $L = 128$ for $\Delta = 1$, $-0.5$, and $-0.75$ (top),
together with their difference at $L = 64$ and $L = 128$ (bottom); the
agreement at the other sizes of Fig.~\ref{fig:1d_fss} is similar. For
$\Delta < 0$, the two profiles agree closely, and their difference
decreases with $L$. At $\Delta = 1$, the ansatz overestimates the amplitude
of the staggered (N\'eel-like) oscillation, but it reproduces the overall
shape of the profile and the width of the saturated regions, on which the
difference vanishes. The Cirac–Sierra Jastrow state thus captures the post-measurement
profiles at the sizes simulated with post-measurement SSE, which allows us to access the density profiles at larger system sizes.

\begin{figure*}[ht]
    \centering
    \includegraphics{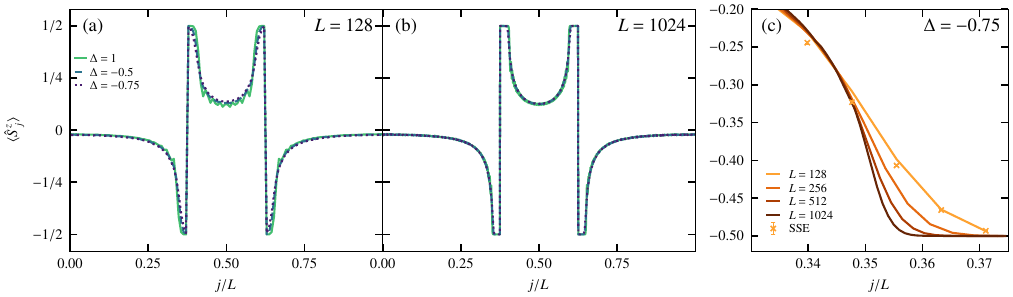}
    \caption{Cirac–Sierra profiles beyond the sizes simulated with SSE, for the
same geometry and sector as in Fig.~\ref{fig:CS_vs_SSE}. (a), (b)
$\langle \hat{S}^z_j \rangle$ for $\Delta = 1$ (solid), $-0.5$ (dashed), and
$-0.75$ (dotted) at (a) $L = 128$ and (b) $L = 1024$. The $\Delta = 1$
profiles are smoothed by the three-site average
$\bar s_j = (s_{j-1} + 2 s_j + s_{j+1})/4$, applied separately inside and
outside $A$, which removes the site-alternating (N\'eel) component.
(c) Edge of the outer dip for $\Delta = -0.75$: CS for
$L = 128$, $256$, $512$, and $1024$ (lines) and SSE at $L = 128$ (cross);
the offset of the leftmost SSE point reflects the CS–SSE difference shown
in Fig.~\ref{fig:CS_vs_SSE}.}
    \label{fig:limit_shape}
\end{figure*}

Fig.~\ref{fig:limit_shape} shows how saturated regions emerge
within the Cirac-Sierra Jastrow ansatz beyond the sizes accessible to SSE.
For $\Delta=-0.75$, panel (c) exhibits the progressive formation
of a plateau at $\langle \hat{S}_j^z\rangle=-1/2$, although no such
plateau is visible at the smaller sizes where the Cirac-Sierra and SSE
profiles agree. These results show that finite-size effects
can conceal saturated regions within the Cirac-Sierra state.
Moreover, panels \ref{fig:limit_shape}.(a) and \ref{fig:limit_shape}.(b) show that the profiles for
different $\Delta$ approach a common shape as $L$ increases.
We explain this convergence using the continuum description
developed in the following subsection.

\subsection{Coulomb gas and continuum limit}
\label{subsec:CS_continuum}

To compare directly with Sec.~\ref{subsec:XX_profile}, we take the
thermodynamic limit of the half-filled ring and then let the measured
interval grow, in the regime $1\ll\ell=N_A\ll L$. Centering the spatial
coordinate on the interval, we write
\begin{equation}
    A=[-\ell/2,\ell/2],
    \qquad \xi=\frac{x}{\ell},
    \qquad \tilde\lambda=\frac{\lambda}{\ell}.
\end{equation}
We keep $\tilde\lambda$ fixed, consistently with the one-dimensional
scaling in Eq.~\eqref{eq:scaling_ZA}. Let $m(\xi)$ denote the coarse-grained
magnetization profile, so that the particle density is $m(\xi)+1/2$.
We consider localized, neutral perturbations of the half-filled background:
\begin{equation}
\begin{gathered}
    -\frac12\le m(\xi)\le\frac12,
    \qquad m(\xi)\longrightarrow0\quad (|\xi|\to\infty),\\
    \int_{\mathbb R}m(\xi)\,d\xi=0.
\end{gathered}
\label{constraints}
\end{equation}

On the scale of the measured interval, the logarithmic chord kernel becomes
\begin{equation}
\begin{split}
    \log\!\left[2\left|\sin\frac{\pi(x-y)}{L}\right|\right]
    ={}&\log\frac{2\pi\ell}{L}\\
    &+\log|\xi-\eta|+o(1),
\end{split}
\end{equation}
where $\eta=y/\ell$. The additive constant drops out of the continuum
interaction by neutrality. The leading profile-dependent cost is
$\ell^2\mathcal E^{\rm CS}_{\tilde\lambda}[m]$, with
\begin{equation}
\label{eq:CS_continuum_energy}
\begin{split}
    \mathcal E^{\rm CS}_{\tilde\lambda}[m]
    ={}&-4\alpha\iint_{\mathbb R^2}m(\xi)m(\eta) \log|\xi-\eta|\,d\xi\,d\eta\\
    &-\tilde\lambda\int_{-1/2}^{1/2}
      \left(m(\xi)+\frac12\right)d\xi.
\end{split}
\end{equation}
The constant $1/2$ in the bias term ensures that $\lambda$ couples to
the charge $q_A$, as in Eq.~\eqref{eq:ZAmotiv}. After subtracting the
homogeneous background contribution, the configurational entropy change
is of order $\ell$, and is subleading to the order-$\ell^2$ cost.

The Cirac-Sierra energy functional~\eqref{eq:CS_continuum_energy} can be viewed as the two-dimensional electrostatic energy of a charge distribution $m(x)$ along a line, similar to the one found in closely related random matrix problems~\cite{fogler1995probability,majumdar2009index,majumdar2011many,marino2014phase,marino2016number,smith2021full}. Importantly, the functional~\eqref{eq:CS_continuum_energy}
contains two terms: the first term is the Coulomb repulsion term, which on its own
favors a uniform density profile, while the second term is the potential energy in the subregion. The latter term favors bringing charge into the
subregion, or moving it out, depending on its sign. Also, the second term only depends on the
total mass inside the subregion, not on how this mass is
distributed.

The density profile results from the competition between the two terms. To
understand this competition intuitively, imagine starting from a uniform
profile and then suddenly switching on the second term: particles close to the
boundaries start to move in or out of the subregion by crossing a short
distance, they can therefore benefit from the second term while initially
making only a local change to the profile, so not significantly impacting the first term. As more mass is transferred, the
redistribution becomes more costly for the first term, until the
cost balances the gain. Since the density has upper and lower bounds,
accumulation and depletion near the boundaries can create saturated
regions. This is an intuitive picture of energy minimisation.

Mathematically, the density profile is obtained by minimizing the functional~\eqref{eq:CS_continuum_energy} subject to the constraints
in Eq.~\eqref{constraints}.
Alternatively, for a prescribed subsystem magnetization density
$m_A=M_A/N_A=q_A/N_A-1/2$, one minimizes only the interaction term,
with the additional constraint
\begin{equation}
\label{eq:CS_fixed_constraints}
    \int_{-1/2}^{1/2}m(\xi)\,d\xi=m_A.
\end{equation}
The two formulations select the same leading profile when
$\tilde\lambda$ is chosen to yield the prescribed $m_A$.
At $\alpha=1/4$, corresponding to $\Delta=0$, the Cirac--Sierra ansatz
reproduces the XX ground-state probability exactly~\cite{cirac2010infinite}.
For any fixed $\alpha>0$, the factor $\alpha$ multiplies the entire
interaction energy and therefore does not affect its minimizer at fixed
$m_A$. The leading conditioned CS profile consequently coincides with
the half-filled XX-chain limit shape. In the physical coordinate of
Sec.~\ref{subsec:XX_profile}, this means the optimum of~(\ref{eq:CS_continuum_energy}) is
\begin{equation}
    m^*(\xi)=\rho_{\rm XX}(\ell\xi,0)-\frac12,
\end{equation}
where $\rho_{\rm XX}$ is the density profile determined by
Eqs.~\eqref{eq:F_XX} and~\eqref{eq:rhoA_constraint}, with
$\rho_\infty=1/2$ and $\rho_A=1/2+m_A$.
At fixed bias, the corresponding XX profile instead uses the rescaled
bias $\tilde\lambda/(4\alpha)$.

The same independence of the leading conditioned profile from
$\alpha>0$, at fixed subsystem magnetization density, holds
for a system with periodic boundary conditions.
This explains why the profiles in Fig.~\ref{fig:limit_shape}
approach a common shape for different values of
$-1<\Delta\le1$.

The agreement with SSE at accessible sizes supports a similar
finite-size explanation for why plateaus are not visible in
the QMC data of Fig.~\ref{fig:1d_fss}. Note that despite the fact that the CS profile is independent of $\Delta$, 
the hydrodynamic XXZ profiles retain a minor dependence on $\Delta$ in the thermodynamic limit.

\subsection{Discussion}
\label{subsec:cartoon_border}

The Coulomb gas formulation that we obtained after trading the exact ground state of the XXZ chain for the Cirac-Sierra Jastrow ansatz sheds some light on the post-measurement density bunching phenomenon. In fact, in that Coulomb gas formulation, we see that the bunching results from two competing phenomena: particles effectively repelling each other, and the subsystem $A$ being more attractive (or less attractive) than its complement.

This suggests that the bunching phenomenon that we observe generically in quantum many-body states might have analogies in everyday life. 
Consider, for instance, the border between France and Switzerland.
Higher salaries in Switzerland and lower housing costs in France can make
it attractive to work in Switzerland while living on the French side of the border and commuting every day. 
This causes cross-border workers to accumulate and live on the French side~\cite{Rerat2011,DebouzyReffetRochas2022,BourgainMathias2024}. At the same time, the French housing market has limited capacity, and if many people want to buy houses near the border, then prices go up, causing people to look for houses further away, where the demand is lower. Such a mechanism effectively generates repulsion between the cross-border workers. One would thus expect the housing density near the border between France and Switzerland to exhibit a bunching phenomenon. Based on the ideas we have developed throughout this paper, we would expect the housing density on the French side to be maximal, while houses on the Swiss side in the vicinity of the border should be empty. Of course, to be fair, the modeling would also need to include other aspects, such as the cost of a long commute for cross-border workers. This would effectively induce a cost that increases with the distance to the border, and such a term is absent from the functional (\ref{eq:CS_continuum_energy}). 
Nonetheless, we think that the analogy is rather intriguing and it could be interesting to investigate it further. More generally it would be interesting to find analogs of the density bunching phenomenon in everyday life.

\section{Conclusion}\label{sec:discussion}

We investigated the structure of the post-measurement state $\ket{\psi_{q,q_A}} \propto \hat{\Pi}_{q_A} \left| \psi_q \right>$  after a projective measurement of the charge $q_A$ of an extensive subsystem $A$ in the ground state $\left| \psi_q \right>$ of a many-body Hamiltonian with fixed total charge $q$. We focused on the regime of large deviations, where the subsystem density $\rho_A = q_A/N_A$ differs significantly from the ground state density $\rho= q/N$. Post-measurement states associated with such rare outcomes lie deep in the
large-deviation regime: their probability decays as $\exp(-N_A^{(d+1)/d} I)$,
Eq.~(\ref{eq:scaling_pqA}), and they therefore probe highly atypical, rare
`corners' of the ground-state wavefunction. Our results show that these corners
nevertheless carry universal structure, most prominently frozen regions near
the subsystem boundary, in which the density is pinned to its bounds (zero or one). Combining a post-measurement Quantum Monte Carlo procedure adapted from the recent  Ref.~\cite{Baweja2025} with results of the imaginary-time hydrodynamic approach initially developed by Abanov for the emptiness formation probability~\cite{abanov2006hydrodynamics}, which we adapted to our setup, we have shown
that, generically, ground states with fixed U(1) charge exhibit post-measurement density bunching, an interesting signal of many-body correlations in atypical parts of many-body ground states. Our main findings have been summarized in Sec.~\ref{sec:main_results}.

Let us conclude with a few perspectives for future work. First, we believe that the phenomenon of post-measurement density bunching is observable in cold atom experiments, at least for sufficiently small subsystems where the post-selection overhead is not too severe. 
For example, one can average over many subregions to obtain large datasets from single snapshots. Such a procedure was implemented recently in a quantum gas microscope experiment on two-dimensional continuous Fermi gases in Ref.~\cite{dixmerias2026universal} to extract the probability distribution $p(q_A)$ of atom number in a small disc, and similar experimental data could in principle be analyzed to reveal the density profiles and, more generally, all post-measurement observables which commute with the projective measurement itself. This opens up exciting perspectives for direct experimental confirmation of our findings.

Second, while here we focused primarily on density profiles, the post-measurement state $\ket{\psi_{q,q_A}}$ possesses many other interesting properties that would be worth investigating. For instance, it would be interesting to be able to describe correlations or entanglement in that state. In fact the entanglement entropy of the subsystem $A$ in the post-measurement state is nothing but the `symmetry-resolved entanglement' that has been extensively studied in various systems~\cite{laflorencie2014spin,goldstein2018symmetry,xavier2018equipartition,bonsignori2019symmetry}. To our knowledge, however, all existing works on ground state symmetry-resolved entanglement have focused on the regime of small deviations (i.e. of subsystem charge $q_A$ equal to the mean value $\rho N_A$ up to deviations of order one), and it would be interesting to investigate this quantity in the regime of large deviations. Also, it would be interesting to analyze how the measurement induces correlations in the state. For instance, in gapped models like the Su-Schrieffer-Heeger model of Fig.~\ref{fig:3density_profiles_FF}, ground state correlation functions (before measurement) decay exponentially, however the post-measurement state should exhibit power-law decaying correlations. This should hold at least in the region in Fig.~\ref{fig:3density_profiles_FF} (middle panel) where the fermion density interpolates between $0$ and $1/2$ (or $1$ and $1/2$), corresponding to a local Fermi level that is not within the band gap. Another related question is the one of the description of the fast density oscillations in the post-measurement density profiles of Fig.~\ref{fig:1d_fss} in the $\Delta > 0$ regime. Indeed, these oscillations are analogous to Friedel oscillations and it should be possible to adapt techniques developed in the context of trapped one-dimensional quantum liquids~\cite{brun2018inhomogeneous} to the post-measurement setup in order to describe them.

Finally, we note that impressive recent progress has been made on the exact calculation of the emptiness formation probability in interacting integrable systems, especially in the Lieb-Liniger model, see Refs.~\cite{khanikati2026emptiness,abanov2026emptiness}, which open up new perspectives in that area of mathematical physics. Adapting these new developments to the closely related problem of post-measurement density profiles in integrable quantum systems would be very nice. We believe that this represents an exciting and timely challenge in mathematical physics.

{\bf Note added.} While we were finishing this manuscript, a new preprint by Jordan and Abanov appeared~\cite{jordan2026emptiness}, where the post-measurement density profile for $q_A = 0$ (corresponding to the case of the emptiness formation probability) is computed exactly for the XXZ chain for $\Delta \neq 0$. It is yet unclear to us how our treatment of the XXZ chain using imaginary-twisted boundary conditions (Section~\ref{subsec:Bethe}) relates to their work. But their work opens up new perspectives on the analytical side, extending the very recent breakthroughs of~Refs.\cite{khanikati2026emptiness,abanov2026emptiness} to non-Galilean-invariant systems.

\begin{acknowledgments}

We thank Sasha Abanov, Mathias Albert, Filiberto Ares, Filippo Colomo, Fabian Essler, Dima Gangardt and Sara Murciano for stimulating discussions. We are also grateful to Fabien Alet for insightful comments about the QMC algorithm and to Etienne Granet for helpful exchange about imaginary-twisted Bethe equations.

We acknowledge support by the DFG through the cluster of excellence ML4Q (EXC 2004/2, project-id 390534769),
CRC1639 NuMeriQS (project-id 511713970), CRC TR185 OSCAR (project-id 277625399) and ANR-PRME UNIOPEN (ANR-22-CE30-0004-01). We acknowledge resources from Mésocentre EXPLOR of the University of Lorraine (project 2024CPMXX3457).
This work used in part the DanceQ library \cite{danceq_pub, danceq_code}.
\end{acknowledgments}

\appendix
\section*{Data Availability}
The data supporting the findings of this article is openly available in \cite{baweja2026data}.

\section*{Use of generative AI}

Claude Opus 5.5 was used for minor language editing and content checking throughout the text. The packaging of plotting scripts and metadata annotation for the supporting data publication was prepared using Claude Opus 5.5. ChatGPT was used to find and fix a mistake in Appendix \ref{sec:ffprobs}. Some of the numerical codes were optimized using Claude and ChatGPT. The authors accept full responsibility for all contents of this work.

\section{Post-measurement SSE: Numerical details}
\label{sec:pmsse_numeriqs}

This appendix provides the technical details supporting our results presented 
in the main text which we obtained by the post-measurement
SSE algorithm introduced in Sec.~\ref{subsec:algo_postmeas_sse}. The defined
object is the post-measurement density matrix
$\hat{\rho}_{q_A} \propto \hat{\Pi}_{q_A}\, e^{-\beta \hat{H}}\, \hat{\Pi}_{q_A}$ (Eq.~\eqref{eqn:rho_qA}),
where $\hat{\Pi}_{q_A}$ projects onto the $\sum_{j \in A} \hat{S}^z_j = q_A$ sector; the
algorithm in the variant used in the main text samples the partition
function $Z_{q_A,-q_A}$ (Eq.~\eqref{eqn:Z_variant2}), which reproduces expectation
values in $\hat{\rho}_{q_A}$ in the limit $\beta \to \infty$ studied here.
Observables in this work are expectation values of the local magnetization
$\langle \hat{S}^z_j \rangle$, measured exclusively on the basis state
$\ket{\alpha(\tau=0)}$ at the SSE trace boundary; this is the slice on
which $\hat{\Pi}_{q_A}$ acts, and it is the natural slice for evaluating
post-measurement observables.

We give (i) a graphical illustration of the constrained update and a
formal proof of ergodicity of the resulting Markov chain
(Sec.~\ref{sec:algorithm_details}); (ii) the directed loop equations and
their solution at $\tau=0$, together with the prescription for the free
parameter $\epsilon$ (Sec.~\ref{sec:directed_loop_tau0}); (iii) a
characterization of the boundary updates forbidden by the constraint,
establishing that their removal leaves the sampler unbiased and
quantifying the associated autocorrelation cost relative to a
post-selection reference (Sec.~\ref{app:boundary_update_pull_auto});
(iv) a benchmark against exact diagonalization
(Sec.~\ref{sec:ed_benchmark});
and (v) a direct verification of the convergence of the conditioned
density profile with $\beta$, confirming the healing-scale criterion
$\beta/2 \gg \tau_*(\Delta)$ of Sec.~\ref{sec:results_imag_time}
(Sec.~\ref{sec:beta_convergence}). We describe both algorithmic variants
throughout, but adopt the second variant in the main text; the empirical
justification appears in Sec.~\ref{sec:ed_benchmark}.

\subsection{Algorithm illustration and ergodicity}
\label{sec:algorithm_details}

\begin{figure}
    \centering
    \includegraphics[width=0.95\linewidth]{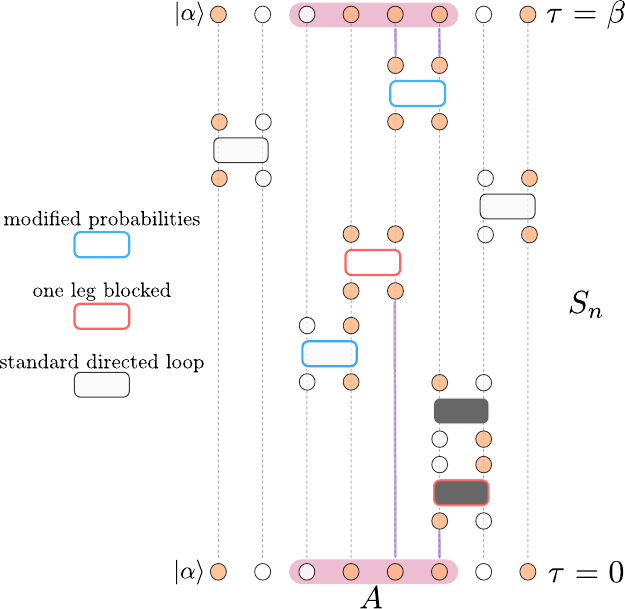}
    \caption{Schematic of the post-measurement SSE update for the first
    variant of the algorithm. Imaginary time runs from $\tau=0$
    (bottom) to $\tau=\beta$ (top); the projected region $A$ (pink) is
    constrained to magnetization $q_A$. Operator fill encodes type
    (empty: diagonal $\hat{H}_{1,b}$; dark grey: off-diagonal $\hat{H}_{2,b}$).
    Border colour encodes the directed-loop treatment of the vertex:
    \emph{blue} (vertex sits at $\tau=0$ within $A$, both legs on the
    projector; modified probabilities of
    Sec.~\ref{sec:directed_loop_tau0}), \emph{red} (bulk vertex with
    one leg whose worldline segment terminates on a $\tau=0$ site in
    $A$; bounce along the purple-marked leg), and \emph{black} (no
    legs blocked; standard directed loop update). Purple vertical
    lines mark the blocked legs of red-bordered operators.}
    \label{fig:algo_sketch}
\end{figure}

Figure~\ref{fig:algo_sketch} illustrates a representative SSE
configuration under the constrained update of
Sec.~\ref{subsec:algo_postmeas_sse} for the first variant of the
algorithm. Imaginary time runs vertically from $\tau=0$ (bottom) to
$\tau=\beta$ (top), with the basis state $\ket{\alpha(\tau=0)}$
identified with $\ket{\alpha(\tau=\beta)}$ by the trace. The subregion
$A$ at $\tau=0$ (and equivalently $\tau=\beta$, pink shading) is
constrained to fixed magnetization $q_A$. Operators are drawn as boxes
whose \emph{fill} encodes the operator type (empty: diagonal $\hat{H}_{1,b}$;
dark grey: off-diagonal $\hat{H}_{2,b}$) and whose \emph{border} encodes
the algorithmic treatment of the vertex during directed loop
construction, classified by how the loop's worldline traverses the
$\tau=0$ projector strip in $A$.
 
Three cases arise. \textit{Black-bordered} operators have no legs whose
worldline segment terminates at a $\tau=0$ site in $A$ without first
passing through another operator; they are updated by the standard
directed loop. \textit{Blue-bordered} operators are adjacent to $\tau=0$ on both sites of a marked bond in $A$, selected as described below. A type-a exit at such a vertex acts as a nearest-neighbour
transposition of two adjacent spins of the basis state
$\ket{\alpha(\tau=0)}$. Because such a transposition swaps a mixed-spin
pair $\ket{\uparrow\downarrow} \leftrightarrow \ket{\downarrow\uparrow}$,
it preserves $q_A$ provided both sites lie in $A$. The directed loop
equations are rederived for these operators in
Sec.~\ref{sec:directed_loop_tau0}, giving modified probabilities
$p_a, q_a$ on mixed-spin bonds and a deterministic bounce on
aligned-spin bonds. \textit{Red-bordered} operators have at least one leg whose worldline
segment ends on a blocked $\tau=0$ projector in $A$ without passing through
another operator. The purple vertical lines in
Fig.~\ref{fig:algo_sketch} mark these blocked legs. Standard directed
loop probabilities apply on the red-bordered operators, but any attempted exit along the purple-marked leg results
in a bounce, since following that leg would flip a spin at $\tau=0$
within $A$ and thereby change $q_A$.

Which $\tau=0$ operators in $A$ are blue is decided anew before every loop.
The bonds of $A$ are divided once, from the lattice geometry alone, into
classes such that no two bonds of a class share a site. In one dimension
the bonds of $A$ alternate between two classes, $1\,2\,1\,2\,1\ldots$ along
the chain. On the square lattice four classes are needed, since the four
bonds meeting at a site must lie in different classes: horizontal and
vertical bonds, each alternating $1\,2\,1\,2\ldots$ along its row or column.
Only bonds with both sites in $A$ carry a label, so a bond crossing the
boundary of $A$ is never selected. Before a loop, one class is drawn
uniformly at random and each of its bonds is tested. A bond is
\emph{eligible} if its two $\tau=0$ spins are anti-aligned and the same
bond operator is adjacent to $\tau=0$ on both of its sites, i.e.\ it is the
first operator above $\tau=0$ or, by periodicity, the last below
$\tau=\beta$ on both worldlines. Eligible bonds are marked: the border of the operator becomes blue (Fig.~\ref{fig:algo_sketch}) and the projectors on their two sites are opened, while all
other $\tau=0$ projectors in $A$ stay blocked. For example, for six sites
with $\tau=0$ spins $\uparrow\downarrow\downarrow\downarrow\uparrow\downarrow$,
drawing class~1 selects the bonds $(12)$, $(34)$ and $(56)$: $(34)$ is
aligned and is not marked, while $(12)$ and $(56)$ are marked if an operator
on the bond is adjacent to $\tau=0$ on both sites. A loop that passes
through an open projector always continues through the blue operator of its
bond, whose only exits are the exchange (type~a) and the bounce, so $q_A$ is
conserved.

The loop update samples SSE configurations $\nu$, i.e.\ the $\tau=0$ basis
state and the operator string, with their SSE weight $W(\nu)$. A loop from
$\nu$ to $\nu'$ is built in two stages: a starting choice, made with
probability $P_{\mathrm{start}}(\nu)$, and the traversal, whose probability
$P_{\mathrm{path}}(\nu\to\nu')$ is the product of the exit probabilities at
the visited vertices. The directed-loop equations balance the traversal
against the reverse loop,
$W(\nu)P_{\mathrm{path}}(\nu\to\nu')=W(\nu')P_{\mathrm{path}}(\nu'\to\nu)$
\cite{Sandvik2002}, so detailed balance also requires
$P_{\mathrm{start}}(\nu)=P_{\mathrm{start}}(\nu')$. In the standard algorithm
the starting choice is a uniformly drawn entrance leg $e_0$ and this holds
trivially. Here it also includes the set $B$ of marked bonds,
$P_{\mathrm{start}}=q(B|\nu)\,P(e_0|B)$. The factor $P(e_0|B)$ depends only on
the operator positions and on $B$, which the loop does not change. The factor
$q(B|\nu)$ depends on the $\tau=0$ spins and follows from the class draw,
\begin{equation}
    q(B|\nu) = \frac{1}{C}\sum_{c=1}^{C} \delta_{B,\,E(\nu)\cap M_c},
    \label{eqn:selection_prob}
\end{equation}
where $M_c$ is the set of bonds in class $c$, $C$ the number of classes
($C=2$ in one dimension, $C=4$ on the square lattice), and $E(\nu)$ the set
of eligible bonds.
 
Thus $B$ is the eligible part of the one class that was drawn. Since the
classes are disjoint, a non-empty $B$ belongs to a single class $c$, and
$q(B|\nu)=1/C$ if $E(\nu)\cap M_c=B$ and zero otherwise. This condition
survives the loop. The loop flips $\tau=0$ spins only on the bonds of $B$,
which remain anti-aligned and hence eligible. The other bonds of $M_c$ share
no site with $B$, keep their spins and stay ineligible. Hence
$q(B|\nu')=q(B|\nu)$. Bonds of other classes may change eligibility, but this
affects only the probabilities of other moves. For empty $B$ no $\tau=0$ spin
changes. Each eligible bond is therefore marked with probability $1/C$.
 
Vertices at $\tau=0$ that straddle the boundary between $A$ and
$\bar A$ are never marked, since boundary bonds carry no class label. Their leg on
a $\tau=0$ projector in $A$ is blocked whenever that projector is, and the
other leg follows the standard directed loop probabilities.
 
The schematic is shown for the first variant, in which only $A$ is
constrained. The second variant is obtained by applying the same
classification independently to $\bar A$: operators with both legs at
$\tau=0$ within $\bar A$ acquire blue borders, operators with a single
leg blocked by a $\tau=0$ projector in $\bar A$ acquire red borders. Vertices straddling the boundary between $A$ and $\bar A$ then have both
$\tau=0$ legs on projectors, one in each region; a type-a exit at such a
vertex would transfer a spin between the regions, changing both $q_A$ and
$q_{\bar A}$, so these boundary vertices admit only the bounce.
 
\subsubsection{Ergodicity argument}
\label{sec:ergodicity}

The main text gives a brief sketch of why the constrained update
remains ergodic. Here we provide the formal argument. Let
$\mathcal{C}_{q_A}$ denote the set of SSE configurations whose basis
state $\ket{\alpha(\tau=0)}$ satisfies $\sum_{j \in A} \hat{S}^z_j = q_A$.
We show that the constrained Markov chain is irreducible, aperiodic,
and satisfies detailed balance on $\mathcal{C}_{q_A}$.

\paragraph{Irreducibility.}
Let $\ket{\alpha}, \ket{\alpha'} \in \mathcal{C}_{q_A}$ be two basis
states sharing magnetization $q_A$ in $A$. Both states have the same
number of up-spins in $A$, so $\ket{\alpha'}$ is obtained from
$\ket{\alpha}$ by a permutation of up-spin positions within $A$. For
any region $A$ whose nearest-neighbour bond graph is connected, any
such permutation can be realised by a finite sequence of adjacent
transpositions along bonds of $A$. Each transposition is implemented
by a type-a exit at a $\tau=0$ vertex on the corresponding mixed-spin
bond, which swaps
$\ket{\uparrow\downarrow} \leftrightarrow \ket{\downarrow\uparrow}$
in $\ket{\alpha(\tau=0)}$. Such a bond is marked with probability $1/C>0$ whenever it is eligible, so
every one of these moves has finite probability. This applies in particular to the contiguous one- and two-dimensional regions used in this work.

This argument requires that the diagonal update can insert operators
on mixed-spin bonds at $\tau=0$ within $A$, which in turn requires
the mixed-spin diagonal matrix element $\Delta/2 + \epsilon$ to be
strictly positive. At the SU(2)-symmetric ferromagnetic point
$\Delta = -1$, this weight vanishes at $\epsilon = (1-\Delta)/4$, so
irreducibility there relies on the strictly positive offset $c$ in
the $\epsilon$ prescription of Sec.~\ref{sec:directed_loop_tau0}.
Aligned-spin bonds at $\tau=0$ admit only the bounce and do not
contribute to permuting spins within $A$, but the diagonal update
refreshes the operator string between loop updates, so mixed-spin
bonds at $\tau=0$ are available with positive probability whenever
$|q_A| < |A|/2$. Combined with the standard SSE irreducibility
argument at $\tau \neq 0$ and within
$\bar A$~\cite{Sandvik2002}, this establishes irreducibility of the
constrained Markov chain on $\mathcal{C}_{q_A}$.

\paragraph{Aperiodicity.}
Aperiodicity requires a positive probability of returning to the same
configuration in a single Monte Carlo step. As in the unconstrained
SSE, the bounce moves in the directed loop construction provide this
self-loop: any loop that takes a bounce at one of the vertices it
visits leaves the configuration unchanged. Bounces are present with
positive probability at $\tau \neq 0$ under the standard directed
loop solution~\cite{Sandvik2002}, and at $\tau = 0$ within $A$ either
on aligned-spin bonds (deterministic bounce) or on mixed-spin bonds
through $q_d > 0$ in Case 1 of Sec.~\ref{sec:directed_loop_tau0},
which covers the parameter regime considered in this work. The
constrained Markov chain is therefore aperiodic on
$\mathcal{C}_{q_A}$.
\paragraph{Detailed balance.}
Detailed balance at $\tau \neq 0$ and within $\bar A$ follows from
the standard directed loop construction~\cite{Sandvik2002}. At
$\tau=0$ within $A$, detailed balance must be verified for the
restricted set of magnetization-preserving exits, which we do in
Sec.~\ref{sec:directed_loop_tau0} by solving the directed loop
equations on this subspace. Because the directed loop is constructed
leg-by-leg with locally balanced exit probabilities at every vertex,
detailed balance for the full loop path follows from the product of
local detailed balance conditions, as in the standard derivation
(see Sandvik~\cite{Sandvik2002}, Eq.~26 and surrounding discussion). Local balance at every vertex is not sufficient on its own: the selection
of marked bonds adds the factor $q(B|\nu)$ to the probability of the
starting choice, and it cancels only because of
Eq.~\eqref{eqn:selection_prob} and the argument following it.

\paragraph{Second variant.}
In the second variant of the algorithm, we apply the same classification independently to $\bar A$, with its own
class labels and an independent class draw, enforcing $q_A=-q_{\bar A}$ and thereby fixing $S^z_{\text{tot}} = 0$. The configuration space $\mathcal{C}_{q_A, q_{\bar A}}$ of this variant
is defined as in $\mathcal{C}_{q_A}$ above but with the additional
restriction $\sum_{j \in \bar A} \hat{S}^z_j = -q_A$. The constrained updates on $A$ and on $\bar A$ act on disjoint sets of
intra-region bonds at $\tau=0$, and vertices on boundary bonds between
$A$ and $\bar A$ are bounce-only at $\tau=0$
(Sec.~\ref{sec:algorithm_details}). Hence
irreducibility, aperiodicity, and detailed balance apply
independently in each constrained region, and the combined Markov
chain is ergodic on $\mathcal{C}_{q_A, q_{\bar A}}$.

\subsection{Directed loop equations at \texorpdfstring{$\tau=0$}{tau=0}}
\label{sec:directed_loop_tau0}
 
The main text describes the constrained update at $\tau=0$ in
qualitative terms. Here we derive the corresponding transition
probabilities by restricting the directed loop equations of
Ref.~\cite{Sandvik2002} to the magnetization-preserving exit subspace
$\{\text{a}, \text{d}\}$, and we specify the prescription for the
free parameter $\epsilon$ entering the bond operator decomposition
(Eq.~\eqref{eqn:two_site_diag_offdiag_expression}). The matrix elements
of the bond Hamiltonian
$\hat{H}_b = \hat{H}_{1,b} - \hat{H}_{2,b}$, with our sign convention for the operator
weights, take the values
\begin{equation}
    W_d \equiv \langle \uparrow\downarrow | \hat{H}_{1,b} | \uparrow\downarrow \rangle = \frac{\Delta}{2} + \epsilon,
    \qquad
    W_{od} \equiv \langle \uparrow\downarrow | \hat{H}_{2,b} | \downarrow\uparrow \rangle = \frac{1}{2},
    \label{eqn:matrix_elements_appendix}
\end{equation}
on mixed-spin bonds; on aligned-spin bonds only the diagonal operator
is present, with weight $\epsilon$, non-negative by construction
(Eq.~\eqref{eqn:epsilon_choice}).
 
\paragraph{Aligned-spin vertices.}
For operators acting on aligned-spin bonds at $\tau=0$ within $A$,
only the bounce (type~d) conserves $q_A$. The bounce probability is
therefore $1$ and detailed balance is trivially satisfied.
 
\paragraph{Mixed-spin vertices.}
For marked operators, which act on mixed-spin bonds by construction, both
type~a and type~d preserve $q_A$. Let $p_a$ denote the probability of converting a
diagonal operator ($\hat{H}_{1,b}$) into an off-diagonal operator
($\hat{H}_{2,b}$) via a type-a spin exchange, conditional on the loop
entering the vertex through the appropriate leg; let $q_a$ denote
the conditional probability of the reverse transition. The bounce
probabilities are then $p_d = 1 - p_a$ and $q_d = 1 - q_a$. Local
detailed balance for the (forward, reverse) pair of moves
(Eq.~26 of Ref.~\cite{Sandvik2002}), restricted to this two-exit
subspace, requires
\begin{equation}
    W_d \cdot p_a = W_{od} \cdot q_a.
    \label{eqn:detailed_balance_tau0}
\end{equation}
Substituting Eq.~\eqref{eqn:matrix_elements_appendix}:
\begin{equation}
    q_a = (\Delta + 2\epsilon)\, p_a.
    \label{eqn:directed_loop_tau0}
\end{equation}
The free choice in solving this constraint is fixed by the standard
prescription of minimizing the bounce probabilities $p_d, q_d$, which
reduces directed-loop autocorrelations. Maximizing $p_a$ and $q_a$
subject to Eq.~\eqref{eqn:directed_loop_tau0} and the constraint
$p_a, q_a \in [0,1]$ yields two cases:
 
\textit{Case 1} ($\Delta + 2\epsilon \leq 1$):
\begin{equation}
    p_a = 1, \quad q_a = \Delta + 2\epsilon,
    \quad p_d = 0, \quad q_d = 1 - \Delta - 2\epsilon.
\end{equation}
 
\textit{Case 2} ($\Delta + 2\epsilon \geq 1$):
\begin{equation}
    p_a = \frac{1}{\Delta + 2\epsilon}, \quad q_a = 1,
    \quad p_d = \frac{\Delta + 2\epsilon - 1}{\Delta + 2\epsilon},
    \quad q_d = 0.
\end{equation}
 
We present both cases for completeness, so that the algorithm can be
applied across the full parameter range. With the choice of $\epsilon$
described below, the system lies in Case~1 for $\Delta < 1$ and on the
Case~1/Case~2 boundary at $\Delta = 1$, $c = 0$.
 
\paragraph{Choice of \texorpdfstring{$\epsilon$}{epsilon}.}
The parameter $\epsilon$ (corresponding to a diagonal shift of the Hamiltonian) enters the operator weights throughout the
operator string, so it governs both the diagonal update — which
inserts operators with probabilities proportional to their diagonal
matrix elements — and the directed loop probabilities at $\tau=0$
and $\tau \neq 0$. Following Ref.~\cite{Sandvik2002} for the planar critical regime  $-1\leq\Delta\leq1$, we write
\begin{equation}
    \epsilon = \frac{1 - \Delta}{4} + c, \qquad c \geq 0,
    \label{eqn:epsilon_choice}
\end{equation}
where $(1-\Delta)/4$ is the minimal value of $\epsilon$ for which the
bulk directed loop equations admit a bounce-free solution at zero value of external fields ~\cite{Sandvik2002}, and $c$ is an algorithmic offset whose
role is discussed below. All operator weights are non-negative for
any $c \geq 0$ and $\Delta \geq -1$. In the gapped Ising regime $\Delta > 1$ the operator weights are
defined differently and the bounce-free prescription takes a
different form; we follow Ref.~\cite{Sandvik2002} and use $c = 0$ there.
 
\begin{figure}
    \centering
    \includegraphics{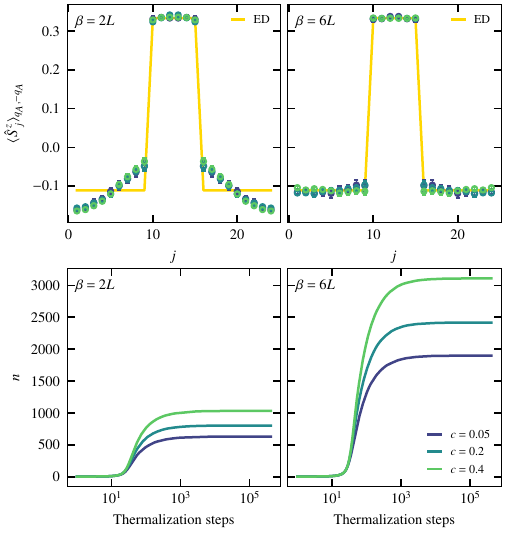}
    \caption{Dependence on the algorithmic offset $c$ at the
    SU(2)-symmetric ferromagnetic point $\Delta = -1$, for a chain
    of $L = 24$ sites with $|A| = 6$ central sites projected into
    sector $q_A = 2$. \emph{Top row:} converged density profile
    $\langle \hat{S}^z_j \rangle$ compared with ED (yellow line) for
    $c \in \{0.05, 0.2, 0.4\}$. \emph{Bottom row:} thermalization
    of the expansion order $\langle n \rangle$ for the same values
    of $c$. \emph{Left column:} $\beta = 2 L$. \emph{Right
    column:} $\beta = 6 L$. The density profile is independent
    of $c$ within Monte Carlo errors at both values of $\beta$;
    the agreement with ED improves on going from $\beta = 2 L$
    to $\beta = 6 L$, consistent with the $\beta \sim L^2$
    scaling expected at $\Delta = -1$. The saturated $\langle n
    \rangle$ scales approximately linearly with $c$.}
    \label{fig:c_dependence}
\end{figure}

At the SU(2)-symmetric ferromagnetic point $\Delta = -1$, the
mixed-spin diagonal matrix element
$\Delta/2 + \epsilon = (1+\Delta)/4 + c$ vanishes at $c = 0$. The
diagonal update then inserts no mixed-spin operators, and since these
are the only operators on which type-a spin exchanges can act,
sampling stalls; any strictly positive $c$ restores ergodicity
(Sec.~\ref{sec:ergodicity}). Fig.~\ref{fig:c_dependence} shows the
conditioned density profile and the thermalization of the expansion
order at $\Delta = -1$ for $c \in \{0.05, 0.2, 0.4\}$ at
$\beta = 2L$ and $6L$, compared against the $\beta \to \infty$
(ground-state) ED reference. At $\beta = 6L$ the profiles collapse
across $c$ and agree with ED within Monte Carlo errors; at
$\beta = 2L$ all $c$ values show a systematic finite-$\beta$
deviation in $\bar A$, absent at $\beta = 6L$, consistent with the
slow $\beta \sim L^2$ convergence at this point (see below). The
saturated expansion order grows linearly with $c$, raising the cost
per Monte Carlo step, so we use a small offset ($c = 0.05$) at and
near $\Delta = -1$. Away from $\Delta = -1$ the algorithm is ergodic
at $c = 0$; a small non-zero $c$ nonetheless reduces autocorrelations
near the boundary of $A$ in the gapless regime, as quantified in
Sec.~\ref{app:boundary_update_pull_auto}.

The inverse temperature required to project onto the ground state of
the conditioned sector is set by the physical finite-size gap
discussed in Sec.~\ref{sec:results_imag_time}: $\beta \sim L/v(\Delta)$
in the gapless regime $-1 < \Delta \leq 1$, crossing over to
$\beta \sim L^2$ at $\Delta = -1$ where the dispersion becomes
quadratic. The improvement of the ED match between $\beta = 2 L$
and $\beta = 6 L$ in Fig.~\ref{fig:c_dependence} is consistent with
the latter scaling.
 
\subsection{Boundary updates}\label{app:boundary_update_pull_auto}
Post-measurement SSE forbids a class of boundary updates---loops that cross
the boundary of the projected region and alter its $\tau=0$ state---that
post-selection SSE performs freely, rejecting only the subset that changes
the region's magnetization and retaining the rest. In this appendix we
establish that removing these updates leaves the sampler unbiased, and we
characterize its cost. We first show, using the post-selection SSE as a
reference, that these boundary-transport moves are rare (occurring at rate
$P \sim 10^{-3}$). We then compare per-site pull distributions of the two
algorithms across $\Delta$, finding both centered at zero: neither sampler
shows a detectable bias. Finally we compare their integrated autocorrelation
times. Although the two algorithms sample the identical ensemble, forbidding
the boundary moves slows mixing near the boundary of $A$ in the
gapless regime ($\Delta = -0.75$); the penalty is a Markov-dynamics
artifact, not a physical effect. It shrinks with increasing $\Delta$
and reverses at $\Delta = 1.0$, where the post-measurement sampler
mixes faster than post-selection.

\begin{figure}
    \centering
    \includegraphics[width=0.95\linewidth]{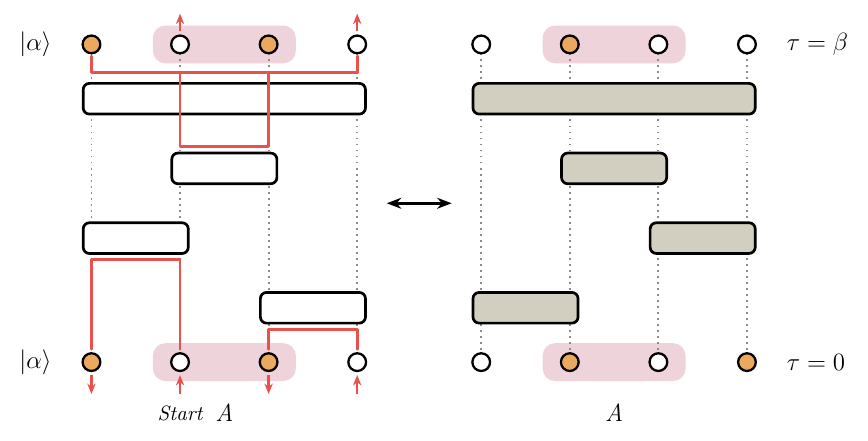}
    \caption{Example of a both-boundary loop update that conserves $q_A$ but
    alters the $\tau=0$ occupancy of the boundary sites of $A$. It is
    generated and retained in post-selection SSE and forbidden in
    post-measurement SSE.}
    \label{fig:example_loop}
\end{figure}

\paragraph{Example configuration:} Fig.~\ref{fig:example_loop} shows a loop
that is generated in post-selection SSE but forbidden in post-measurement
SSE. The loop crosses the boundary of $A$ twice, transporting a spin into
$A$ on one side and out on the other, so the magnetization $q_A$ is
conserved. It is nonetheless forbidden in post-measurement SSE, whose
constraint acts on the $\tau=0$ state of $A$: the loop alters the $\tau=0$
occupancy of the boundary sites of $A$, which the constrained update
prohibits. Post-selection SSE generates the loop and retains it whenever
$q_A$ and $q_{\bar{A}}$ are unchanged.

\begin{figure}
    \centering
    \includegraphics[width=\linewidth]{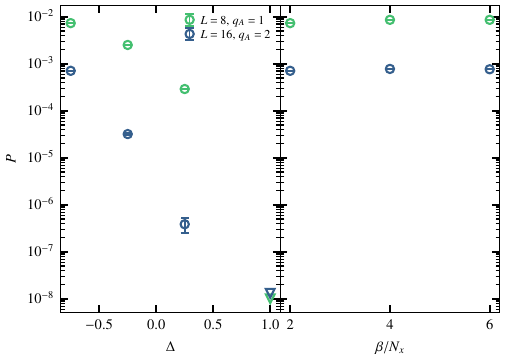}
    \caption{Rate $P$ of the boundary updates that post-measurement SSE
    forbids, measured in the post-selection SSE where they are permitted.
    $P$ is the fraction of worms/loops crossing both boundaries of $A$ that
    produce a magnetization-conserving redistribution of density across
    $A$ (clean boundary transport or a full boundary--interior
    rearrangement); these are precisely the updates absent from
    post-measurement SSE. \emph{Left:} $P$ versus $\Delta$ at
    $\beta = 2L$, for $(L, q_A) = (8,1)$ and $(16,2)$ with $|A|=L/2$
    central sites projected to $\sum_{j\in A} \hat{S}^z_j = q_A$;
    $P \sim 10^{-3}$ and decreases with system size. Downward triangles
    denote upper limits at points where no such worm was recorded.
    \emph{Right:} $P$ versus $\beta/L$ at $\Delta = -0.75$, showing that
    $P$ is essentially independent of temperature within errors.}
    \label{fig:acceptance_post_selection}
\end{figure}

We quantify these moves in post-selection SSE using per-worm counters. Each
completed worm is classified by whether it crosses the boundary of $A$ an
even number of times (entering and leaving $A$) and by how it changes the
$\tau=0$ state of $A$. Writing $N_{\mathrm{bb}}$ for the number of worms
crossing both boundaries (whether accepted or rejected), we define
\begin{equation}
    P = \frac{n_{\mathrm{clean}} + n_{\mathrm{mixed,bi}}}{N_{\mathrm{bb}}},
\end{equation}
where $n_{\mathrm{clean}}$ counts worms that flip only the two boundary
sites of $A$ in an anti-correlated way (pure transport across $A$, as in
Fig.~\ref{fig:example_loop}) and $n_{\mathrm{mixed,bi}}$ counts worms that
rearrange both boundary and interior sites of $A$. The numerator isolates
the productive subset of the updates absent from post-measurement SSE---the
both-boundary worms that redistribute the density profile at fixed $q_A$.
$P$ is the rate at which such productive updates occur among all
both-boundary worms. The left panel of Fig.~\ref{fig:acceptance_post_selection} shows
$P \sim 10^{-3}$, decreasing from $(L, q_A) = (8,1)$ to $(16,2)$,
where $q_A$ is fixed to the same fraction $\max(q_A)/2$ of its
maximum in both cases. As $\Delta \to 1$ no such loop is recorded;
the downward triangles denote the corresponding upper limits. The
right panel shows that $P$ is independent of $\beta$ at
$\Delta = -0.75$ within errors.

\begin{figure*}
    \centering
    \includegraphics{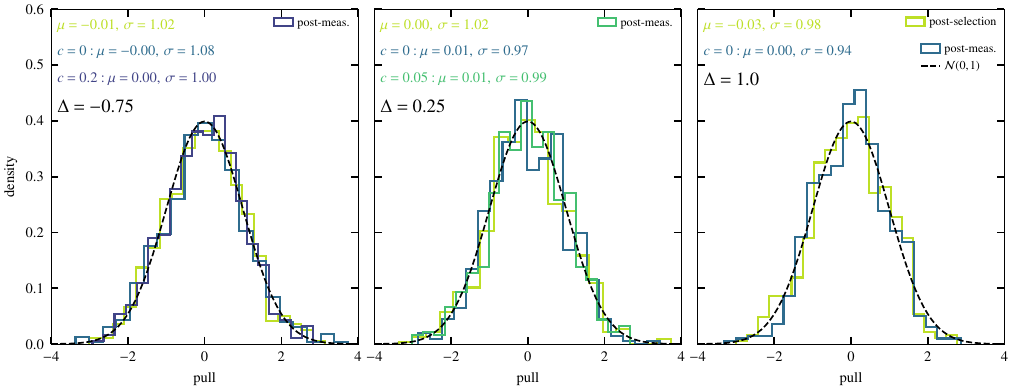}
    \caption{Per-site pull distributions
$(\langle \hat{S}^z_j\rangle_{\mathrm{SSE}}
- \langle \hat{S}^z_j\rangle_{\mathrm{ED}})/\sigma_j$ at $L=16$,
$\beta = 2L$, $|A|=8$, $q_A = 2$ (40 seeds), for
$\Delta = -0.75,\,0.25,\,1.0$. Post-selection (yellow-green) is run
at $c=0$; post-measurement is shown at $c=0$ (blue) and, at
$\Delta=-0.75$ and $0.25$, at $c=0.2$ and $c=0.05$ (purple, green),
sharing seeds with the $c=0$ runs. All distributions are centered at
$\mu\approx0$ with $\sigma\approx1$. Dashed: $\mathcal{N}(0,1)$.}
    \label{fig:pull_diff_delta_L_16}
\end{figure*}

\paragraph{Pull analysis:} Fig.~\ref{fig:pull_diff_delta_L_16} shows
the pull distributions for $L=16$, $|A|=8$ and $q_A=2$ across
$\Delta$. All distributions are centered at $\mu \approx 0$ with
width $\sigma \approx 1$, independent of the algorithm and of the
offset $c$: both samplers are unbiased and their statistical errors
are correctly estimated.

\begin{figure*}
    \centering
    \includegraphics{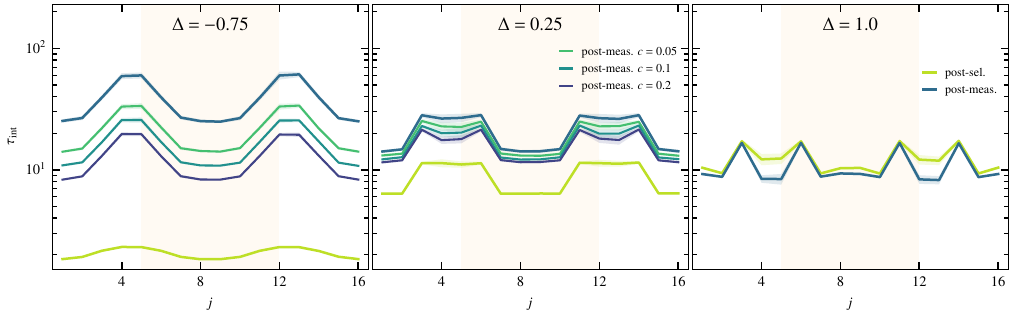}
    \caption{Per-site integrated autocorrelation time
$\tau_{\mathrm{int}}$ of $\langle \hat{S}^z_j \rangle$ at $L=16$,
$\beta = 2L$, $|A|=8$, $q_A = 2$, for $\Delta = -0.75,\,0.25,\,1.0$
(shaded: the projected region $A$). Post-selection (yellow-green) is
run at $c=0$; post-measurement is shown at
$c \in \{0, 0.05, 0.1, 0.2\}$ for $\Delta=-0.75$ and $0.25$, and at
$c=0$ for $\Delta=1.0$. In the gapless regime the post-measurement
$\tau_{\mathrm{int}}$ is elevated near the boundary of $A$ and
decreases monotonically with $c$. At $\Delta=1.0$ the ordering
reverses: post-measurement mixes faster than post-selection across
the chain.}
    \label{fig:tau_int_L_16}
\end{figure*}

\paragraph{Autocorrelation and the offset $c$:} The per-site
integrated autocorrelation time is shown in
Fig.~\ref{fig:tau_int_L_16}. Both algorithms sample the identical
ensemble, so any difference is algorithmic. In the gapless regime the
post-measurement $\tau_{\mathrm{int}}$ exceeds that of post-selection
and is elevated near the boundary of $A$ relative to the interior.
The mixed-spin diagonal weight $\Delta/2 + \epsilon = (1+\Delta)/4 + c$
sets the rate of spin-exchange insertions at $\tau=0$, the mechanism
by which post-measurement SSE mixes within the sector; increasing $c$
lowers $\tau_{\mathrm{int}}$ monotonically, by a factor of
${\sim}3$ at the boundary of $A$ for $\Delta=-0.75$ between $c=0$ and
$c=0.2$, and more mildly at $\Delta=0.25$. Since increasing $c$ also
raises the expansion order $\langle n \rangle$ and hence the cost per
step, we use a small non-zero $c$ away from $\Delta=1$ as a balance
between autocorrelation and simulation time. The gap between the two
methods closes with increasing $\Delta$ and reverses at
$\Delta=1.0$: there the post-measurement $\tau_{\mathrm{int}}$ lies
below the post-selection one across the chain, and is smallest at
the boundary sites of $A$, where the constraint eliminates the
slowly-mixing boundary moves rather than merely forbidding them. At
$\Delta=1$ only mixed-spin diagonal operators are inserted
($\epsilon = 0$), so the exchange channel runs at its structural
maximum and $c$ is not needed.

\subsection{Benchmarking against exact diagonalization}
\label{sec:ed_benchmark}

\begin{figure}
    \centering
    \includegraphics{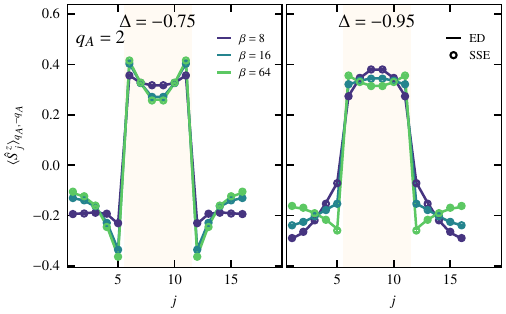}
    \caption{Finite-temperature benchmark: post-measurement SSE (circles)
against ED (lines) at matched $\beta \in \{8, 16, 64\}$, for a chain
of $L = 16$ sites with $|A| = 6$ central sites (shaded) projected
into sector $q_A = 2$, at $\Delta = -0.75$ (left) and $-0.95$
(right). The ED reference is the doubly projected thermal state
sampled by the second variant. The SSE reproduces the ED profile at
every $\beta$, demonstrating that the constrained sampler is
unbiased independently of temperature; the residual $\beta$
dependence of the profiles is strongest at $\Delta = -0.95$, as the spinon velocity $v(\Delta)\rightarrow0$ there (Eq.~\eqref{eqn:spinon_velocity}).}
    \label{fig:ed_finite_beta}
\end{figure}

We validate the post-measurement SSE by comparing the conditioned
density profiles $\langle \hat{S}^z_j \rangle$, measured on
$\ket{\alpha(\tau=0)}$ as described at the start of this appendix,
against exact diagonalization (ED) for small system sizes in one and
two dimensions. We show benchmarks for the second variant (projecting
on both $A$ and $\bar A$), which is used throughout the main text;
the first variant agrees with ED to the same precision against its own ED reference and is
omitted for brevity.
\paragraph{Finite-temperature benchmark.}
Figure~\ref{fig:ed_finite_beta} compares the SSE against ED at
matched finite inverse temperature, for a chain of $L = 16$ sites
with $|A| = 6$ central sites projected into sector $q_A = 2$, at
$\Delta = -0.75$ and $-0.95$ and $\beta \in \{8, 16, 64\}$. The ED
reference is the doubly projected thermal state sampled by the
second variant,
$\hat{\Pi}_{q_A} \hat{\Pi}^{\bar A}_{q_{\bar A}} e^{-\beta \hat{H}} \hat{\Pi}^{\bar A}_{q_{\bar A}} \hat{\Pi}_{q_A}$ with
$q_{\bar A} = -q_A$ (Eq.~\eqref{eqn:Z_variant2}). The SSE reproduces the ED
profile at every $\beta$, including the strongly
temperature-dependent profiles in $\bar A$ at $\Delta = -0.95$. This
comparison isolates the correctness of the constrained sampler from
the question of ground-state convergence: the algorithm is unbiased
at any $\beta$, while the approach of the profiles to their ground state is governed by Eq.~\eqref{eqn:spinon_velocity}.
 
\begin{figure}
    \centering
     \includegraphics{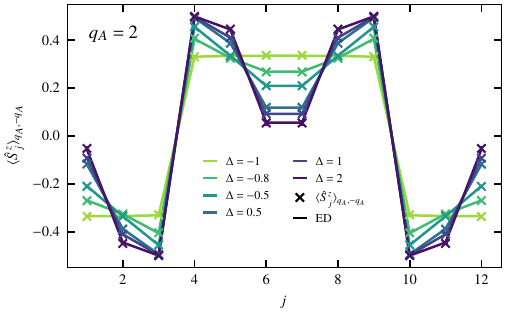}
    \caption{Comparison of post-measurement SSE results (crosses)
    with exact diagonalization (solid lines) for a one-dimensional
    chain of $L = 12$ sites at $\beta = 36$, with six central sites
    projected into magnetization sector $q_A = 2$. Agreement is
    observed within Monte Carlo statistical errors across all
    values of $\Delta$.}
    \label{fig:ed_comparison_1d}
\end{figure}

\paragraph{One-dimensional benchmark.}
Figure~\ref{fig:ed_comparison_1d} shows the comparison for a chain of $L = 12$ sites at $\beta = 36$, with six central sites projected into
magnetization sector $q_A = 2$, for
$\Delta \in \{-1.0, -0.8, -0.5, 0.5, 1.0, 2.0\}$. The sector
$q_A = 2$ lies in the atypical regime that is the focus of this work.
Post-measurement SSE
is applicable to any $q_A$, and we have verified agreement
with ED across the full range $q_A \in \{0, 1, \ldots, |A|/2\}$. The
post-measurement SSE agrees with ED within the Monte Carlo statistical
errors on every site, validating the implementation of the constraint. The value $\Delta = 2.0$ lies outside the
critical regime and is included to demonstrate broader applicability;
the corresponding simulations use the standard directed loop
parameters with $c = 0$ at $\Delta=1.0$ and  $2.0$ and small non-zero $c$ at all other values of $\Delta$ as noted in
Sec.~\ref{sec:directed_loop_tau0}.
 
\begin{figure}
    \centering
    \includegraphics{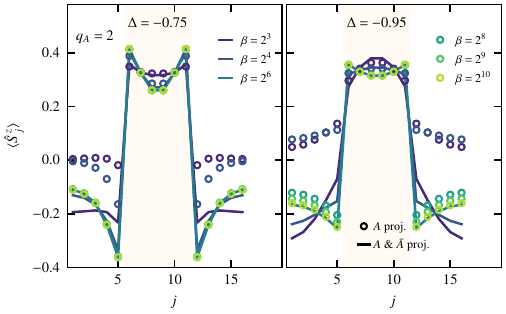}
    \caption{ED comparison of the two projected objects at $L = 16$,
$|A| = 6$ (shaded), $q_A = 2$, for $\Delta = -0.75$ (left) and
$-0.95$ (right). Lines: both regions projected
($q_A$, $q_{\bar A} = -q_A$; the object sampled by the second
variant), at $\beta \in \{8, 16, 64\}$. Circles: only $A$ projected
(first variant), at $\beta \in \{8, 16, 256, 512, 1024\}$. Inside
$A$ the two agree; in $\bar A$ the doubly projected profile
converges by $\beta \sim L/v(\Delta)$, while the singly projected
one, governed by the much smaller $S^z_{\text{tot}}$ sector gaps,
converges only at $\beta \approx 1024$ at $\Delta = -0.95$.}
    \label{fig:ed_projA_vs_both}
\end{figure}

\begin{figure}
    \centering
    \includegraphics{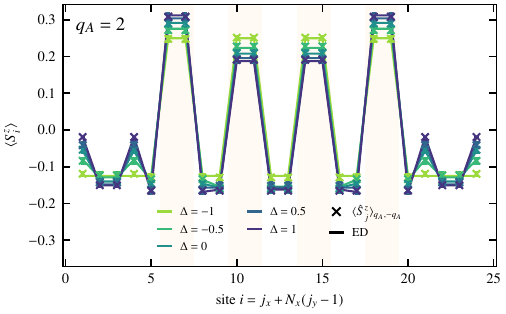}
    \caption{Comparison of post-measurement SSE (crosses) with ED (solid lines) on a two-dimensional $4 \times 6$ lattice with periodic
boundary conditions, with a central $2 \times 4$ block of eight
sites (shaded) projected into sector $q_A = 2$, at $\beta = 36$.
The full lattice profile is shown, with sites enumerated as
$i = j_x + N_x(j_y - 1)$; the projected block appears as four
stripes of two sites. Agreement within Monte Carlo errors is observed for $\Delta \in \{-0.5, 0, 0.5, 1\}$. At $\Delta = -1$ the profile is
converged at $q_A/|A| = 1/4$ inside $A$; the residual offset from
the ground-state value $-1/8$ in $\bar A$ is a finite-$\beta$
effect of the $\beta \sim L^2$ convergence at this point.}
    \label{fig:ed_comparison_2d}
\end{figure}

\paragraph{Role of the complement projection.}
Figure~\ref{fig:ed_projA_vs_both} compares, by exact diagonalization,
the profile with only $A$ projected (circles) and with both $A$ and
$\bar A$ projected (lines), at $L=16$, $|A|=6$ and $q_A=2$. The doubly
projected ensemble lies within the $S^z_\text{tot}=0$ sector, so it
converges once $\beta$ exceeds the inverse gap of that sector,
$\beta\sim L/v(\Delta)$, the criterion used throughout this work
(Appendix~\ref{sec:beta_convergence}). The singly projected ensemble
retains all $S^z_\text{tot}$ sectors. For $\Delta<0$, the lowest state
with $S^z_\text{tot}=m$ lies above the ground state by
$E_0(m)-E_0(0)=(2\pi v/L)\,m^2/4K$, smaller than the lowest gap within
the $S^z_\text{tot}=0$ sector, $2\pi v/L$, by a factor $1/4K$, where the
Luttinger parameter $K$ diverges as $\Delta\to-1^+$~\cite{Giamarchi2003}.
The singly projected profile in $\bar A$ therefore converges much more
slowly: at $\Delta=-0.95$ it is still unconverged at $\beta=512$ and
converges only at $\beta\approx 10^3$, whereas the doubly projected
profile has converged by $\beta=64$. Inside $A$ the two profiles agree
at all $\beta$ shown.
\paragraph{Two-dimensional benchmark.}
We extend the benchmark to two dimensions on a $4 \times 6$ lattice
with periodic boundary conditions ($N_x = 4$, $N_y = 6$), with a
central $2 \times 4$ block of eight sites projected into sector
$q_A = 2$. Figure~\ref{fig:ed_comparison_2d} shows the full lattice
profile $\langle \hat{S}^z_i \rangle$, with sites enumerated as
$i = j_x + N_x (j_y - 1)$ so that the projected block appears as
four stripes of two sites, for
$\Delta \in \{-1, -0.5, 0, 0.5, 1\}$ at $\beta = 36$; this inverse
temperature is chosen large enough for the slowest case
$\Delta = -1$, where the quadratic magnon dispersion implies
$\beta \sim L^2$ as in one dimension
(cf.~Fig.~\ref{fig:c_dependence}). For $\Delta > -1$ the algorithm agrees with ED within Monte Carlo statistical errors on every site. At $\Delta = -1$ the profile
inside $A$ is converged at the permutation-symmetric value
$q_A/|A| = 1/4$, while in $\bar A$ the data retain a small
systematic offset from the ground-state value
$-q_A/|\bar A| = -1/8$: a finite-$\beta$ effect of the slow
$\beta \sim L^2$ convergence at the SU(2)-symmetric point, analogous
to the one-dimensional case of Fig.~\ref{fig:c_dependence}, not a
bias of the sampler (refer to the matched-$\beta$ benchmark of
Fig.~\ref{fig:ed_finite_beta}).
 
\subsection{Convergence of the density profile with
\texorpdfstring{$\beta$}{beta}}
\label{sec:beta_convergence}

Section~\ref{sec:results_imag_time} determines the healing scale
$\tau_*(\Delta)$ controlling how far the measurement-induced disturbance
extends in imaginary time. Here we examine a second, more directly
accessible diagnostic: the conditioned density profile
$\langle \hat{S}^z_j\rangle$ on the $\tau = 0$ slice, monitored as $\beta$ is
varied at production sizes ($L = 80$, $|A| = 20$,
$q_A \in \{4,\ldots,9\}$).

\begin{figure*}
    \centering
    \includegraphics{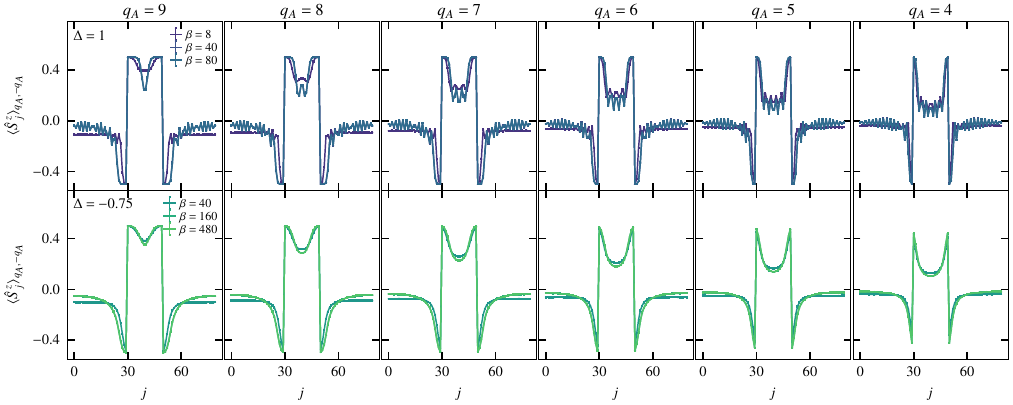}
    \caption{(Top) Convergence of the conditioned density profile
    $\langle \hat{S}^z_j\rangle$ on the $\tau = 0$ slice with inverse temperature
    $\beta$, for a chain of $L = 80$ sites with $|A| = 20$ central sites at
    $\Delta = 1.0$. Panels show six magnetization sectors
    $q_A \in \{4,\ldots,9\}$ at $\beta \in \{8, 40, 80\}$. (Bottom) $\Delta = -0.75$, with $\beta \in \{40, 160, 480 \}$. A larger $\beta$ is
    required to reach the same degree of convergence, consistent with the
    larger healing scale $\tau_*(\Delta = -0.75)$ reported in the
    top right panel of Fig.~\ref{fig:heatmap_pi}.}
    \label{fig:beta_convergence_d1}
\end{figure*}

Top row of Fig.~\ref{fig:beta_convergence_d1} shows $\Delta = 1.0$. At the smallest
$\beta$ the profile deviates both in the interior of $A$ and in the tail in
$\bar{A}$, where the alternating structure present at larger $\beta$ is
absent. Increasing $\beta$ the profiles collapse onto one another
across the chain.
Bottom row of Fig.~\ref{fig:beta_convergence_d1} shows the same quantities at
$\Delta = -0.75$, where a correspondingly larger $\beta$ is required,
consistent with the larger $\tau_*$ found in
Sec.~\ref{sec:results_imag_time}.

The two diagnostics do not saturate together. The $\tau = 0$ profile is
strongly constrained by the projector, which fixes
$\sum_{j\in A}\langle \hat{S}^z_j\rangle = q_A$ exactly at every $\beta$, and it
ceases to change with $\beta$ well before the imaginary-time profile has
healed to the ground state away from $\tau = 0$. Convergence of the
equal-time profile is therefore a necessary but not sufficient condition,
and cannot on its own certify $\beta$ for quantities requiring the full
density matrix. The inverse temperatures used in the main text are set from
$\tau_*(\Delta)$ as determined in Sec.~\ref{sec:results_imag_time}; the
profiles shown here serve as a consistency check.

\section{Subsystem occupation probabilities and post-measurement density profiles for non-interacting fermions}\label{sec:ffprobs}

Here we describe the calculation leading to Fig.~\ref{fig:logpAcollapse}. There we show the probabilities $p(q_A)$ for subsystems of $N_A$ sites to contain $q_A$ particles in systems of free fermions. Although there we studied free fermions in $d=1$ the method works more generally.

The ground state of a system of non-interacting fermions is a Gaussian state, and so is specified uniquely by its correlation matrix $C$ with elements $C_{jk} = \braket{\hat{c}_j^{\dag} \hat{c}_k}$, where the indices $j,k=1,\ldots,N$. We are interested in a subsystem $A$, and hence with a $N_A \times N_A$ block of the correlation matrix which we choose to be $j,k=1,\ldots,N_A$. This block, $C_A$, can itself be diagonalized such that its diagonal entries are occupations $\braket{\hat{\tilde{c}}_{\nu}^{\dag}\hat{\tilde{c}}_{\nu}}$ of a new set of fermionic modes, having creation operators $\hat{\tilde{c}}_{\nu}^{\dag} = \sum_{j \in A} U_{\nu j}\hat{c}_j^{\dag}$ supported in $A$. Here $U_{\nu j}$ are entries of a $N_A \times N_A$ unitary matrix.

From $C_A$ our aim is to compute the probability that $A$ contains $q_A$ particles. We can obtain this probability by summing over all possible ways of occupying the modes $\hat{\tilde{c}}_{\nu}^{\dag}$:
\begin{align}
    p(q_A) = \sum_{\{n_{\nu}\} \atop \sum_{\nu} n_{\nu} = q_A} \prod_{\nu} [ n_{\nu} \braket{\hat{\tilde{c}}_{\nu}^{\dag}\hat{\tilde{c}}_{\nu}} + (1-n_{\nu}) (1-\braket{\hat{\tilde{c}}_{\nu}^{\dag}\hat{\tilde{c}}_{\nu}}) ].
\end{align}
Here the sum is over all occupations $\{n_{\nu}\}$, with $n_{\nu}=0,1$, of the modes $\nu$ such that the total number of fermions in $A$ is $q_A$.

To evaluate $p(q_A)$ we use the following recursive formula. First denote by $p_{\mu}(q_A)$ the probability that the first $\mu$ modes $\nu=1,\ldots,\mu$ contain $q_A$ particles, i.e. $p_{N_A}(q_A) \equiv p(q_A)$. We also define $p_0(q_A)=\delta_{q_A,0}$. Then for $\mu \geq 1$
\begin{align}
    p_{\mu}(q_A) &= \braket{\hat{\tilde{c}}_{\mu}^{\dag}\hat{\tilde{c}}_{\mu}} p_{\mu-1}(q_A-1)\\ &+ \big(1-\braket{\hat{\tilde{c}}_{\mu}^{\dag}\hat{\tilde{c}}_{\mu}}\big) p_{\mu-1}(q_A).\notag
\end{align}
Using this recursion relation we can efficiently compute $p(q_A)$ for large subsystem $N_A$. The results are shown in Fig.~\ref{fig:logpAcollapse}.

The same trick can be adapted to compute the post-measurement density profiles shown in Fig.~\ref{fig:3density_profiles_FF}. Let
\begin{equation}
    \hat{\rho}_\mu = \prod_{\nu = 1}^\mu [ (1-\braket{\hat{\tilde{c}}^\dagger_\nu \hat{\tilde{c}}_\nu } ) ( \mathbb{I} - \hat{\tilde{c}}_\nu^\dagger  \hat{\tilde{c}}_\nu ) + \braket{\hat{\tilde{c}}_\nu^\dagger  \hat{\tilde{c}}_\nu } \hat{\tilde{c}}_\nu^\dagger  \hat{\tilde{c}}_\nu  ]
\end{equation}
be the reduced density matrix constructed from the first $\mu$ modes. Note that the true reduced density matrix of subsystem $A$ is $\hat{\rho}_A = \hat{\rho}_{\mu = N_A}$. Let $q_{j, \mu} (q_A)$ be the density at site $j$ evaluated in that truncated reduced density matrix, restricted to the subsector of charge $q_A$,
\begin{equation}
    q_{j,\mu} (q_A) = {\rm tr} [ \hat{\Pi}_{q_A} \hat{\rho}_\mu \hat{\Pi}_{q_A} \hat{q}_j ] 
\end{equation}
where $\hat{q}_j = \hat{c}^\dagger_j \hat{c}_j$. 
Then we have $q_{j, \mu } (0) = 0$ and $q_{j, \mu } (q_A) = 0$ if $q_A > \mu$. Moreover the following recursion relation holds,
\begin{eqnarray}
\nonumber    q_{j, \mu } (q_A) &=& \braket{\hat{\tilde{c}}^\dagger_\mu \hat{\tilde{c}}_\mu}  p_{\mu-1} (q_A-1)  \,  | U_{\mu j} |^2 \\
\nonumber    && + \braket{\hat{\tilde{c}}^\dagger_\mu \hat{\tilde{c}}_\mu}  q_{j, \mu-1 } (q_A-1) \\
    && + ( 1-\braket{\hat{\tilde{c}}^\dagger_\mu  \hat{\tilde{c}}_\mu} )  q_{j, \mu-1 } (q_A) \, .
\end{eqnarray}
This allows to compute $q_{j,\mu}(q_A)$ efficiently. The post-measurement density profile is given by
\begin{equation}
    \langle \hat{q}_j \rangle_{q_A} = \frac{q_{j, N_A } (q_A)}{ p_{N_A}(q_A) } \, .
\end{equation}
This is how we obtain the density profiles shown in Fig.~\ref{fig:3density_profiles_FF}.

For completeness, let us also include formulas for evaluating the expectation value of the density in the grand-canonical state (\ref{eq:Olambda}), which are also easily expressed in terms of the correlation matrix $C$ above. The key point is that, for a diagonal matrix $\Lambda = {\rm diag} (\lambda_1, \dots, \lambda_N)$, the following formula follows from Wick's theorem,
\begin{equation}
    \label{eq:keyFF}
    \langle \exp ( \sum_{j} \lambda_j \hat{c}_j^\dagger \hat{c}_j ) \rangle \, = \, \det \left( 1 - C + e^\Lambda  C \right) .
\end{equation}
Differentiating w.r.t $\lambda_j$, we get the density profile in the grand-canonical version (\ref{eq:Olambda}) of the post-measurement state,
\begin{equation}
    \left< \hat{q}_j \right>_\lambda = \frac{e^{\lambda_j}}{e^{\lambda_j}-1}  \left( 1 -[ (1 - C +e^{\Lambda} C )^{-1} ]_{jj} \right) .
    \label{eq:density}
\end{equation}

\end{document}